\documentclass[10pt,letterpaper]{article}
\newcommand{\papertitle}{EFX Allocations Exist for Three Types of Goods via a Price Sweep}
\usepackage[letterpaper,left=1in,right=1in,top=1in,bottom=1in,footskip=24pt]{geometry}
  \usepackage[OT1]{fontenc}
  \DeclareFontFamily{OT1}{efxtimes}{}
  \DeclareFontShape{OT1}{efxtimes}{m}{n}{<->ptmr7t}{}
  \DeclareFontShape{OT1}{efxtimes}{m}{it}{<->ptmri7t}{}
  \DeclareFontShape{OT1}{efxtimes}{m}{sl}{<->ptmro7t}{}
  \DeclareFontShape{OT1}{efxtimes}{m}{sc}{<->ptmrc7t}{}
  \DeclareFontShape{OT1}{efxtimes}{b}{n}{<->ptmb7t}{}
  \DeclareFontShape{OT1}{efxtimes}{b}{it}{<->ptmbi7t}{}
  \DeclareFontShape{OT1}{efxtimes}{bx}{n}{<->ptmb7t}{}
  \DeclareFontShape{OT1}{efxtimes}{bx}{it}{<->ptmbi7t}{}

  \input{glyphtounicode}
\usepackage{amsmath,amssymb,amsthm,mathtools,booktabs,enumitem,graphicx}
\usepackage{microtype,fancyhdr}
\usepackage[unicode,hidelinks,bookmarksnumbered=true,bookmarksopen=true,bookmarksopenlevel=1]{hyperref}
\hypersetup{pdftitle={\papertitle},pdfauthor={Ilia Zgonnik, Vladimir Davidiuk, Artur Ignatiev}}
\setlist{leftmargin=1.35em,topsep=2pt,itemsep=1pt,parsep=0pt}
\newcommand{\nextappendix}{\par\ifdim\dimexpr\pagegoal-\pagetotal\relax<144pt\clearpage\else\addvspace{12pt}\fi}
\allowdisplaybreaks[2]
\makeatletter
\renewcommand\section{\@startsection{section}{1}{\z@}{-12pt plus -3pt minus -2pt}{7pt plus 1pt}{\normalfont\fontsize{12}{13.2}\selectfont\bfseries}}
\renewcommand\subsection{\@startsection{subsection}{2}{\z@}{-9pt plus -3pt minus -2pt}{4pt plus 1pt}{\normalfont\fontsize{10.95}{12.5}\selectfont\bfseries}}
\renewcommand\paragraph{\@startsection{paragraph}{4}{\z@}{7pt plus 1pt minus 1pt}{-0.65em}{\normalfont\bfseries}}
\makeatother
\newtheoremstyle{paper}{4pt plus 1pt}{4pt plus 1pt}{\itshape}{}{\bfseries}{.}{0.5em}{}
\newtheoremstyle{romanbody}{4pt plus 1pt}{4pt plus 1pt}{}{}{\bfseries}{.}{0.5em}{}
\theoremstyle{paper}
\newtheorem{theorem}{Theorem}
\newtheorem{lemma}[theorem]{Lemma}
\newtheorem{proposition}[theorem]{Proposition}
\newtheorem{corollary}[theorem]{Corollary}
\theoremstyle{romanbody}
\newtheorem{definition}{Definition}
\newtheorem{remark}[theorem]{Remark}

\newcommand{\scpart}[1]{{\fontsize{13.824}{18}\selectfont\MakeUppercase{#1}}}
\newcommand{\typesettitle}{%
 EFX A\scpart{llocations} E\scpart{xist for} T\scpart{hree} T\scpart{ypes of} G\scpart{oods}\\[3pt]
 \scpart{via a} P\scpart{rice} S\scpart{weep}%
}
\renewcommand{\normalsize}{\fontsize{10}{11.65}\selectfont
\abovedisplayskip=6pt plus 2pt minus 2pt
\belowdisplayskip=6pt plus 2pt minus 2pt
\abovedisplayshortskip=2pt plus 1pt
\belowdisplayshortskip=4pt plus 1pt}
\newcommand{\beginmain}{
\normalsize
\thispagestyle{empty}
\setcounter{secnumdepth}{2}
\vspace*{0pt}\vspace{-5pt}
\hrule height 2pt
\vspace{10pt}
{\centering\fontsize{17.28}{19}\selectfont\typesettitle\par}
\vspace{13pt}
\hrule height 1.8pt
\vspace{30pt}
{\centering
\begin{tabular}[t]{@{}c@{}}
\textbf{Ilia Zgonnik}\textsuperscript{1}\qquad
\textbf{Vladimir Davidiuk}\textsuperscript{1}\qquad
\textbf{Artur Ignatiev}\textsuperscript{1,2}\\
\noalign{\vskip 5pt}
\textsuperscript{1}St. Petersburg State University\qquad
\textsuperscript{2}ITMO University
\end{tabular}\par}
\vspace{29pt}
}
\newenvironment{synopsis}{%
\centerline{\bfseries\fontsize{12}{13}\selectfont A{\fontsize{9.6}{10}\selectfont BSTRACT}}
\begin{list}{}{\setlength{\leftmargin}{36pt}\setlength{\rightmargin}{36pt}\setlength{\topsep}{0pt}\setlength{\parsep}{2pt}}
\item\relax\normalsize}{\end{list}}
\newcommand{\begintechnical}{
\clearpage
\pagestyle{fancy}
\fancyhf{}
\fancyhead[L]{\footnotesize\itshape\papertitle}
\fancyhead[R]{\footnotesize\hyperref[main:exist]{Theorem~\ref*{main:exist}}\quad$\vert$\quad\hyperref[guide:app]{Appendix guide}}
\fancyfoot[C]{\thepage}
\renewcommand{\headrulewidth}{0.25pt}
\appendix\setcounter{secnumdepth}{2}
\counterwithin{equation}{section}
\counterwithin{theorem}{section}
\counterwithin{definition}{section}
\setcounter{tocdepth}{1}
\renewcommand{\thesection}{\Alph{section}}
\renewcommand{\theHtheorem}{app.\Alph{section}.\arabic{theorem}}
\renewcommand{\theHdefinition}{app.\Alph{section}.\arabic{definition}}
\renewcommand{\theHequation}{app.\Alph{section}.\arabic{equation}}
\renewcommand{\theHsection}{app.\Alph{section}}
\renewcommand{\theHsubsection}{app.\Alph{section}.\arabic{subsection}}
}

\begin{document}
\beginmain
\begin{synopsis}
We study envy-freeness up to any good (EFX) for indivisible goods and nonnegative additive valuations. Two goods are of the same type if each agent assigns them the same value. For two types of goods, Gorantla et al.~\cite{GMV} proved that EFX allocations always exist, and Davidiuk et al.~\cite{DDIS} also guaranteed Pareto optimality for strictly positive valuations. Prakash HV et al.~\cite{PGNV} proved EFX existence for at most three types of \emph{agents}. We prove that a complete EFX allocation always exists for at most three types of \emph{goods}, with no bound on the number of agents or distinct valuations. The EFX inequality holds even when the removed good has value zero to the envious agent.

Our proof uses auxiliary prices to choose the recipients of a scarce type. Changing the recipient of a single copy can make the demand for a second type jump from below its supply to above it. We resolve this case by considering, for each agent, how many copies of the third type can be replaced by the available goods of the second type. We have formalized the existence theorem in Lean~4.
\end{synopsis}

\section{Introduction}\label{sec:intro}

We consider the problem of allocating indivisible goods among agents with additive valuations. An allocation is \emph{envy-free} (EF) if every agent values her own bundle at least as much as any other agent's bundle. Even for two agents, an envy-free allocation need not exist: it suffices to have a single good that both agents value positively.

Two standard relaxations of envy-freeness differ in the choice of a good to remove from the envied bundle. For \emph{envy-freeness up to one good} (EF1), introduced implicitly by Lipton et al.~\cite{LMMS} and explicitly by Budish~\cite{Budish}, it suffices that the removal of some good eliminate the envy. For \emph{envy-freeness up to any good} (EFX), introduced by Caragiannis et al.~\cite{CKM}, the choice of the good is arbitrary. Caragiannis et al.\ consider goods of positive value to the envious agent. Following Plaut and Roughgarden~\cite{PR}, we require the inequality to hold even when the removed good has value zero to the envious agent. This stronger requirement is sometimes denoted by $\mathrm{EFX}_0$~\cite{Amanatidis}.

For additive valuations, an EF1 allocation always exists. In fact, Caragiannis et al.~\cite{CKM} showed that the maximum Nash welfare rule yields an allocation that is both EF1 and Pareto optimal (PO). The rule first maximizes the number of agents with positive utility and then the product of their positive utilities. Whether every instance with additive valuations admits a complete EFX allocation remains open.

One way to restrict the problem is to bound the number of types of goods. For example, a university may have to distribute computing time among several laboratories. The available time is divided into slots of fixed length on machines of different kinds. A laboratory may be indifferent between two slots on the same kind of machine, although the laboratories may disagree on which machine they prefer. We say that two goods are of the same \emph{type} if each agent assigns the same value to both of them.

Gorantla, Marwaha, and Velusamy~\cite{GMV} proved that a complete EFX allocation always exists for two types of goods. They asked whether the same holds for three or more types~\cite[full version, Section~1.3, Question~3]{GMV}. For strictly positive valuations, Davidiuk et al.~\cite{DDIS} showed that with two types one can also guarantee Pareto optimality. They posed the existence of EFX for three types of goods as a separate question~\cite[full version, Open Question~1(b)]{DDIS}.

\subsection{Our Contribution}

We prove that a complete EFX allocation exists for three types of goods (Theorem~\ref{main:exist}). Prakash HV et al.~\cite{PGNV} bound the number of distinct rows of the valuation matrix by three. We bound the number of distinct columns by three instead. Neither condition implies the other. We allow zero values and arbitrary multiplicities of each type.

Song~\cite{Song} independently obtained the same result using a different proof. We completed our Lean~4 formalization of Theorem~\ref{main:exist} by December~19, 2026 (see \href{https://github.com/ilyazgonnik/efx3/commit/eb3f134d18f7d9fd929ead10168ae30a1121a0095d84fc948bfc9ee388745554}{commit \texttt{eb3f134d}}). Both proofs use prices to decide who receives a scarce good. Song uses a common clock to schedule purchases of the other two types. We first price bundles of one of these types and then determine how many copies of the other type each agent can give up in exchange. Section~\ref{sec:example} illustrates the difference.

For two types of chores with strictly positive costs, Davidiuk, Dementiev, and Ignatiev~\cite{DDI} proved that an allocation satisfying both EFX and PO always exists. They obtained the same guarantees for one type of goods and one type of chores when every agent values the goods strictly positively and the chores strictly negatively. For three types of chores, however, He and Tao~\cite{HT} constructed instances with no EFX allocation for every $n\ge4$. Thus, with three types, EFX is guaranteed for goods but may fail for chores.

\paragraph{Example.}
Suppose four laboratories share thirteen standard slots ($A$), seven GPU slots ($B$), and one high-memory slot ($C$). Lab~1 values these slots at $10$, $9$, and $54$, respectively. Consider the allocation
\[
  (5A+B,\quad 6A,\quad 2A+4B,\quad 2B+C).
\]
Lab~1 values its own bundle at $59$ and Lab~4's bundle at $72$. Removing $C$ from the latter leaves a bundle worth $18$, whereas removing either $B$ leaves a bundle worth $63$. Thus the comparison satisfies EF1 but violates EFX.

Moving one $B$ from Lab~4 to Lab~3 resolves this violation. Lab~1 still prefers $B+C$ to its own bundle, but neither $B$ nor $C$ alone is worth more than $59$. Moreover, even the most valuable remainder of Lab~3's enlarged bundle is worth only $56$ to Lab~1. Section~\ref{sec:example} gives the valuations of the other laboratories and verifies EFX for the resulting allocation.

\paragraph{Our approach.}
For two types of goods with positive values, the ratio of the two values determines how an agent compares any two bundles. This allows one to order the agents by a single ratio, as in the algorithm of Davidiuk et al.~\cite{DDIS}. With a third type we also have to decide who receives its copies. Even when there is only one copy of $C$, this decision can change the number of copies of $B$ needed by several units.

For instance, in the example above, our procedure first assigns $B$ and $C$ and only then distributes $A$. At one price Lab~4 receives $C$, and only Lab~3 receives $B$, taking four copies. As the price of an additional $B$ decreases, Lab~1 takes $C$ and Lab~4 switches to five copies of $B$. The number of copies of $B$ required thus increases from four to nine, whereas only seven are available.

We start with the assignment using four copies and distribute the remaining three. One of them allows us to give Lab~1 five copies of $A$ instead of six. In general, the number of copies of $A$ we can save depends both on how many copies of $B$ we offer and on which agent takes them. We use this dependence to decide how many goods to set aside for later rounds of the allocation.

\subsection{Related Work}\label{sec:related}

The result of Prakash HV et al.~\cite{PGNV} extends the three-agent theorem of Chaudhury, Garg, and Mehlhorn~\cite{CGM}. Amanatidis et al.~\cite{Amanatidis} proved EFX existence when there are at most two distinct entries in the entire valuation matrix.

For three types of goods, Atashbar~\cite{Atashbar} gave computer-assisted proofs for four agents and at most fifteen goods, five agents and at most twelve goods, and six agents and at most ten goods. In one of their proofs for two types, Gorantla et al.~\cite[full version, Sections~4.2--4.3]{GMV} use a path in the envy graph to find a recipient when adding a good to an unenvied bundle would violate EFX. They give a three-type instance in which the required path does not exist. We use the envy graph later in the proof, when we have already prescribed which bundles may receive additional goods.

Chaudhury et al.~\cite{Charity} showed that one can leave fewer than $n$ goods unallocated while maintaining EFX among $n$ agents and ensuring that no agent prefers the unallocated goods to her bundle. We require a complete allocation. For submodular valuations, Akrami et al.~\cite{Akrami} showed that a complete EFX allocation need not exist even for three agents and eight goods.

An allocation is Pareto optimal if no reallocation makes one agent strictly better off without making another worse off. When values can be zero, Pareto optimality and $\mathrm{EFX}_0$ may be incompatible even for two agents and three goods~\cite{PR}. Mahabadi, Ramakrishnan, and Tarnawski~\cite[Theorem~1]{MRT} gave a counterexample with strictly positive additive valuations in which all eight goods have distinct valuation vectors. Theorem~\ref{main:exist} concerns EFX alone.

\paragraph{Use of AI.}
We developed the overall proof strategy, including the allocation of goods in layers, the hierarchy of invariants used to restore these layers, and the use of valuation ratios weighted by the number of copies under consideration. OpenAI's ChatGPT and Codex proposed the continuous price sweep, ran computational experiments, derived substantial parts of the technical proofs, and formalized the proof of Theorem~\ref{main:exist} in Lean~4. We also used these tools to draft and edit the manuscript. The \hyperref[sec:lean]{formal verification notes} identify the exact revision of the \href{https://github.com/ilyazgonnik/efx3/blob/eb3f134d18f7d9fd929ead10168ae30a1121a0095d84fc948bfc9ee388745554/EFX/Completion.lean#L36-L41}{Lean proof} and explain how to check it.

\paragraph{Organization of the paper.}
Section~\ref{sec:model} introduces the notation and states our main result. Sections~\ref{sec:layers} and~\ref{sec:sweep} reduce the problem to the case where the demand for one type skips its available supply. Sections~\ref{sec:bid}--\ref{sec:terminal} describe how to allocate the remaining goods. Section~\ref{sec:proof} proves the main theorem using the constructions in the appendices.

\section{Model and Main Result}\label{sec:model}
Let $N$ be a finite nonempty set of agents. For each type $p\in\{A,B,C\}$ there are $s_p\in\mathbb Z_{\ge0}$ identical copies, each worth $v_{ip}\ge0$ to agent $i$. We allow $s_p=0$. Once we have fixed the names of the types, we write $A,B,k$ for their respective stocks. A bundle $x$ is a triple of nonnegative integers. Agent $i$'s utility for $x$ is
\[
 v_i(x)=\sum_{p\in\{A,B,C\}}v_{ip}x_p .
\]
We write $2A+B$ for the bundle $(2,1,0)$, and similarly for other bundles. An allocation $X=(X_i)_{i\in N}$ consists of one bundle per agent, with $\sum_{i\in N}X_{ip}\le s_p$ for each type $p$.

\begin{definition}
An allocation is \emph{complete} if $\sum_{i\in N}X_{ip}=s_p$ for every $p$. It is \emph{EFX} if for all $i,j\in N$ and every $p$ with $X_{jp}>0$,
\begin{equation}\label{main:efx}
 v_i(X_i)\ \ge\ v_i(X_j)-v_{ip}.
\end{equation}
\end{definition}

In~\eqref{main:efx}, agent $i$ evaluates both bundles. We call $i$ the \emph{observer} and $X_j$ the \emph{target}. If the target is nonempty, it suffices to remove a good of minimum value to $i$, possibly zero. An empty target imposes no condition.

\begin{theorem}\label{main:exist}
For every finite nonempty set of agents with nonnegative additive valuations and every stock of at most three types of indivisible goods, a complete EFX allocation exists.
\end{theorem}

Multiplying all values of one agent by the same positive constant preserves~\eqref{main:efx}. We will often use this observation to normalize the value of one type to one.

\subsection{Proof overview}

Choose a favorite type for each agent and let $m_p$ count the agents who chose $p$. If $s_p\ge m_p$ for each $p$, we can set aside one favorite good per agent, find an EFX allocation of the remaining goods, and then return the goods we set aside. We call such a set of goods a \emph{layer}. Repeating this step either leaves at most two types or gives us a type $C$ with $0<k<m_C$. In the example of Section~\ref{sec:intro}, both Labs~1 and~4 prefer $C$, but there is only one copy. We call $A$ and $B$ the \emph{ordinary} types.

We assign the $k$ copies of $C$ to distinct agents. To choose the recipients, we compare a single $C$ with bundles of $q$ and $q+1$ copies of $B$ at auxiliary prices. Varying the price of the last copy changes the number of copies of $B$ assigned. If this number equals the stock, the construction in Appendix~\ref{app:start} suffices. The difficult case is a change of recipient of $C$ that takes the count from below the stock to above it.

At such a change, we keep the assignment with the smaller count. To distribute the remaining copies of $B$, we first determine how many copies of $A$ an agent can give up in exchange for them. We may also set aside layers consisting only of ordinary goods. Since an agent may prefer $C$ to either ordinary good, restoring these layers requires a stronger condition than EFX. We give this condition next.

\section{Two Kinds of Layers}\label{sec:layers}
In the two-type algorithm of Gorantla et al.~\cite{GMV}, agents receive their favorite goods in the first few rounds. We use these rounds as a reduction. The following lemma explains why we may postpone them until the end.

\begin{lemma}\label{main:restore}
For each agent $i$, let $t_i$ maximize $v_{ip}$ over all types present in the old allocation or in the layer to be added. If the stock permits giving one copy of $t_i$ to each $i$, doing so preserves EFX.
\end{lemma}
\begin{proof}
If an old item is deleted from $j$'s new bundle, apply the old EFX comparison and $v_{it_j}\le v_{it_i}$. If the new item is deleted, it suffices to prove
\[
 v_i(X_j)\le v_i(X_i)+v_{it_i}.
\]
For $X_j\ne\varnothing$ this follows by deleting any old copy and bounding its value by $v_{it_i}$. The empty case follows from nonnegativity.
\end{proof}

\paragraph{Layers of favorite goods.}
We first perturb the values to obtain positive rational rows in general position. There are only finitely many bundle comparisons to consider, so we can preserve every strict comparison, including every potential violation of EFX (Appendix~\ref{app:start}). Fix the favorite types and repeatedly set aside a layer while the stocks allow it. Each such step removes $|N|$ items. A residual problem with at most two nonempty types is solved by Lemma~\ref{start:two}. Otherwise name a type in shortage $C$. Its stock satisfies $0<k<|N|$, and at least $k$ agents rank $C$ first. Divide each row by the value of $A$ and write
\[
 (1,\rho_i,\kappa_i),\qquad R_i=\max(1,\rho_i),\qquad
 K_i=\max(1,\kappa_i),\qquad\theta_i=\kappa_i/R_i .
\]
Here $R_i$ is the value of the better of the two ordinary goods, and $\theta_i$ measures the value of $C$ in units of that good. Let $V_i$ denote the normalized utility. Write $F=\{i:\rho_i<1\}$ and $G=\{i:\rho_i>1\}$, of sizes $f,g$. 

\paragraph{Layers of ordinary goods.}
In a layer of the second kind each $F$ agent receives one $A$ and each $G$ agent receives one $B$. Thus every agent gains $R_i$. This may fall short of the value of a single $C$.

\begin{definition}\label{main:cover}
Agent $i$ \emph{covers} a bundle $Y$ at level $L$ if
\[
 V_i(Y-p)\le L\quad(p\in Y),\qquad V_i(Y)-R_i\le L .
\]
Here and below $p\in Y$ means that at least one copy is present, and $Y-p$ removes one copy.
\end{definition}

If $Y$ contains $A$ or $B$, deleting that good implies the second inequality. For $Y=C$, however, EFX only requires $L\ge0$. If we now give the owner of $C$ a copy of $B$, removing it leaves $C$, while the observer's own value increases to $L+R_i$. We therefore need $L\ge\kappa_i-R_i$ before adding the layer. For Lab~1 this means that its bundle must already be worth at least $54-10=44$ in the original units.

Consequently, if every agent covers every bundle at her own utility, one can restore any number $j$ of layers of the second kind. After deletion of an old item the remainder gains at most $jR_i$, while after deletion of a new one its value is at most $V_i(Y)+(j-1)R_i$. The observer's own bundle gains $jR_i$, enough in both cases.

\section{The Price Sweep}\label{sec:sweep}

\subsection{Prices as bounds on comparisons}

A \emph{position} is a bundle with an assigned price. Each agent compares positions by subtracting price from value. Suppose there are positions with bundles $Y_j$, prices $p_j$ and individual surpluses $S_i$ such that
\begin{equation}\label{main:price}
 V_i(Y_j)\le p_j+S_i,\qquad V_i(Y_i)=p_i+S_i .
\end{equation}
Thus $S_i$ is the largest difference between value and price available to agent $i$, attained at her own position. Subtracting the equality from the inequality shows that her gain from switching to position $j$ is at most $p_j-p_i$. In particular, nobody envies a position of minimum price.

The price inequalities alone do not guarantee EFX. Suppose, however, that the current assignment is EFX and that all agents value every item present at least as highly as one $A$, worth one unit. Adding an $A$ to a position of minimum price preserves EFX, since every deletion from the enlarged bundle leaves at most the old value. Increasing that position's price by one preserves~\eqref{main:price}, so we can repeat the step.

\subsection{How a change of price changes the recipients}
The sweep considers four bundles before assigning $A$. A position may be empty, contain $q$ or $q+1$ copies of $B$, or hold a single $C$. An \emph{ordinary position} contains no $C$ and may be empty. We call the two $B$ positions lower and upper. We charge $q$ for the lower position and $q+t$ for the upper one, so $t$ is the price of the extra copy.

Let $d$ be the largest integer such that at least $k$ agents value $C$ at least as much as $d$ copies of their preferred ordinary good. Equivalently, $d$ is the floor of the $k$th largest $\theta_i$. Since at least $k$ agents prefer $C$, we have $d\ge1$. At successive integer depths $0\le q\le d$, lower the premium $t$ from above all $R_i$ to one. In the adjusted rows we raise the values of $B$ and $C$ to at least one, obtaining $(1,R_i,K_i)$. Write $\widehat V_i$ for this auxiliary valuation, under which $A$ is a cheapest good. In the table below we apply~\eqref{main:price} to $\widehat V_i$. If $\widehat V_i(Y_i)=V_i(Y_i)$ for every owner, EFX under the raised values implies EFX under the original values: each remainder can only lose value. Write $(x)_+=\max(x,0)$. The best surplus on the ordinary positions and the score for a $C$ are respectively
\[
 S_i^0=q(R_i-1)+(R_i-t)_+,\qquad c_i=\kappa_i-S_i^0 .
\]
Indeed, the first $q$ copies give surplus $q(R_i-1)$, and the extra copy increases it precisely when $R_i>t$. The score is the price at which the agent, valuing $C$ at $\kappa_i$, would be indifferent between $C$ and her best ordinary position. Give $C$ to the $k$ highest scores. Let $h$ be the smallest winning score and set $U=q+t$. We work while $h\ge d$. Thus a row with $\kappa_i<1$ cannot win, and raising its value of $C$ to one leaves its best surplus unchanged. The table shows the positions before adding any $A$.

\begin{center}
\begin{tabular}{@{}lccc@{}}
\toprule
 Position&Number&Bundle&Price\\
\midrule
$F\setminus Z_X$&$s$&$\varnothing$&$0$\\
$F\cap Z_X$&$h_F$&$C$&$h$\\
$L_0\subseteq G$&$m_0$&$qB$&$q$\\
$U_0\subseteq G$&$e$&$(q+1)B$&$U$\\
$G\cap Z_X$&$k_G$&$C$&$h$\\
\bottomrule
\end{tabular}
\end{center}

Let $X$ denote the assignment in the table and $Z_X$ its recipients of $C$. In the adjusted rows, a losing agent in $F$ earns zero surplus from both $qB$ and the empty position. We choose the empty position even at $t=1$, when the upper position also gives zero surplus. At $q=0$ the lower bundle is itself empty; the agent's group distinguishes the roles. An agent of $G$ who does not receive $C$ takes the upper position when $R_i>t$ and the lower one when $R_i<t$. At equality either is possible. We have $f=s+h_F$, $g=m_0+e+k_G$, $k=h_F+k_G$. In rows $(1,R_i,K_i)$ the table satisfies~\eqref{main:price} for
\begin{equation}\label{main:S}
 S_i=\max\{K_i-h,\ q(R_i-1),\ (q+1)R_i-U\}.
\end{equation}

The scores and counts at $t=1$ agree with those at the start of the next stage, if there is one. Within a stage, a switch from lower to upper adds one $B$. A change of recipient of $C$ can do more. The outgoing winner $I\in G$ takes an upper position. If the new winner is in $G$, she gives up a lower position, so the net increase is again one. If instead $J\in F$ wins $C$, she gives up an empty position. The count rises by $q+1$ in one step. We write $r_0$ for the difference between the available stock of $B$ and the smaller count when such a jump skips the stock.

\begin{proposition}\label{main:event}
It suffices to consider the assignment $X$ immediately before the exchange, evaluated at the tie. Here $I\in G\cap Z_X$, $J\in F\setminus Z_X$, and
\begin{align*}
 R_I&>t>1,\qquad h=\kappa_J\ge d,\\
 \kappa_I&=(q+1)R_I+h-q-t,\\
 B&=q m_0+(q+1)e+r_0,\qquad 1\le r_0\le q\le d .
\end{align*}
\end{proposition}
\begin{proof}
Appendix~\ref{app:start} establishes that all attained counts work and identifies every skipped integer. Appendix~\ref{app:dense} supplies the endpoint constructions when both ordinary stocks are large or when $h$ reaches $d$. In particular $s,k_G\ge1$. Since $h=\kappa_J$ is nonintegral by Section~\ref{start:grid}, $q\le d\le h$ gives $q<h$.
\end{proof}

\subsection{A jump that skips the required stock}\label{sec:example}

The four laboratories have stocks $(13,7,1)$. The table gives their values and the allocation $X^{\rm ex}$ obtained in Section~\ref{sec:intro} by moving one $B$ from Lab~4 to Lab~3. The last column gives the largest value that remains after deleting one good from any nonempty bundle, evaluated by agent $i$.
\begin{center}
\begin{tabular}{@{}c rrr c rr@{}}
\toprule
$i$&$v_{iA}$&$v_{iB}$&$v_{iC}$&$X_i^{\rm ex}$&$v_i(X_i^{\rm ex})$&$\max_{j,p\in X_j^{\rm ex}}v_i(X_j^{\rm ex}-p)$\\
\midrule
1&10&9&54&$5A+B$&59&56\\
2&10&2&1&$6A$&60&50\\
3&10&14&1&$2A+5B$&90&80\\
4&10&30&148&$B+C$&178&160\\
\bottomrule
\end{tabular}
\end{center}

Before the transfer, the only failed comparison was Lab~1's with Lab~4 after the deletion of a GPU slot. The transfer reduces Lab~1's largest remainder from $63$ to $56$: it is now $2A+4B$, obtained by removing a $B$ from Lab~3's bundle. Comparing the last two columns verifies EFX for all four laboratories.

To see how the jump arises, divide each row by ten. At $q=4$ and $1.4<t<3$ the two relevant scores are $c_1=5.4$ and $c_4=3.8+t$. For example, Lab~4 obtains a surplus of $12-4=8$ from the lower position and $15-(4+t)=11-t$ from the upper one. Subtracting the larger surplus from $14.8$ gives $c_4$. As $t$ decreases through $1.6$, Lab~4 gives up $C$ to Lab~1. Lab~3 keeps its four copies of $B$, and Lab~4 takes five. At the tie both endpoints are available. The rule skips every intermediate count, including the stock of $7$.
\[
 \underbrace{4}_{\text{before}}
 \ \longrightarrow\
 5\quad 6\quad \boxed{7}\quad 8
 \ \longrightarrow\
 \underbrace{9}_{\text{after}}
\]
The smaller count leaves $r_0=7-4=3$ copies of $B$. In $X^{\rm ex}$, Labs~1, 3 and~4 each receive one of them. The choice of Lab~1 over Lab~2 depends on the stock of $A$.

For comparison, Song's timetable~\cite[Definition~3.1]{Song} can exhaust both stocks directly on this instance. Set the prices of $A$ and $B$ to $1$ and $9/8$. Each lab buys the type offering more value per unit of money: $A$ for Labs~1 and~2, $B$ for Labs~3 and~4. Lab~4 wins $C$ with a bid of $14.8\cdot(9/8)/3=5.55$, ahead of Lab~1's $5.4$. Purchases start at time zero except for Lab~4, which starts at $5.55$. The time between purchases equals the price of the chosen type. By time $6$, Lab~3 has bought six copies of $B$ and Lab~4 has bought one. Of the two purchases of $A$ due at time $6$, we execute only Lab~2's. This yields $(6A,7A,6B,B+C)$, a different EFX allocation from $X^{\rm ex}$.

\section{Exchanging the Two Ordinary Types}\label{sec:bid}

We call the data at a jump in Proposition~\ref{main:event} an \emph{event}. From now on $Z_X,L_0,U_0$ refer to the roles in $X$ at the tie, even after we reassign the bundles. In our example the price of $C$ at the tie is $h=5.4$. To reach this price using only additional copies of $A$, Labs~1 and~2 would each need six copies and Lab~3 would need two. This requires fourteen copies, one more than we have.

Replacing one $A$ by one $B$ leaves Lab~1 with a bundle worth $5.9$, above the threshold $5.4$. The same exchange would leave Lab~2 with only $5.2$. Thus we can save the missing copy of $A$ by giving a $B$ to Lab~1.

Now fix an arbitrary event. In several constructions we ask an agent $i\in F$ to reach $h+S_i$. This target covers the comparison with a whole $C$ because $S_i\ge\kappa_i-h$. Suppose we offer her $z$ copies of $B$ and reduce her allotment of $A$ from $M$ to $M-b$. By the perturbation in Appendix~\ref{app:start}, $h=\kappa_J$ is nonintegral. Write
\[
 M=\lceil h\rceil,\qquad \delta=M-h\in(0,1).
\]
Reaching the target is equivalent to $b\le z\rho_i-S_i+\delta$. For $0\le z\le q$, maximizing over the possible recipients gives the greatest integer saving. We define the following functions for all integers $z\ge0$:
\begin{equation}\label{main:envelope}
 D(z)=\lfloor H(z)+\delta\rfloor,\qquad
 H(z)=\max_{i\in F}\{z\rho_i-S_i\}.
\end{equation}
We call $z\rho_i-S_i$ the \emph{recipient's bid} at $z$. For each agent the bid is affine in $z$, with slope $\rho_i$ and intercept $-S_i$. In our example both agents in $F$ have zero surplus, so $H(1)=0.9$ and $D(1)=\lfloor0.9+0.6\rfloor=1$.

As the stock changes, the maximizing agent can change. If the maximizing agent previously held $C$, that copy can go to $J$ because $\kappa_J=h$. There remain exactly $s$ ordinary positions on $F$.

\begin{lemma}\label{main:unit}
We have $H(0)=D(0)=0$. For every nonnegative integer $z$,
\[
 0<H(z+1)-H(z)<1,\qquad D(z+1)-D(z)\in\{0,1\}.
\]
\end{lemma}
\begin{proof}
All surpluses are nonnegative and $S_J=0$. Use a maximizer at $z$ for the lower bound on the increment and a maximizer at $z+1$ for the upper bound. Both slopes lie strictly between zero and one. Taking floors gives the last claim.
\end{proof}

\subsection{The price of a deletion}

An exchange that compensates the recipient may still violate EFX for another agent. For $x,z\ge1$, the largest value that remains after deleting a good from $xA+zB$, as evaluated by agent $i$, is
\[
 x-1+(z-1)\rho_i+R_i=x-1+b_i(z)+S_i,\qquad
 b_i(z)=(z-1)\rho_i+R_i-S_i .
\]
We call $b_i(z)$ the \emph{deletion bid}. For an observer in $F$, deleting one $B$ leaves the most valuable remainder. This explains the shift by one in the largest deletion bid in $F$ at $r_0$, namely $p=1+H(r_0-1)$. In the example $H(3)=2.7$, whereas $1+H(2)=2.8$. Set $m_*=\max_i b_i(r_0)$. The gap $a=m_*-p$ measures how much larger a deletion bid can be when we include observers in $G$.

The next proposition records the cost of adjusting the lower price to account for this gap. The number $A_0$ counts how many copies of $A$ would bring every ordinary position to price $h$ or above at the original prices. Reducing the lower price by $\alpha$ raises its owner's surplus by $\alpha$. Each lower position then needs $\ell$ additional copies of $A$ to reach the same price threshold. We use $\mathbf1$ for an indicator.

\begin{proposition}\label{main:entry}
Assume that the event has no complete EFX allocation. Then $2\le r_0\le q$. Define
\begin{align*}
 A_0&=sM+m_0(M-q)+e\lceil h-U\rceil_+ ,\\
 \alpha&=\begin{cases}a&A<A_0,\\0&A\ge A_0,\end{cases}
 &Q&=q-\alpha,\qquad v=h-Q,\\
 S'_i&=S_i+\alpha\mathbf1_{\{i\in L_0\}},&
 d_L&=\lceil v\rceil,\qquad \ell=d_L-(M-q).
\end{align*}
Here $\lceil x\rceil_+=\max(0,\lceil x\rceil)$. We have $v>1$ and
\begin{align}
 1+(q-1)\rho_i&\le Q+S_i &&(i\in F),\label{main:low}\\
 q\rho_i&\le Q+S'_i &&(i\in G),\label{main:high}\\
 \ell&\le q(1-\rho_i)+S_i &&(i\in F).\label{main:round}
\end{align}
\end{proposition}
\begin{proof}
Appendix~\ref{app:first} disposes of $r_0=1$. Proposition~\ref{low:bridge} gives $A\ge A_{\rm in}=(s-1)q+\lceil q-m_*\rceil_+$. Proposition~\ref{prices:ladder} now provides an $F$ bidder and the two price inequalities at discount $a$. At the full discount $(q-a)-p=q-m_*$, so the two expressions for $A_{\rm in}$ agree. Removing the discount increases $Q$ by $a$. On $L_0$ this exactly offsets the decrease in $S'_i$, since $Q+S'_i=q+S_i$ at either discount. Elsewhere $S'_i$ is unchanged. Thus both inequalities still hold. The integer bound is Lemma~\ref{prices:round}, and is immediate at $\alpha=0$.

Appendix~\ref{app:ladder} constructs all integer inventories from $A_{\rm in}$ through its endpoint $A_{\rm end}$. Thus $A>A_{\rm end}$. If $A<A_0$, Theorem~\ref{narrow:finish} excludes $h+a<q+1$. For $A\ge A_0$ and $h\le q+1$, we have $M=q+1$ and $A\ge sM$, covered by Lemma~\ref{narrow:unit}. Finally, the two arithmetic scales in Lemma~\ref{selection:regular} exclude equality $h+\alpha=q+1$.
\end{proof}

The largest deletion bid in $F$ is $p$. As we lower the price of $r_0B$ from $m_*$, an agent in $G$ may take the bundle, directly or after an exchange, at a price $\widehat p>p$. In that case the proof constructs a complete EFX allocation. Otherwise the price reaches $p$, and the discount on each lower position is $a=m_*-p$.

\section{Choosing the Last Layer}\label{sec:last}

We first compute how many copies of $A$ a reference allocation would require. At the adjusted prices, give $M$ copies of $A$ to each ordinary position in $F$ and raise each ordinary position in $G$ just to price $h$ or above. Call the number of copies of $A$ placed at a position its \emph{height}. The total number of copies required, the signed deficit, and the number of ordinary positions of positive height in $G$ are
\[
 \widehat A=sM+m_0 d_L+e\lceil h-U\rceil_+,\qquad
 n_0=\widehat A-A,\qquad m=m_0+e\mathbf1_{\{U<h\}}.
\]
A positive $n_0$ counts the copies of $A$ missing from the reference allocation. A negative $n_0$ records how many we have left over. For a reservation of $j$ layers define
\begin{equation}\label{main:shift}
 r=r_0-jg,\qquad n=n_0+jf .
\end{equation}
Setting aside one more layer increases the deficit by $f$ and decreases the number of copies available for the exchange by $g$. If $n_0\le D(r_0)$, choose the largest $j\ge0$ for which
\begin{equation}\label{main:last}
 r>0,\qquad n\le D(r).
\end{equation}
The stock of $A$ left is nonnegative, since $\widehat A\ge M>q\ge D(r)$. The admissible indices form an initial interval by Lemma~\ref{main:unit}. If $r>g$, maximality gives $D(r-g)<n+f$.

\paragraph{Partial layers.} Suppose $n_0\le D(r_0)$ and $n>0$. Let $y$ be the smallest integer such that $H(y)\ge n-\delta$. A maximizing agent at $y$ can exchange $n$ units of $A$ for $y$ units of $B$. Minimality gives $H(y-1)<n-\delta$, precisely the comparison for an observer in $F$ after removing one $B$. Appendix~\ref{app:partial} deals with the remaining copies when $r-y\le k$. If $0<r-y\le g$, Lemma~\ref{partial:active} supplies priced positions on $G$ and Theorem~\ref{minimum:main} extends the assignment to the available stock of $A$. These two arguments leave $r-y>\max(k,g)$ in the unresolved range. In particular $n\le D(r-g)$.

For the laboratories, $S_3=1.6$ and $S_4=9.4$, so the four deletion bids are $2.8,1.4,2.6,-0.4$. Thus $m_*=p=2.8$ and $a=0$. We have $s=g=2$, $m_0=1$, $e=h_F=0$, $M=6$ and $d_L=2$. Hence $\widehat A=14$, $n_0=1$ and $r_0=3$. We choose $j=0$: reserving one layer would require $3\le D(1)=1$. Since $H(0)=0$ and $H(1)=0.9\ge 1-\delta$, the first crossing occurs at $y=1$. Lab~1 takes one $B$ in place of one $A$, leaving a $B$ for each of Labs~3 and~4.

\paragraph{Between two full layers.} Write $w=r-g$ when $r>g$. If $n\le0$ the lower bound $n\le D(w)$ is automatic. Thus, whenever one extra layer in $G$ still needs to be considered,
\[
 n\le D(w)<n+f,\qquad -s<P:=n+h_F-D(w)\le h_F .
\]
An additional $A$ for each of the $h_F$ owners of $C$ in $F$ costs $h_F$ copies. After saving $D(w)$ copies through the exchange, we must still find $P$ copies if $P>0$, or distribute $-P$ spare copies if $P<0$.

The precise classification is Theorem~\ref{selection:frontier}. Its proof includes the choices when $n_0>D(r_0)$ or when rounding forces $j$ to increase by one. In addition to an assignment spreading spare copies and a transfer with $P\ge0$, it produces one further possibility, called the \emph{second crossing}. In this alternative we have yet to subtract a layer for $G$, so $w$ denotes the entire remaining count $r$ and
\begin{equation}\label{main:second}
 n=b+1+L,\qquad 0<L<s,\qquad b+1-\delta<H(w-1)<b+1 .
\end{equation}
Indeed, $D(w-1)=b+1$, but $H(w-1)<b+1$. The bidder can give up $b+1$ copies of $A$ if her target is $h+S_i$, but not if it is $M+S_i$. We must save the other $L$ copies at different positions.

\section{Transfers and Termination}\label{sec:terminal}

When $P>0$, we try to recover the missing copies of $A$ from agents receiving an additional $B$. At the second crossing we also need to know how many agents can return a $B$ after the bundles have changed hands.

\paragraph{A transfer of one unit.} For an ordinary position $u\in G$, let $P_u$ be $Q$ or $U$ and put $x_u=\lceil h-P_u\rceil_+$. Whenever $x_u>0$, its price $\pi_u=x_u+P_u$ lies in $[h,h+1)$. If $0\le P\le m$, give everyone in $G$ an extra $B$ and take one $A$ from each of the $P$ highest prices among those positive heights.

To see why we choose the highest prices, consider an observer $i$ who gives up an $A$ and a positive-height target $u$ that gives up none. Before deletion, the value of the target is at most $\pi_u+S'_i+\rho_i$. The observer now receives $\pi_i+S'_i+\rho_i-1$. Since $\pi_u\le\pi_i$, deleting any item suffices. For other pairs of positive-height positions the price interval alone suffices. Lemma~\ref{transfer:layer} checks all targets and the comparisons across the two groups.

\paragraph{The last incomplete layer.} At the second crossing we initially give $M-1$ copies of $A$ to each of $L$ ordinary agents in $F$ and a mixed bundle to the bidder. In the construction of Proposition~\ref{circulation:launch}, promoting some positions in $G$ may reduce the number of these low positions to $L'\le L$. During the process in Appendix~\ref{app:circulation} whole bundles in $F$ may change owners. At a given level $p$, all members of $G$ have received $p$ additional copies of $B$. We draw an edge $i\to u$ when $i$ strictly prefers $Y_u$ to $Y_i$. A source has no incoming edge and a sink no outgoing edge in the subgraph under consideration. We add goods at sources and choose donors at sinks. First remove cycles in the graph on $F$. Rotating bundles along such a cycle strictly increases the sum of their owners' utilities. There are only finitely many permutations. Once the graph is acyclic, test whether
\[
 V_i(Y_i)\ge \kappa_i+p\rho_i\qquad(i\in F).
\]
If the test succeeds, give a further $B$ to everyone in $G$ when a full layer fits, and stop otherwise. If it fails, take a vertex with no incoming edge. Its bundle is envied by nobody in $F$. Under the shape restrictions of Lemma~\ref{circulation:flow} this bundle can receive one further $B$. Each iteration spends at least one item or reaches a terminal state.

To complete a layer in $G$, we may need to take back copies of $B$ from $F$. The identity of each holder can change during a rotation, so we count bundles instead. For $Y=xA+zB+cC$, define
\begin{equation}\label{main:weight}
 \omega(Y)=(f+1)\mathbf 1_{\{x=0\ \lor\ c=0\}}+\mathbf 1_{\{z+c>0\}}.
\end{equation}
The sum on $F$ is unchanged by permutations and cannot decrease upon adding $B$. The last term contributes at most $f$ in total. Hence if the initial sum is $f(f+1)+a_*$, every position still avoids holding $A$ together with $C$, and at least $a_*$ positions contain $B$ or $C$. For the initial assignment in Proposition~\ref{circulation:launch} we have $a_*=L'+1+h_F$. Appendix~\ref{app:terminal} uses this count to recover just enough individual copies to complete the last layer.

\section{Proof of the Main Theorem}\label{sec:proof}
One term from Appendix~\ref{app:selection} will be useful here. \emph{Control through $w_*$} means that, after the price adjustment, the bids of agents in $G$ are bounded by the largest deletion bid in $F$ for every positive count up to $w_*$. For smaller counts they also satisfy the tighter bound given by the largest recipient's bid in $F$. The exact inequalities appear in~\eqref{selection:control}.
\begin{proof}[{Proof of Theorem~\ref{main:exist}}]
Suppose a counterexample exists. Choose a positive rational perturbation preserving strict bundle comparisons. Strip favorite layers by Lemma~\ref{main:restore}. The residual instance must still be a counterexample. By Lemma~\ref{start:two} and Proposition~\ref{main:event} it gives a price event, with the arithmetic separation of Appendix~\ref{app:start}. Apply Proposition~\ref{main:entry} and Theorem~\ref{selection:frontier}. We consider alternatives (ii) and (iii) first, since both use a full layer of $B$ on $G$.

\paragraph{Distribution of a surplus.} In alternative (ii), $w=r-g>0$ and there are integers $b\ge0$, $0\le E<s$ such that
\[
 b=n+h_F+E,\qquad b\le H(w),\qquad H(w-1)\le b+1-\delta .
\]
Control through $w+1$ in~\eqref{selection:control} bounds $w\rho_i-S'_i$ by $H(w)$ for each $i\in G$. Lemma~\ref{partial:spread} applies with no promotions or transfers. The $E$ higher positions account for exactly the surplus.

\paragraph{A transfer.} In alternative (iii), $w=r-g>0$ and $0\le P=n+h_F-D(w)\le h_F$. The same bound on $G$ holds. For $P\le m$, Lemma~\ref{partial:funded} applies with no promotions. Suppose $P>m$. Put $d'=D(w)$, take the least integer $0\le y\le w$ with $H(y)\ge d'-\delta$, and let $R=w-y$. If $R\le P$, Proposition~\ref{excess:short} applies since $P\le h_F$.

Suppose $R>P$. If $\ell>0$ then $\alpha=a>0$ and some lower agent attains the original maximum bid. Thus $m_0\ge1$, $A<A_0$ and
\[
 d'\ge n\ge n_0=A_0-A+m_0\ell>\ell .
\]
Consequently Proposition~\ref{excess:long} applies if $U<h$ or every lower agent satisfies $\rho_i\le d_L$. Otherwise $h\le U$, $m=m_0$ and the set $T_0=\{i\in L_0:\rho_i>v\}$ has size $p_0>0$. We have $m_0+D(r-g)<n+h_F$. The bounds for Proposition~\ref{premium:integer} follow from Lemma~\ref{selection:range} since $r\le r_0$. It finishes whenever
\[
 n+h_F\le p_0d_L+D(r-p_0).
\]
When this inequality fails, Proposition~\ref{promotion:between} completes the allocation after changing the lower positions. This exhausts alternative (iii).

\paragraph{The second crossing.} In alternative (i), the parameters satisfy~\eqref{main:second} with $w=r\ge2$. There is control through $w$ and the price bounds~\eqref{main:low}--\eqref{main:round} hold. If $w\le g$ apply Theorem~\ref{short:main}. If $w>g$ apply Proposition~\ref{second:large}, for which $d_L\ge2$ follows from $v>1$. Both constructions include the terminal transfer of Appendix~\ref{app:terminal} when required. Thus every alternative gives a complete EFX allocation.

Each completion already includes the $j$ reserved ordinary layers, by Lemma~\ref{partial:restore} or the allowance in~\eqref{second:ordinary}. In the latter case an observer $i\in F$ gains $j$ while a remainder of a target in $G$ already containing $B$ gains only $j\rho_i$. Thus restoration covers a gap of up to $j(1-\rho_i)$. It remains to return the original favorite layers in reverse order by Lemma~\ref{main:restore}. Finally, a violation of~\eqref{main:efx} in the initial instance would be a strict comparison preserved by the perturbation. This contradicts the verified inequalities for the perturbed instance.
\end{proof}

\section{Discussion}

After we choose the scarce type $C$, a single ratio describes each agent's preferences over $A$ and $B$. For an agent $i\in F$, this ratio is the slope of her bid and lies strictly between zero and one. Thus, offering one more copy of $B$ increases the maximum saving by at most one copy of $A$ (Lemma~\ref{main:unit}). We use this bound to choose the last layer in~\eqref{main:last}. With four types of goods, even after fixing one scarce type we would have to decide how to combine two other types to compensate an agent for giving up copies of $A$. It would be interesting to determine whether a complete EFX allocation always exists in this case.

\phantomsection\label{sec:lean}
\paragraph{Formal verification.}
We formalized Theorem~\ref{main:exist} in Lean~4.24.0 with mathlib~4.24.0.
In \href{https://github.com/ilyazgonnik/efx3/blob/eb3f134d18f7d9fd929ead10168ae30a1121a0095d84fc948bfc9ee388745554/EFX/Completion.lean#L36-L41}{\texttt{EFX.exists\_complete\_efx}},
the three types are indexed by \texttt{Fin 3}; setting unused stocks to zero
covers instances with fewer types. For any finite nonempty set of agents and
nonnegative real valuations, the theorem gives an allocation that exhausts
each stock and satisfies~\eqref{main:efx} for every $p$ with $X_{jp}>0$,
including those with $v_{ip}=0$.

The formalization is in \href{https://github.com/ilyazgonnik/efx3}{\texttt{ilyazgonnik/efx3}} at
commit \href{https://github.com/ilyazgonnik/efx3/commit/eb3f134d18f7d9fd929ead10168ae30a1121a0095d84fc948bfc9ee388745554}{\texttt{eb3f134d18f7d9fd929ead10168ae30a1121a009}}.
The only axioms used by the theorem are \texttt{propext}, \texttt{Classical.choice}, and \texttt{Quot.sound}.
See \href{https://github.com/ilyazgonnik/efx3/blob/eb3f134d18f7d9fd929ead10168ae30a1121a0095d84fc948bfc9ee388745554/VERIFY.md}{\texttt{VERIFY.md}} for instructions on how to
\href{https://github.com/ilyazgonnik/efx3/blob/eb3f134d18f7d9fd929ead10168ae30a1121a0095d84fc948bfc9ee388745554/Audit.lean}{inspect the axiom dependencies} and
\href{https://github.com/ilyazgonnik/efx3/blob/eb3f134d18f7d9fd929ead10168ae30a1121a0095d84fc948bfc9ee388745554/Replay.lean}{replay the proof in the Lean kernel}.

\begingroup
\raggedright
\pdfbookmark[1]{References}{refs}

\endgroup

\begintechnical
\section*{Technical Appendices}\label{guide:app}
\pdfbookmark[1]{Guide to the appendices}{guide}
Appendix~\ref{app:start} reduces the problem to a price event. Theorem~\ref{selection:frontier} classifies the cases that remain after the price adjustments. For the proof of Theorem~\ref{main:exist}, the three cases are treated in Section~\ref{sec:proof}.

\newcommand{\guideentry}[2]{\ref{app:#1}&\hyperref[app:#1]{#2}&\pageref{app:#1}\\}
\begin{center}
\renewcommand{\arraystretch}{1.11}
\begin{tabular*}{\linewidth}{@{}l@{\quad}l@{\extracolsep{\fill}}r@{}}
\toprule
 & \textbf{Reduction and price bounds}&\textbf{Page}\\
\midrule
\guideentry{start}{Reduce to a change in the recipients of the scarce good.}
\guideentry{dense}{Treat large stocks and the endpoint of the price sweep.}
\guideentry{first}{Place the first missing copy and derive bounds on the stocks.}
\guideentry{low}{Allocate small stocks of $A$ at a common exchange ratio.}
\guideentry{prices}{Compare the bids and bound the price adjustment.}
\guideentry{ladder}{Cover a consecutive range of integer stocks by varying the positions.}
\guideentry{narrow}{Handle the remaining narrow interval of prices.}
\midrule
 & \textbf{Layer selection and transfers}&\\
\midrule
\guideentry{selection}{Choose the discount and the number of layers.}
\guideentry{partial}{Distribute a partial layer and handle the first crossing.}
\guideentry{minimum}{Extend the allocation to all larger stocks of $A$.}
\guideentry{transfer}{Identify the positions from which a whole unit can be taken.}
\guideentry{premium}{Prove the two-quota lemma and treat an integer crossing.}
\guideentry{promotion}{Change the lower positions when the integer test fails.}
\guideentry{excess}{Handle transfers exceeding the number of positive heights.}
\midrule
 & \textbf{The second crossing and completion}&\\
\midrule
\guideentry{second}{Treat the second crossing when $w>g$.}
\guideentry{short}{Treat the second crossing when $w\le g$.}
\guideentry{circulation}{Reassign bundles while preserving the counts needed for completion.}
\guideentry{terminal}{Recover the individual copies needed to complete the last layer.}
\bottomrule
\end{tabular*}
\end{center}

Appendix~\ref{app:dense} uses Lemmas~\ref{premium:entry} and~\ref{premium:neighbors}. Lemmas~\ref{partial:active} and~\ref{excess:bonus} use Lemma~\ref{premium:flags}. Appendix~\ref{app:selection} uses the constructions in Appendices~\ref{app:partial} and~\ref{app:minimum} to settle cases before the final classification.

\subsection*{Notation}
\begin{center}
\renewcommand{\arraystretch}{1.11}
\begin{tabular}{@{}p{0.22\linewidth}p{0.73\linewidth}@{}}
\toprule
$A,B,k$ & Stocks of the three types, with $k$ copies of $C$.\\
$F,G$ & Agents preferring $A$ or $B$ among these two types, of sizes $f,g$.\\
$\rho_i,\kappa_i$ & Values of $B,C$ after normalizing $A$ to one.\\
$R_i,K_i,\theta_i$ & $\max(1,\rho_i),\ \max(1,\kappa_i),\ \kappa_i/R_i$.\\
$Z,Z_X$ & Initial top $k$ by $\theta_i$ and the recipients of $C$ at the event.\\
$s,h_F,k_G$ & $|F\setminus Z_X|,\ |F\cap Z_X|,\ |G\cap Z_X|$.\\
$L_0,U_0$ & Lower and upper ordinary positions in $G$, of sizes $m_0,e$.\\
$q,U,h$ & Prices of $qB$, $(q+1)B$, and $C$ at the event, with $U=q+t$.\\
$M,\delta$ & $\lceil h\rceil,\ M-h$.\\
$S_i,S'_i$ & Surplus at the event and after changing the lower price.\\
$Q,v,d_L$ & $q-\alpha,\ h-Q,\ \lceil v\rceil$.\\
$H(z),D(z)$ & $\max_{i\in F}(z\rho_i-S_i),\ \lfloor H(z)+\delta\rfloor$.\\
$j,\widehat A,n_0$ & Number of layers reserved, reference cost in $A$, and initial deficit $\widehat A-A$.\\
$r_0,r,n$ & $B-qm_0-(q+1)e,\ r_0-jg,\ \widehat A-A+jf$.\\
\bottomrule
\end{tabular}
\end{center}

\clearpage
\section{From arbitrary stocks to a price event}\label{app:start}

We prove Proposition~\ref{main:event}. We first deal with instances in which all agents prefer the same ordinary type. When both preferences occur, a bound on the sizes of ordinary bundles settles the case of small stocks. The price sweep is needed only if one ordinary stock exceeds its bound and the other falls short.

\subsection{A minimum-price rule}

\begin{lemma}\label{start:fill}
Suppose that in rows $u_i$ a good $A$ has value one and all goods present have value at least one. Suppose a partial EFX allocation $Y$ has prices $p_j$ and numbers $\sigma_i$ with
\[
 u_i(Y_j)\le p_j+\sigma_i,\qquad u_i(Y_i)=p_i+\sigma_i.
\]
One may append any number of copies of $A$, successively choosing a cheapest bundle and increasing its price by one.
\end{lemma}
\begin{proof}
Adding the same surplus to the observer's own price and the minimum price shows that she weakly prefers her own bundle to a cheapest one. Removing any item after the addition leaves at most the previous value of the target. The two displayed comparisons persist, since all rows value the increment equally.
\end{proof}

\begin{lemma}\label{start:two}
With two types of goods a complete EFX allocation exists. If there are fewer copies of one type than agents choosing it as a favorite, each bundle can be made to contain at most one such copy.
\end{lemma}
\begin{proof}
Fix the designated favorites, breaking ties in favor of the type in shortage if the second assertion is invoked. Perturb to strictly positive values preserving these choices and every strict bundle comparison, as in Section~\ref{start:grid}. Set aside favorite layers by Lemma~\ref{main:restore} until a shortage occurs, say of $C$, and normalize the value of $A$ to one. Give each of the $k$ agents with highest ratios $\kappa_i$ one copy of $C$. For $k=0$ simply divide $A$ as evenly as possible.

Otherwise let $p\ge1$ be the smallest winning ratio. Temporarily raise all ratios below one to one. Price the singletons at $p$ and empty bundles at zero, with $\sigma_i=(\kappa_i-p)_+$. A winner earns her price plus surplus, and a loser values a singleton at most at its price. Apply Lemma~\ref{start:fill}. Undoing the temporary raises preserves EFX because no agent whose value was raised owns $C$. Restore the reserved layers in reverse order. The resulting allocation is EFX for the original values too: any strict violation would have persisted under the perturbation. If there was a shortage from the start, no layer was removed, so the bound of one scarce copy per bundle remains valid.
\end{proof}

\subsection{When all agents agree on $A$ versus $B$}

\begin{theorem}\label{start:common}
Suppose $0<k<|N|$, all values are positive, and either $F$ or $G$ is empty under strict rankings. If at least $k$ agents rank $C$ first, there is a complete EFX allocation.
\end{theorem}
\begin{proof}
Interchange $A,B$ and renormalize if necessary so that $\rho_i>1$ for all $i$. If $B=0$, Lemma~\ref{start:two} applies to $A,C$. Henceforth $B>0$.

We assign $B$ and $C$ first. To add $A$ later to unenvied bundles, we temporarily raise the value of $C$ to one whenever it is smaller.

Call agents with $\kappa_i>\rho_i$ \emph{fans}. Use the raised rows $(1,\rho_i,K_i)$, where $K_i=\max(1,\kappa_i)$. Perturb $\rho_i,K_i$ arbitrarily little, keeping both above one, preserving $K_i>\rho_i$ for fans, and keeping $K_i$ on each originally raised row below its $\rho_i$ and every fan's $K_j$. We identify assignments giving each agent the same count vector. Require distinct $\rho_i$ and distinct total values for distinct assignments of bundles consisting of at most $B$ copies of $B$ and at most one $C$ per agent. Each forbidden equality defines a proper hyperplane. Indeed, in the sum of utilities the coefficients of an agent's two variables are precisely the two counts in her bundle. There are only finitely many such equalities.

Put $m=|N|-k$ and $B=(m+k)q+e$ with $0\le e<m+k$. For each integer
\[
             0\le t\le t_* = kq+\max(0,e-m)
\]
distribute $B-t$ copies evenly among $m$ ordinary positions and $t$ copies evenly among $k$ positions each carrying one $C$. Within each class counts differ by at most one. At each $t$ assign the positions to maximize the sum of the agents' utilities. Our perturbation makes this assignment unique up to identical bundles. Every ordinary position has at least as many copies of $B$ as every position carrying $C$. This holds at $t_*$, where the larger counts go first to ordinary positions. Moving backwards can only increase ordinary counts and decrease counts in the other class.

We track which class can witness an EFX violation as the counts change. In this proof let $M$ denote the largest ordinary count. An ordinary agent can fail EFX only on removing $B$ from a position carrying $C$. An owner of $C$ can fail only if she strictly prefers $(M-1)B$ to her own bundle. Indeed, balance within her class covers every deletion of $B$ there. Deleting $C$ leaves at most $M-1$ copies of $B$ unless all ordinary counts are $M$ and some $C$ position has $M$ as well. Then failure requires an owner $i$ with $M-1$ copies and $K_i<\rho_i$. A fan $j$ must be ordinary since $i$ is not a fan, and swapping them gains $(K_j-\rho_j)+(\rho_i-K_i)>0$.

No ordinary agent fails at zero, and no owner of $C$ fails at $t_*$ since each has at least $M-1$ copies of $B$. Suppose every assignment fails. At the first index with an ordinary failure, the preceding assignment must then have a failure in the other class. Choose a failing owner $i$ of $C$ in the earlier assignment and a failing ordinary agent $j$ in the later one. We will show that these two failures are incompatible with optimality at adjacent indices.

\paragraph{Four possible positions.}
At the earlier index put $a=M-1$ and let $b$ be the smallest count on a $C$ position. The next step lowers a largest ordinary count and raises a smallest count on $C$. In each row subtract $a\rho_i$ and put $D_i=K_i-(a-b)\rho_i$. These rowwise shifts preserve all comparisons. Both assignments use only the four columns
\[
\begin{array}{c|cccc}
 &O_0&O_1&Z_0&Z_1\\ \hline
 \text{bundle}&aB&(a+1)B&bB+C&(b+1)B+C\\
 \text{net value}&0&\rho_i&D_i&D_i+\rho_i .
\end{array}
\]
Agent $i$ prefers $O_0$ to her earlier position. Agent $j$ prefers $Z_0$ to her later position, since the later maximum on $C$ is $b+1$. Thus $D_i<0<D_j$.

Any earlier ordinary agent $l$ with $D_l>0$ holds $O_1$, and $i$ holds $Z_0$. Otherwise exchanging them strictly increases the sum, either because $l$ has $O_0$ or because both have the upper position in their class. Swapping $O_1$ and $Z_0$ between $l$ and $i$ changes total value by $D_l-D_i+\rho_i-\rho_l$. Strict optimality makes this negative, so
\[
 0<D_l-D_i<\rho_l-\rho_i .
\]
Symmetrically any later owner $l$ of $C$ with $D_l<0$ holds $Z_1$, $j$ holds $O_0$, and $0<D_j-D_l<\rho_l-\rho_j$. Indeed exchanging $O$ and $Z$, subtracting $D_i$ in each row, and reversing time replaces $D_i$ by $-D_i$ with the same hypotheses. If both witnesses stay in their classes, applying each inequality to the other witness gives opposite strict orderings of their ratios.

\paragraph{The graph of changes.}
To understand changes of class, take the four columns as vertices. For each agent who changes columns draw an edge from her earlier column to her later one. The multigraph is acyclic. Indeed, a cycle would preserve the number of positions in every column. We could perform just those changes in the earlier assignment or undo them in the later assignment. The two gains are opposite, contradicting strict optimality. Net outflow is one at $O_1,Z_0$ and minus one at $O_0,Z_1$.

Suppose $i$ changes class and $j$ stays ordinary. Then $i,j$ held $Z_0,O_1$, respectively, with $\rho_j>\rho_i$ and $D_j<\rho_j$. Thus $j$ must now hold $O_0$ to fail, and $i$ also holds $O_0$ since otherwise the extra $B$ would go to the smaller ratio. Since the net inflow is only one, two incoming edges require an edge leaving $O_0$, necessarily to $Z_1$ by acyclicity. Its agent $l$ earlier had $D_l<D_i$ by comparison with $i$ and $\rho_l<\rho_j$ by comparison with $j$. This contradicts the later inequality for $D_l<0$. Symmetry excludes just $j$ changing class.

If both change class, at least two agents move from $Z$ to $O$, so at least two move the other way. Fix a topological order. All edges across any cut between consecutive vertices point forward, so the cut size equals the total net outflow of the prefix. The three cut sizes are $1,0,1$ or $1,2,1$. Each edge contributes once for every cut it crosses. With at least four edges only the second pattern is possible, and every edge must join consecutive vertices. All four edges change class, so the only patterns are
\[
 O_1\longrightarrow Z_0\xrightarrow{\ 2\ } O_0\longrightarrow Z_1,
 \qquad Z_0\longrightarrow O_1\xrightarrow{\ 2\ } Z_1\longrightarrow O_0 ,
\]
where $2$ denotes parallel edges. The agents on the two outer edges start in the same class and end together in the other class. The extra $B$ changes hands between them, although optimality requires that it go to the agent with larger $\rho$ both times. This contradiction proves existence of an EFX assignment.

\paragraph{Restoring the rows.}
To undo the temporary increase in values, we first check that no originally raised agent $i$ holds $C$ in that assignment. Otherwise $K_i<\rho_i$ and EFX against a largest ordinary position force its count to be at least $M-1$. An ordinary fan $j$ has the same count or one more. Swapping gains $K_j-K_i>0$ or $(K_j-\rho_j)+(\rho_i-K_i)>0$, respectively.

Add the $A$ copies one at a time. Total value stays maximal over permutations, since the added contribution is the same for every permutation. Thus strict envy has no directed cycle, and a position with no incoming arrow exists. Adding $A$ there preserves EFX since $A$ is cheapest. There are only finitely many allocations, so we can take a subsequence with constant allocation as the perturbations vanish. The weak EFX inequalities pass to the limit. Restoring $\kappa_i$ leaves each owner's value unchanged and can only lower deletion values.
\end{proof}

\subsection{A bound on the size of ordinary bundles}

We call agents who receive no $C$ \emph{ordinary}. If their bundles have at most $D$ goods each, an agent who values a single $C$ at least as much as any $D-1$ ordinary goods satisfies all her EFX comparisons.

\begin{lemma}\label{start:sparse}
Fix a set of $k$ singleton recipients of $C$, each with $\theta_i\ge D-1$ for an integer $D\ge1$. Among the other agents let $s_1,s_2$ prefer $A,B$, respectively. If $A\le Ds_1$ and $B\le Ds_2$, the ordinary agents can receive a complete EFX division of $A,B$ of bundle size at most $D$. Together these bundles and the singletons are EFX.
\end{lemma}
\begin{proof}
If one group is empty, its stock vanishes and we balance the other stock. Otherwise relabel the ordinary types and renormalize if necessary to arrange $B/s_2\le A/s_1$. Write $B=us_2+e_1$ with $0\le e_1<s_2$. Give each ordinary agent $u$ copies of her preferred type, and one further $B$ to each of the $e_1$ agents in the second group with highest ratios. Temporarily raise the first group's value of type B to one. In the resulting rows $(1,R_i)$ each observer earns at least $uR_i$, and every deletion leaves at most this amount. Give each initial bundle price $u$, plus $p$ for an extra copy, where $p\ge1$ separates the upper ratios from the others. The surplus is $u(R_i-1)+(R_i-p)_+$. For $e_1=0$ take $p$ above all ratios.

Apply Lemma~\ref{start:fill} to the remaining $A$. While a copy remains, the total stock bound forces some first-group bundle to cost less than $D$, since in that group the price equals the number of items. Every bundle has price at least its size, so a cheapest bundle has at most $D-1$ items before the addition. Restoring true values leaves own utilities unchanged and can only decrease the values of remainders. A singleton owner values her own bundle at least as highly as any $D-1$ ordinary items, and deleting from a singleton leaves zero.
\end{proof}

\subsection{Separating arithmetic equalities}\label{start:grid}
It suffices to handle positive rational profiles in general position. For fixed stocks only finitely many comparisons of bundles are possible. Preserving all strict comparisons, including those after deletion, gives a relatively open neighborhood containing positive rational points. A violation of EFX in the original instance would persist throughout this neighborhood. The same argument works for the smaller stocks obtained by removing complete layers.

First choose strictly positive values with strict rankings in this neighborhood, and set aside the favorite layers. In the residual three-type problem, label the scarce type $C$ and the ordinary types provisionally $A,B$. Normalize by $A$ and choose distinct $\rho_i$ and distinct nonintegral $\theta_i$ by an arbitrarily small further perturbation preserving the rankings. Let $Z$ index the $k$ greatest ratios $\theta_i$ and put $d=\lfloor\min_{i\in Z}\theta_i\rfloor\ge1$. Restrict to a bounded open neighborhood in which all original strict comparisons, rankings, residual stocks, $Z$ and $d$ are fixed. In the case requiring a sweep, orient $A,B$ as in Section~\ref{start:sweep} now: interchanging them exchanges the ordinary groups but leaves $\theta_i$ unchanged. Renormalize by the chosen $A$. We impose the sweep conditions and the two arithmetic scales only in this orientation.

To follow changes in demand one at a time, we impose additional generic conditions on the sweep below. Between consecutive changes of slope its scores are affine in $t$, with slopes zero or one. Parallel scores are distinct, and no crossing of two scores coincides with another crossing, a change of slope, or an endpoint. We require this only for actual crossings within a stage. Hold the distinct ratios $\rho_i$ fixed and vary the $\kappa_i$ independently. The forbidden events lie in finitely many proper affine hyperplanes, since every score contains its own $\kappa_i$ with coefficient one. Take a rational point outside them.

We also need arithmetic separation after the discount changes. Write $W$ for a common denominator of the normalized rows, taken arbitrarily large by multiplication. Put $L_*=8(k+1)$ and replace
\[
 \kappa_i\longmapsto \kappa_i+\frac{\epsilon_i}{WL_*},
 \qquad \epsilon_i=(2\mathbf1_{i\in Z}-1)
 \begin{cases}2&i\in F,\\1&i\in G.\end{cases}
\]
Choose $W$ large enough to keep all strict conditions above. For bundles in the residual instance, a nonzero difference in the old row was at least $1/W$ in magnitude, while its change is at most $2k/(WL_*)$. To preserve strict comparisons even at the original stock $k_{\rm orig}$ of $C$, take $W=M_0W_0$ with $W_0$ a common denominator before the adjustment and $M_0L_*>2k_{\rm orig}$. The change is then less than $1/W_0$ even for those bundles. We keep the notation $\kappa_i$ for the new ratio. Then $W\rho_i$ is integral, $W\kappa_i$ is nonintegral and $W(\kappa_i-\kappa_j)$ is nonintegral for $i\in G,j\in F$. At scale $\Lambda=WL_*/2$ all $\rho_i$ and all $\kappa_i$ in $F$ become integral, while the $\kappa_i$ in $G$ become half-integers. The coarser scale rules out the additional equalities listed at the end of the sweep proof. The finer scale still distinguishes the two groups after the change of discount in Lemma~\ref{selection:regular}.

\subsection{The sweep and its endpoints}\label{start:sweep}
\begin{proposition}\label{start:event}
After the preceding reductions, either a complete EFX allocation exists, or one obtains an event of the form stated in the main text with $1\le r_0\le q\le d$, $t>1$ and $h\ge d$.
\end{proposition}
\begin{proof}
If either group is empty, apply Theorem~\ref{start:common}. Put $s_0=|F\setminus Z|$ and $m_Z=|G\setminus Z|$. Lemma~\ref{start:sparse} applies if the two ordinary stocks are at most their respective thresholds $(d+1)s_0,(d+1)m_Z$. Proposition~\ref{dense:abundant} applies if both stocks are at least their thresholds. In the remaining case the orientation chosen in Section~\ref{start:grid} gives
\[
 A>(d+1)s_0,\qquad B<(d+1)m_Z .
\]
\par\smallskip\noindent\textit{Following demand.}
For each $q=0,\ldots,d$ lower $t$ from above all $R_i$ to one. Set
\[
 c_i(q,t)=\kappa_i-q(R_i-1)-(R_i-t)_+ .
\]
Give each of the $k$ highest-scoring agents a single $C$. Let $h$ be the lowest winning score. A losing agent in $G$ gets $q+\mathbf1_{\{R_i>t\}}$ copies of $B$. At a tie either adjacent assignment is available. Before the last stage all original winners have scores at least $dR_i-(q+1)(R_i-1)\ge d$. Stop at the first contact $h=d$ during the last stage, if any. Demand starts at zero. At $t=1$ the scores and counts agree with those at the start of the next stage.

\par\smallskip\noindent\textit{When demand equals stock.}
Suppose demand reaches the required $B$ count exactly. Let $s'$ be the number of ordinary $F$ agents. In rows $(1,R_i,K_i)$ the bases $\varnothing,qB,(q+1)B,C$ have prices $0,q,q+t,h$. Each value is bounded by price plus $S_i$, with equality on the assigned role. Here $K_i=\max(1,\kappa_i)$ does not change the maximum surplus because $h\ge1$, and every owner of $C$ has $\kappa_i\ge h$. If $A\ge qs'$, give each empty position $qA$ and raise its price by the same number of units. The price comparisons persist, and each observer now has utility at least $qR_i$, enough for every deletion. Apply Lemma~\ref{start:fill}. Only values of goods absent from the observer's own bundle were raised. If $A<qs'$, use Lemma~\ref{start:sparse} at $D=q+1$ because each winner satisfies $\kappa_i\ge h+q(R_i-1)\ge qR_i$.

\par\smallskip\noindent\textit{The end of the sweep.}
If the stopping level is reached, the assignment on arrival satisfies the role and priority conditions of Proposition~\ref{dense:cut}. In particular no $F$ loser can tie a $G$ winner at score $d$ since $\kappa_j$ on $F$ is nonintegral, and all winners have score at least $d$. Thus that proposition applies if demand is still below stock. If the stopping level is never reached, the final scores are $(d+1)+R_i(\theta_i-d-1)$. Every original winner in $F$ beats any original loser in $G$, whose score is at most its own $\theta_i<d+1$. Thus the final number of $G$ winners is no greater than the original one, and the demand reaches at least $(d+1)m_Z$.

\par\smallskip\noindent\textit{When demand skips the stock.}
At a change of slope an ordinary $G$ position can gain one $B$. At an exchange of winners the outgoing agent's falling score meets a stationary score. The outgoing agent therefore takes an upper $G$ position. If the incoming winner is also in $G$, she leaves a lower position and the net gain is one. Otherwise the incoming winner $J$ leaves an empty position and the gain is $q+1$. Only this last change can skip a positive integer. Retain the assignment just before the change and denote the outgoing winner by $I$. Then
\[
 R_I>t>1,\qquad h=\kappa_J,\qquad \kappa_I=(q+1)R_I+h-q-t,\qquad
 B=q m_0+(q+1)e+r_0,\quad 1\le r_0\le q.
\]
The arithmetic separation above gives $h\notin\mathbb Z$, $h\ne q+t$ and $R_i\ne t$ for $i\in G$ by multiplying these equations by $W$. In particular $h>q$. This is the required event.
\end{proof}

\nextappendix
\section{Large stocks and the end of the price sweep}\label{app:dense}

The two cases left at the endpoints of Appendix~\ref{app:start} require us to prescribe two counts simultaneously: the number of agents who receive an extra $B$ and the number who receive $C$. We use the quota lemmas of Appendix~\ref{app:premium}. A \emph{mark} gives an agent one extra $B$. A \emph{title} specifies whether she receives $C$, with the convention stated in each construction.

\subsection{Two neighboring depths}\label{dense:depths}

\begin{proposition}\label{dense:abundant}
Suppose \(f,g>0\). For some integer \(d\ge1\) let \(Z\) have size \(k\), with \(\theta_i\ge d\) on \(Z\) and \(\theta_i\le d+1\) off \(Z\). If
\[
 A\ge(d+1)|F\setminus Z|,\qquad B\ge(d+1)|G\setminus Z|,
\]
then a complete EFX allocation exists.
\end{proposition}

\begin{proof}
Write \(c_F=|F\cap Z|\), \(c_G=|G\cap Z|\), \(m_F=f-c_F\) and \(m_G=g-c_G\). Counting each copy of \(C\) as \(d\) units of its owner's preferred ordinary type gives effective stocks
\[
 A^*=A+dc_F\ge df+m_F,\qquad B^*=B+dc_G\ge dg+m_G .
\]
If necessary, interchange \(A,B\) and the two groups, then normalize again so that \(B^*/g\le A^*/f\). This leaves every \(\theta_i\) unchanged. Write \(B^*=qg+e\), \(0\le e<g\). Then \(q\ge d,\ A^*\ge qf\), and \(q=d\) implies \(e\ge m_G\).

\paragraph{A common last layer.}
First suppose \(A^*=qf+x\) with \(0\le x<f\), so both effective stocks give the same number of full layers. Give each ordinary agent (outside \(Z\)) \(q\) items of her preferred ordinary type and each member of \(Z\) one \(C\) and \(q-d\) preferred items. Exactly \(x\) copies of \(A\) and \(e\) of \(B\) remain. Give at most one more item per agent. If \(x+e\le m_F+m_G\), use distinct ordinary agents. Otherwise give each ordinary agent an extra, using preferred items as far as possible. If both groups have enough preferred extras for their ordinary agents, distribute each surplus to distinct \(C\) holders of its own group. This fits since \(x<f\) and \(e<g\).

When \(x+e>m_F+m_G\) and one group runs short, call it \(L\) and the other group \(H\). Use the preferred type of \(H\) to cover the shortage in \(L\), then give all remaining extras to distinct \(C\) holders in \(H\). Their number suffices since the extras of that type were fewer than \(|H|\) and all ordinary agents in \(H\) received one. Here \(q>d\), since at \(q=d\) the stock bounds give both \(x\ge m_F\) and \(e\ge m_G\).

To check EFX divide row \(i\) by \(R_i\), so a preferred ordinary item is worth one. Every agent receives value at least \(q\). A remainder without \(C\) contains at most \(q\) items. A remainder with \(C\) contains at most \(q-d\) other items, so every holder of \(C\) values her own bundle at least as highly. For an ordinary observer \(\theta_i\le d+1\). Without an extra at the target, a deletion retaining \(C\), when possible, costs at most \(d+1+(q-d-1)=q\). With the extra it costs at most \(q+1\). In the latter case all ordinary agents received extras. A preferred extra brings the observer to \(q+1\). Only an observer in \(L\) can receive a less preferred extra, worth \(\lambda_i=\min(1,\rho_i)/R_i\). In that case the target with \(C\) and an extra is in \(H\), with every companion of the type preferred by \(H\). The remainder costs at most
\[
 d+1+(q-d)\lambda_i\le q+\lambda_i,
\]
where the inequality uses the strict depth bound in the shortage case. The right side is the observer's own value, proving EFX.

\paragraph{Choosing a depth.}
Now suppose \(A^*\ge(q+1)f\), so the first group has at least one more full layer available. Return to units of \(A\). Keep the recipients in \(Z\cap F\) fixed and retain the count \(c_G\) on \(G\) while allowing the recipients there to change. The quantity \(\Delta_i=\kappa_i-dR_i\) measures the gain from substituting one scarce item for a full block of preferred items. We allow the block to grow by one.

On \(G\) let \(W\) be the set of marked agents and \(T\) the set receiving \(C\), with \(|T|=c_G\). Agent \(j\in G\) will receive
\[
 T_j=\bigl(u-(d+\nu)\mathbf1_{j\in T}+\mathbf1_{j\in W}\bigr)B
          +\mathbf1_{j\in T}C .
\]
Here \(u\) counts the B copies at an unmarked ordinary position. In Definition~\ref{premium:priced} use mark score \(x_i=R_i\) and one of the two rows below. The last two columns give the title score and the set of title holders. In the second row a title means going without \(C\). We recompute the base count and the mark count because each scarce item then replaces one more ordinary item.
\[
\begin{array}{c|c|c|c|c}
 \nu & u & |W| & d_i & C_* \\ \hline
 0 & q & e & \Delta_i & T\\
 1 & q+\mathbf1_{e\ge m_G} & (e+c_G)\bmod g & R_i-\Delta_i & G\setminus T
\end{array}
\]
Indeed, \(\Delta_i\ge0\) on \(Z\cap G\) and \(\Delta_i\le R_i\) on \(G\setminus Z\). If \(e<m_G\), apply Lemma~\ref{premium:neighbors} with scores \(\Delta_i\), set \(Z\cap G\), and \(e\) marks in the first choice. If \(e\ge m_G\), start instead with scores \(R_i-\Delta_i\), set \(G\setminus Z\), and \(e-m_G\) marks. The same lemma applies because \((e-m_G)+m_G=e<g\), and reversal gives \(e\) marks, \(g-m_G=c_G\) titles and scores \(R_i-(R_i-\Delta_i)=\Delta_i\), as in the first row. Thus one row works with \(p\ge1\) and \(p\ge y\ge0\). In either row
\[
 u\ge d+\nu,\qquad gu+|W|=B+(d+\nu)c_G,\qquad
 (u+1-\nu)f\le A^*.
\]
For the first inequality recall that \(e<m_G\) forces \(q>d\). The middle identity accounts for the entire stock of \(B\). The last inequality leaves enough items to start the other group.

The charge \(\pi_j\) is zero off \(W\), \(p\) on \(W\cap C_*\) and \(p-y\) on \(W\setminus C_*\). Thus \(\pi_j\ge0\), with
\[
 \pi_j\ge\nu\quad(j\in W\setminus T),\qquad
 \pi_j\ge1-\nu\quad(j\in W\cap T).
\]
Each \(i\in G\) receives a bundle maximizing the value of \(T_j\) less \(\pi_j\) among all four combinations of a mark and a title. In fact, relative to \(uR_i\) the gain for taking \(C\) is \(\Delta_i-\nu R_i\), so reversing the decision for \(\nu=1\) changes all net scores by the same row constant. Both unmarked alternatives are available at zero charge. A recipient \(i\in T\) must have \(\Delta_i\ge0\). At \(\nu=0\) this is the title condition. At \(\nu=1\) that agent's own gain over \(uR_i\), net of charge, is at most \(\Delta_i\) and at least zero.

For the rest of the proof use the raised rows \(\widehat v_i=(1,R_i,K_i)\), so type A has minimum value. Write \(l=u-d-\nu\) for the number of B copies accompanying a scarce item in an unmarked bundle. For \(i,j\in G\) we have
\begin{equation}\label{dense:net}
 \widehat v_i(T_i)-\pi_i
 \ \ge\ \max\{uR_i,\ lR_i+K_i,\ \widehat v_i(T_j)-\pi_j\}.
\end{equation}
Only \(\kappa_i<1\) needs checking after the increase. Such an agent has no \(C\). An unmarked \(C\) bundle then costs \(lR_i+1\le uR_i\). A marked one costs at most \((l+1)R_i+1-(1-\nu)\le uR_i\) after the charge. This proves~\eqref{dense:net}.

\paragraph{Starting the allocation.}
Give \(G\) the bundles \(T_j\). In \(F\), give ordinary agents \(u+1-\nu\) copies of \(A\), and each member of \(Z\cap F\) one \(C\) with \(u-d\) copies of \(A\). This uses exactly \(k\) copies of \(C\) overall and at most \((u+1-\nu)f-dc_F\le A\) copies of \(A\). Every agent's own value is at least both \(uR_i\) and \(lR_i+K_i\). For \(G\) use~\eqref{dense:net}. In \(F\), \(R_i=1\), ordinary agents satisfy \(K_i\le d+1\), and recipients of \(C\) satisfy \(K_i\ge d\). Every deletion leaving \(C\) leaves at most \(l\) companions, and every other deletion leaves at most \(u\) items. Hence the allocation is EFX.

\paragraph{The order of equal prices.}
Let \(a_j\) be the current number of copies of \(A\) at \(j\). At each step give one \(A\) to an agent with lexicographically least pair \((a_j+P_j,o_j)\). Among agents with the same price, the smaller priority number wins. Break any remaining ties arbitrarily. Use
\[
\begin{array}{c|ccc}
 j & F\setminus Z & F\cap Z & G\\ \hline
 P_j & 0 & d+\nu & u+\pi_j\\
 o_j & \nu & 1-\nu & 2
\end{array}
\]
We show that if \(i\) strictly envies \(j\), then the pair at \(i\) is lexicographically smaller. Thus nobody can envy the selected agent. For \(i\in G\) the first coordinate is strictly smaller. Within \(G\) this is~\eqref{dense:net}. For a target in \(F\), the same bound gives own value at least \(a_i+P_i\) and also at least \(a_i+P_i-(d+\nu)+K_i\), which handles the two target types.

Within \(F\) the claim is immediate for equal \(C\) counts. From an ordinary agent to a \(C\) holder, strict envy implies \(a_i\le a_j+d\) by integrality. Equality of first coordinates can then occur only at \(\nu=0\), when the ordinary agent is earlier. In the reverse direction strict envy gives \(a_i+d+1\le a_j\). Now equality requires \(\nu=1\), when the \(C\) holder is earlier.

Finally take \(i\in F,\ j\in G\), and let \(b_j\) count the copies of \(B\) at \(j\). The charge bounds give
\[
 P_j\ge b_j-1+\nu\quad(j\notin T),\qquad
 P_j\ge b_j+d\quad(j\in T).
\]
For \(j\notin T\), strict envy implies \(a_i+d\mathbf1_{i\in Z}\le a_j+b_j-1\). For \(j\in T\), it implies \(a_i\le a_j+b_j+d\) when \(i\notin Z\), and \(a_i\le a_j+b_j-1\) when \(i\in Z\). Thus \(a_i+P_i\le a_j+P_j\), and \(G\) comes last at equality.

The selected bundle is therefore unenvied. Since \(A\) has minimum value in every raised row, deleting any item after the addition leaves value at most that of the old bundle. This maintains EFX until the stock is exhausted. Returning to the true rows preserves EFX because only \(G\) received \(B\), and every \(C\) recipient has \(\kappa_i\ge1\). Thus each own value is unchanged, while values of other agents' remainders can only decrease.
\end{proof}

\subsection{The cutoff at the last depth}

Suppose the sweep reaches $h=d$ before demand exhausts the stock of $B$. We keep the number of $C$ owners in each group fixed but allow some of them to receive a $B$ as well.

\begin{proposition}\label{dense:cut}
Let \(d\ge1\) be integral and let \(Z\) have size \(k\) with \(\theta_i\ge\beta\) on \(Z\) and \(\theta_i\le\beta\) elsewhere, where \(d\le\beta<d+1\). At \(q=h=d,\ t\ge1\), let \(X\) have \(k\) holders \(Z_X\) of \(C\) and upper set \(U_0\subseteq G\) disjoint from \(Z_X\). Each agent maximizes the scores
\[
 0\quad\text{(lower)},\qquad R_i-t\quad\text{(upper)},\qquad
 \Delta_i=\kappa_i-dR_i\quad(C).
\]
Suppose \(\kappa_j<d+\Delta_i\) whenever \(i\in G\cap Z_X,\ j\in F\setminus Z_X\), as in the priority rule of the sweep. If
\[
 A\ge(d+1)|F\setminus Z|,\qquad
 d|G\setminus Z_X|+|U_0|< B <(d+1)|G\setminus Z|,
\]
then there is a complete EFX allocation.
\end{proposition}

\begin{proof}
Put \(m=|G\setminus Z_X|\). Comparing the current set of recipients with the initial set of highest ratios, we claim \(m\ge |G\setminus Z|\). Otherwise there are \(i\in G\cap(Z_X\setminus Z)\) and \(j\in F\cap(Z\setminus Z_X)\), since the two owner sets have equal size. The lower choice at \(j\) gives \(\beta\le\kappa_j\le d\), so \(\beta=d=\kappa_j\). Then \(\Delta_i\le0\), contradicting the strict priority inequality. Consequently
\[
 |F\setminus Z_X|\le |F\setminus Z|,\qquad
 |U_0|<E:=B-dm<m .
\]

Seek a priced choice as in Definition~\ref{premium:priced} on \(G\) with \(x_i=R_i,\ d_i=\Delta_i\), requesting \(E\) marks and \(g-m\) titles. A mark accounts for one ordinary item left after the base allocation. Here a title means receiving the scarce item. The agents in the old upper set \(U_0\) have the largest gains \(R_i-\max(0,\Delta_i)\). They are at least \(t\) there, at most \(t\) elsewhere, by the maximizing comparisons. Extend it to a set of \(E\) largest gains. Outside it, every strictly positive \(\Delta_i\) occurs in \(Z_X\), while on \(G\cap Z_X\) all \(\Delta_i\) are nonnegative. Lemma~\ref{premium:entry} gives the priced choice. Write \(W\) for its marks and \(T\) for its titles.

Because \(E+g-m<g\), some member of \(G\) has neither mark nor title. This agent has \(\Delta_i\le0\), hence \(p\ge R_i+y\ge1+y\). Every agent in \(F\) bids at most \(1+y\), so the priced choice extends to all agents by retaining \(Z_X\cap F\) as title holders in \(F\) and giving no marks there. Indeed, on \(F\) the upper score is \(1-t\le0\), so a winner has \(\Delta_i\ge0\) and a loser has \(\Delta_i\le0\). All title holders have \(\kappa_i\ge dR_i\ge1\). Replacing \(\kappa_i\) by \(K_i\) changes no bid and keeps the choices valid, since a changed score increases at most to zero.

Give one \(C\) to each agent in \(S=T\cup(Z_X\cap F)\). Give everyone else \(d\) preferred items, and add a \(B\) at each mark. The counts are \(d|F\setminus Z_X|\le A,\ dm+E=B,\ |S|=k\). Denote this allocation by \(Y\), and write \(\pi_j\) for the mark charge as before. In raised rows,
\[
 \widehat v_i(Y_j)\le dR_i+\mathbf1_{j\in W}R_i+
                     \mathbf1_{j\in S}(K_i-dR_i),
\]
with equality for \(i=j\). The only overestimate possible is valuing \(dA\) at \(dR_i\). Maximization after charges and the two unmarked options give
\[
 \widehat v_i(Y_i)-\pi_i\ge
 \max\{\widehat v_i(Y_j)-\pi_j,\ dR_i,\ K_i\}.
\]
Charges are nonnegative. Every deletion leaves at most \(d\) ordinary items or just \(C\), proving EFX. After adding \(a_j\) copies of \(A\) at each \(j\), strict envy can only point toward a larger \(\pi_j+a_j\). Give each successive \(A\) to an agent minimizing this sum, starting with every \(a_j=0\). As above, every addition preserves EFX and the return to true values leaves own values unchanged.
\end{proof}

\nextappendix
\section{The first missing copy and stock bounds}\label{app:first}

Fix the assignment immediately before a jump. We first bound the stocks for which a size constraint on ordinary bundles suffices. We then handle $r_0=1$ for every stock of $A$.

Write $g_0=m_0+e$ for the number of ordinary agents in $G$.
The number in $F$ is $s\ge1$. Recall that
\[
 B=qg_0+e+r_0,\qquad 1\le r_0\le q\le h,\qquad t\ge1 .
\]
Each original $C$ owner $i$ values her singleton at $\kappa_i=h+S_i\ge qR_i$.
Thus any EFX assignment of the two other types to the ordinary
agents, with at most $q+1$ items per bundle, extends to the whole
population by keeping those $C$ singletons. In fact a deletion on
the ordinary side leaves at most $q$ items, and a singleton leaves
nothing.

\subsection{Allowing extra copies on one side}

Lemma~\ref{start:sparse} bounds the two stocks separately. A smaller stock of $A$ allows us to increase the bound on $B$ as follows.

\begin{lemma}\label{first:cap}
Assume strictly positive values as in Section~\ref{start:grid}. Consider a nonempty group with $s$ agents preferring $A$ to $B$
and $g_0$ preferring $B$ to $A$. Either count can vanish.
For a nonnegative integer $D_*$, there is a complete two-type
EFX allocation of size at most $D_*$ per agent whenever
$A\le D_*s$ and $B\le D_*g_0$. The same conclusion holds if,
for some integer $z\ge0$,
\begin{equation}\label{first:asym}
 A+zs<D_*s,\qquad B\le D_*g_0+z .
\end{equation}
\end{lemma}
\begin{proof}
For $D_*=0$ the first bounds force $A=B=0$, so empty bundles suffice,
and the strict inequality in \eqref{first:asym} is impossible.
For $D_*\ge1$ the first statement follows from Lemma~\ref{start:sparse}.
We prove the second by induction on $D_*$. The strict inequality
implies $s>0$ and $z<D_*$. When $B<g_0$ the first statement applies.

Suppose $A<s$. Use the two-type construction of Lemma~\ref{start:two}
with $A$ as the scarce type. It places at most one $A$ per agent.
There are then at least $g_0+1$ agents without an $A$, and
$B\le D_*g_0+z<D_*(g_0+1)$. At least one of these agents holds fewer than
$D_*$ copies of $B$. A bundle larger than $D_*$ would leave at
least $D_*$ copies of $B$ after deleting its $A$ if present,
or otherwise one $B$. Since the agent just identified values $B$
positively, she would strictly prefer this remainder to her own
bundle, contradicting EFX.

In the remaining case $A\ge s$, $B\ge g_0$. Reserve one favorite
per agent. The reduced stocks satisfy
\[
 (A-s)+zs<(D_*-1)s,\qquad B-g_0\le(D_*-1)g_0+z .
\]
By induction there is an EFX allocation of the reduced stocks with at most $D_*-1$ goods per bundle. Restoring the layer preserves EFX by Lemma~\ref{main:restore} and increases each bundle size by one.
\end{proof}

\begin{corollary}\label{first:sparse}
Keep $Z_X$ as the set of $C$ owners. Completion follows if
$A\le(q+1)s$ and $B\le(q+1)g_0$, or if
\[
 A+zs<(q+1)s,\qquad B\le(q+1)g_0+z
\]
for some integer $z\ge0$. In particular $A+r_0s<(q+1)s$
suffices.
\end{corollary}
\begin{proof}
Apply Lemma~\ref{first:cap} with $D_*=q+1$ and attach the
singletons. The last assertion uses $e\le g_0$ and $z=r_0$.
\end{proof}

\begin{lemma}\label{first:post}
If $A\le(q+1)(s-1)$ then there is a complete EFX allocation.
\end{lemma}
\begin{proof}
Give the $C$ of the pivot $I\in G$ to $J\in F$. Its new owner
values it at $h\ge q=qR_J$. The ordinary counts become $s-1$
and $g_0+1$, with
\[
 B=qg_0+e+r_0\le(q+1)(g_0+1).
\]
Apply the first assertion of Lemma~\ref{first:cap} to the new
ordinary group, then restore the singletons. This works even when $s=1$.
\end{proof}

\subsection{One missing copy of $B$}

The next proof temporarily allows one more copy of type A than
the stock contains. If we use the extra unit, we replace one A at a
suitably chosen position by the missing B. If all prices reach the
price of a singleton first, we can place the missing item beside a
singleton instead.

\begin{theorem}\label{first:copy}
If $r_0=1$ then every nonnegative stock $A$ admits a complete
EFX allocation.
\end{theorem}
\begin{proof}
When $A<qs$, apply Corollary~\ref{first:sparse}. Otherwise let
$a_*=A-qs$. Give $qA$ to each ordinary agent in $F$
and the original bundles to everyone else. This uses exactly
$qs$ copies of $A$, $B-1$ copies of $B$, and all $k$ copies of $C$.

\paragraph{Fill up to the price of $C$.}
Temporarily use the raised rows $(1,R_i,K_i)$.
The base prices are $q$ at ordinary positions in $F$ and on $L_0$,
$U=q+t$ on $U_0$, and $h$ on $Z_X$. Agent $i$ receives utility equal to her position's price
plus $S_i$. Her value for any other bundle is at most its price
plus $S_i$. This follows from the three terms
in $S_i$, with equality for the chosen role. Every own value
is at least $qR_i$ and all ordinary remainders are bounded by
$qR_i$, so this is EFX. The raised and true rows agree on each owner's items.
As long as this remains so, EFX in the raised rows implies EFX
in the true rows. Restoring the other entries can only decrease
the values of other agents' remainders.

Add $A$ at a minimum current price, favoring $F$ over $G$ in ties.
Raise the chosen price by one. The price comparisons persist, and
the chosen place was unenvied. Since $A$ is cheapest in every
raised row, this preserves EFX as in Lemma~\ref{start:fill}.
Stop when every price reaches at least $h$, or after $a_*+1$
additions, whichever comes first. If both events coincide, use the fictitious-copy case below. If the threshold is reached first, at most $a_*$ real copies have been used. No $C$ singleton has received
an addition. Write $P_i$ for the base price, $x_i$ for the number
of additions and $\pi_i=P_i+x_i$. For each $x_i>0$ the price immediately before the last addition
satisfies
\begin{equation}\label{first:last}
 \pi_i-1<h,\qquad \pi_i-1\le\pi_j\quad\text{for every }j,
\end{equation}
with strict inequality in the second comparison for $i\in G$,
$j\in F$, by the tie rule and monotonicity.

\paragraph{If the extra $A$ was used.}
In this branch the assignment has one fictitious copy of $A$.
Choose an ordinary $F$ agent $b$ with the largest number $x_b$ of additions.
The very first addition was on $F$, since $q$ was the minimum,
so $x_b>0$. Write $m+1=q+x_b$ locally. Every bundle has at most
$m+1$ items. This holds for untouched bundles by $q+1\le m+1$
and for the other ordinary $F$ places by maximality. For a $G$
place with $x_i>0$, its original size is at most $P_i$, so its
current size is at most $\pi_i<\pi_b+1=m+2$ by \eqref{first:last}.

Replace $(m+1)A$ at $b$ by $mA+B$. This corrects both stocks.
For agent $b$ every other ordinary remainder is worth at most $m$,
and deleting from a $C$ singleton leaves nothing. For any other observer $i$,
\eqref{first:last} at $b$ gives own value at least $m+S_i$.
The two possible remainders at $b$ cost $m$ and $m-1+\rho_i$,
both covered since $S_i\ge q(R_i-1)\ge R_i-1$.
The unchanged comparisons already hold in the true rows.

\paragraph{If the price $h$ was reached within the real stock.}
Now $\pi_i\ge h$ for all $i$. To assign the missing $B$ together
with a $C$, we choose the agent with the largest offer for the pair.
Each offer is the value of the pair in the raised row less the singleton price
and the observer's surplus. Write
\[
 \xi_i=K_i+R_i-h-S_i,\qquad
 \xi=\max_i\xi_i=\xi_l .
\]
The pivot's offer is $\xi_I=R_I>t$. Since $\xi_i\le R_i$, we have
$R_l>t\ge1$. Thus $l\in G$ and $l$ cannot occupy a lower place,
whose optimality requires $R_l\le t$. Also
$R_l-S_l\le1$, so $K_l>h+t-1\ge1$ and the true value of $C$
to $l$ is $K_l$.

If $l$ owns $C$, give this agent the missing $B$ directly. Otherwise
$l$ occupies an upper position. Move that entire bundle, including
its added copies of $A$, to $I$, and give $l$ the $C$ of $I$
together with the missing $B$. The pivot is indifferent at the
base prices between $C$ and the upper place. It therefore gets
$\pi_l+S_I\ge h+S_I$. The new $C+B$ bundle has price $h+\xi$.
Its owner gets exactly $h+\xi+S_l$, and no observer values the
new place above this price plus its own surplus, by maximality
of $\xi$. For $x_l>0$, \eqref{first:last} and $t\ge1$ give
$\pi_l\le h+t$. For $x_l=0$, both possible base prices $h$ and
$U=q+t$ satisfy the same bound. Hence no owner lost value.

The new remainders $C$ and $B$ are worth at most $h+S_i$ in every
raised row, by $K_i\le h+S_i$ and $R_i\le1+S_i$. All other
bundles already passed the deletion tests. The price comparisons
still hold, so Lemma~\ref{start:fill} places the remaining
$a_*-\sum_i x_i$ copies of $A$ without restriction. Every holder
of $B$ is in $G$, every holder of $C$ values it at least at one,
and only $A$ has been added since the exchange. Thus every owner's utility is unchanged when we return to
the true rows, and EFX is preserved.
\end{proof}

\begin{corollary}\label{first:later}
In the absence of a complete EFX allocation, every remaining event
satisfies
\[
 \begin{gathered}
 2\le r_0\le q,\qquad (q+1)(s-1)<A,\\
 B\le(q+1)g_0+z\ \Longrightarrow\ (q+1)s\le A+zs
 \qquad(z\in\mathbb Z_{\ge0}).
 \end{gathered}
\]
\end{corollary}
\begin{proof}
Apply Theorem~\ref{first:copy}, Lemma~\ref{first:post} and
Corollary~\ref{first:sparse} in turn.
\end{proof}

\nextappendix
\section{Small stocks of \texorpdfstring{$A$}{A}}\label{app:low}

For the price event of Appendix~\ref{app:start} write
\[
 b_i(z)=(z-1)\rho_i+R_i-S_i,\qquad m_*=\max_i b_i(r_0).
\]
For $z\ge1$, deleting a good from $xA+zB$ leaves a bundle worth at most $x-1+b_i(z)+S_i$ to agent $i$. The bound is attained if $x>0$.

The construction in Appendix~\ref{app:prices} requires at least $q(s-1)+\lceil q-m_*\rceil_+$ copies of $A$. Below this threshold we balance the ordinary bundles at a common exchange ratio. If an outside observer envies a remainder, we use the highest outside bid to choose a new recipient.

\begin{proposition}\label{low:bridge}
At an event with $1\le r_0\le q$, a complete EFX allocation exists if
\[
                   A<q(s-1)+\lceil q-m_*\rceil_+ .
\]
\end{proposition}

\begin{proof}
Let $E=F\setminus Z_X$ be the ordinary agents in the first group
and $g_0=m_0+e$ the number in the second. Choose $d_*$ maximizing
$\rho_i$ on $E$. We use this agent's ratio $\lambda=\rho_{d_*}\in(0,1)$
as our common exchange ratio. Recall that $J\in E$,
so $s=|E|\ge1$. Every original holder of $C$ values it at
$h+S_i\ge qR_i$. In particular these agents accept any remainder of
at most $q$ items of types $A,B$. A singleton $C$ leaves zero.

If $A\le(q+1)(s-1)$, transfer the $C$ of $I$ to $J$.
This gives $s-1$ ordinary agents in $F$ and $g_0+1$ in $G$.
The new holder values $C$ at $h\ge q$, and $B\le(q+1)(g_0+1)$.
The two-type size bound in Lemma~\ref{first:cap} gives
an EFX allocation to the ordinary agents with at most $q+1$ items each.
We may therefore assume $A>(q+1)(s-1)$. The strict inequality
of the proposition now implies $A+m_*<qs$, by integrality of
$A-q(s-1)$. Also $m_*\ge 1+(r_0-1)\lambda>0$, using $S_{d_*}=0$.
If $B\le(q+1)g_0$ the same size bound works with the
original $C$ holders. Otherwise let the excess above this bound be
\[
 z=B-(q+1)g_0=r_0-m_0,\qquad 1\le z\le r_0\le q .
\]
Since $b_i$ is increasing and $z\lambda\le 1+(r_0-1)\lambda$,
\begin{equation}\label{low:budget}
 A+z\lambda<qs,\qquad A+b_i(z)<qs\quad\text{for every }i.
\end{equation}

\subsection{Filling at a common comparison price}
A position $(x,y)$ containing $x$ copies of $A$ and $y$ copies of $B$
has comparison price $x+y\lambda$. We call the number of copies of
$A$ its height. Fix the heights, then give each available $B$
to a position of minimum current price.
Write $L$ for the final mean price on the positions being filled and
$\mu$ for their final minimum. For every position with $y>0$,
\begin{equation}\label{low:last}
 x+(y-1)\lambda\le\mu\le L,\qquad
 x+(y-1)\lambda\le L-\lambda/p ,
\end{equation}
where $p$ is the number of positions. The left side is the price
immediately before the last addition at that position. It was then
a minimum, and the minimum never decreases. That position ends
$\lambda$ above the former minimum, giving the second bound by
averaging over all positions. If the largest initial
height is at most $L$, then $\mu\ge L-\lambda$. Indeed, under the
contrary assumption $\mu<L-\lambda$, all positions receiving $B$ end below $L$
and all untouched positions end at most at $L$, contradicting the mean.

We will need to pass from the common price to each observer's
true ratio. Suppose the observer weakly prefers her own bundle to a
remainder at $\lambda$. If she has at least as many copies of
$A$ as the remainder, the same comparison holds at every lower
nonnegative price of $B$, by linear interpolation with price zero.
If she owns only $B$, the comparison at $\lambda$ implies that
she owns at least as many copies of $B$ as the remainder contains.
The comparison then persists at every higher price.

We apply the same filling rule to two different sets of positions.
In each case let $T=\lfloor L\rfloor$. Give all copies of $A$ to $E$.
The bounds $T(s-1)\le A\le (T+1)s$ will hold.
When $A\le Ts$, give $T$ copies to each member of $E$ except $d_*$,
who receives the balance. Otherwise use heights $T,T+1$ on $E$,
totaling $A$.
Equation~\eqref{low:last} excludes $B$ at height $T+1$. Thus every
remainder contains at most $T$ copies of $A$. Once comparisons hold at
$\lambda$, they transfer to the true ratios in $E$ because $d_*$
has that very ratio and everyone else starts at height at least $T$.

\paragraph{Filling all ordinary positions.}
If $A+z\lambda<(q+1)\lambda s$, use the original $C$ holders and
fill all $s+g_0$ ordinary positions with the full stock of $B$.
The ordinary $G$ positions start empty. Here
\[
 L=\frac{A+B\lambda}{s+g_0}<(q+1)\lambda,\qquad A\le sL .
\]
For the second inequality, subtract the contribution
$(q+1)g_0\lambda$ of the base count from $(s+g_0)L$. The amount
subtracted exceeds the share of the mean corresponding to the
second group whenever that group has an ordinary agent.
Thus $T\le q$ and the stated height bounds hold.

If $A\le Ts$, then $\mu\ge L-\lambda\ge T-1$, enough for every
pure $A$ deletion. If $A>Ts$, then $\mu\ge T$. For if $\mu<T$,
no member of $E$ receives $B$ and each ordinary $G$ position receives
at most $q+1$ by~\eqref{low:last}. This contradicts $z>0$.
Every other deletion is covered by~\eqref{low:last} since $\lambda<1$.
Returning to the true ratios preserves these comparisons in both
groups by the two observations above.
Their remainders have at most $q$ items. This follows from the height
bound for pure $A$ and from the strict price bound $(q+1)\lambda$
for other remainders. Hence the holders of $C$ also accept them.

\paragraph{Filling $E$ alone.}
We are left with
\begin{equation}\label{low:mean}
          (q+1)\lambda\le L=\frac{A+z\lambda}{s}<q.
\end{equation}
Give $(q+1)B$ to each ordinary $G$ agent. Fill only the positions
in $E$, using all copies of $A$ and the remaining $z$ copies of $B$.
Now $T<q$ and the same height
bounds hold. For $A\le Ts$ the minimum is at least $L-\lambda$.
For $A>Ts$ it starts at least at $T$. In both cases pure $A$
deletions are covered and the comparisons within $E$ transfer as before.

Consider how an ordinary agent in the first group values a bundle
in the second.
We claim $\mu\ge q\lambda$, so all of $E$ also cover the remainder
$qB$ at their true ratios. Only $A>Ts$ and $T<q\lambda$ require
an argument. Here $s\ge2$, since otherwise $A\ge T+1>L$.
From $L>(q+1)(s-1)/s\ge(q+1)/2$ we get $2T\ge q$, so
$\lambda>1/2$. Therefore
\[
                   q\lambda<T+1-\lambda<T+\lambda.
\]
We also have $A+z\ge(T+1)s$. Suppose instead that $A+z\le(T+1)s-1$.
Since $A\ge(q+1)(s-1)+1$, this implies $(q-T)s+z\le q-1$.
On the other hand, \eqref{low:mean} and $q\lambda>T$ give
\[
 T((q+1)s-z)<qA\le q((T+1)s-1-z).
\]
Rearranging gives $(q-T)(s-z)>q$, a contradiction since $q>T$ and $z\ge0$. If $\mu<q\lambda$, the cheapest position has just
$T$ items, all of type $A$. Equation~\eqref{low:last} bounds each
other position by $T+1$ items, since a second $B$ would leave at
least $T+\lambda$. This contradicts $A+z\ge(T+1)s$.

We still need to check the comparisons in the opposite direction
and those made by singleton owners. If $z=1$, all remainders on $E$ have at most $q$ items
and the outside comparisons follow. Indeed the ordinary $G$ positions and
the holders of $C$ each have utility at least $qR_i$.
We assume $z\ge2$ below.

\subsection{The outside bid and the transfer}
Choose an agent $w\notin E$ maximizing $b_i(z)$ outside $E$.
Such an agent exists because the outside set contains $I$.
Define
\[
 x=\lceil q-b_w(z)\rceil,\qquad
 b=\lceil(z-1)\lambda\rceil,\qquad H_*=x+b,\qquad A_*=sH_*-b .
\]
The first ceiling determines the height of a mixed bundle evaluated
at the largest outside bid. The second measures how much additional
height an ordinary observer in the first group may need to cover
that bundle. We have $b_w(z)<z$. For $F$ this follows from $\rho_i<1$.
For $G$ use $S_i\ge q(\rho_i-1)$ if $z<q$, and
$A>q(s-1)$ in~\eqref{low:budget} if $z=q$. Consequently
\begin{equation}\label{low:integers}
 x\ge q-z+1,\quad 1\le b\le z-1,\quad A<q(s-1)+x .
\end{equation}
The last inequality again uses~\eqref{low:budget}.
For each outside observer,
\begin{equation}\label{low:outside}
 x-1+(z-1)\rho_i+R_i\le q+S_i .
\end{equation}
This follows from $x-1<q-b_w(z)$ and the maximizing choice of $w$.
Original $C$ owners earn at least $q+S_i$, as does every ordinary
$G$ agent at $(q+1)B$ by the lower or upper role equality.

\paragraph{Transferring the mixed bundle when $A\ge A_*$.}
Give $w$ the mixed position $(x,z)$. If $w$ held $C$, transfer that
copy to $J$. If $w$ was an ordinary $G$ agent, give $I$ its ordinary
role and transfer the $C$ of $I$ to $J$. There are still $g_0$
ordinary $G$ positions of $(q+1)B$. The new ordinary agent $I$
earns at least $q+S_I$ by its price tie. Balance the other $A$ copies
over $E\setminus\{J\}$. Since
\[
      (s-1)H_*\le A-x<(s-1)q ,
\]
we have $s\ge2$ and the balanced heights lie between $H_*$ and $q$.

The agents receiving these bundles and $J$ holding $C$ have utility at least $H_*$.
For them $H_*\ge x+(z-1)\lambda$ covers the mixed deletion and
$H_*\ge q\lambda$ covers $qB$ by~\eqref{low:integers}.
The balanced heights differ by at most one, and $J$ earns at least $q$.
All other observers except $w$ have the outside bound
\eqref{low:outside} and receive at least $qR_i$. Finally, $x\ge q-b_w(z)$ gives
$w$ utility at least $q+S_w$ in $G$ and at least
$q-1+\rho_w+S_w$ in $F$. Both bounds cover $q\rho_w$ and $q-1$,
the largest pure remainders. All stocks are now exhausted and all EFX comparisons hold.

\subsection{Below the transfer inventory}
When the stock is too small for that transfer, keep the ordinary
$G$ positions and $C$ holders fixed. Instead of moving the mixed
bundle, we use it as a benchmark for the remainders of mixed bundles in the first group.
For a position
$(u,y)$ on $E$ with $1\le y\le z$, it suffices to find $0<p\le1$ with
\begin{equation}\label{low:test}
        u+(y-1)p\le\min\{q,x+(z-1)p\}.
\end{equation}
Consider only observers outside $E$, whose own values are at least
$q+S_i$. Those with $\rho_i\le p$ assign the remainder value at most $q$, which their own utility reaches.
For $\rho_i\ge p$, we have $u+(y-1)\rho_i\le x+(z-1)\rho_i$ by~\eqref{low:test} and $y\le z$. Adding $R_i-1$ bounds every deletion value on the left, even for $u=0$ when only $B$ can be deleted. The right side is now at most $q+S_i$ by~\eqref{low:outside}.
Pure $A$ deletions need only leave height at most $q$.

If $H_*>q$, then $x+(z-1)\lambda>H_*-1\ge q$.
Use the filling rule on $E$ and take $p=\lambda$ in~\eqref{low:test}.
If $H_*\le q$ and $A\le A_*-s$, the same rule gives
\[
        u+(y-1)\lambda\le\frac{A+(z-1)\lambda}{s}\le H_*-1
\]
by~\eqref{low:last}. Raise the price to $p=b/(z-1)\in[\lambda,1]$.
The increase in deletion price is at most $b-(z-1)\lambda<1$,
so~\eqref{low:test} holds.

\paragraph{The remaining integer stocks.}
Suppose $H_*\le q$ and $A_*-s<A<A_*$. Then $s\ge2$.
Give $d_*$ height $x$. Give $A_*-A$ other positions height $H_*-1$
and the rest height $H_*$. This uses exactly $A$.
Assign the $z$ copies of $B$ one at a time at minimum price as before.
Since $A+b+1\le sH_*$ and $z\lambda\le b+\lambda<b+1$,
the mean is less than $H_*$ and no height $H_*$ receives $B$.
The final minimum reaches $H_*-1$. Otherwise every $B$ went to
$d_*$, whose last deletion costs $x+(z-1)\lambda>H_*-1$.

The comparisons at true ratios within $E$ follow as before with height
$H_*-1$. To check~\eqref{low:test} use $p=b/(z-1)$.
For $d_*$ this is immediate. Any other mixed position has height
$H_*-1$ and at most $z-y_*$ copies of $B$, where $y_*$ denotes the
number at $d_*$. Since $y_*p\ge y_*\lambda\ge b-1$, we get
$(y-1)p\le b-y_*p\le1$.

It remains to verify $\mu\ge q\lambda$. Suppose $q\lambda>H_*-1$.
The inequalities $A>(q+1)(s-1)$ and $A+b+1\le sH_*$
give $s(q-H_*+1)\le q$. Thus $s(1-\lambda)<1$, in particular
$\lambda>1/2$. Using~\eqref{low:mean} we obtain
\[
 b+1\le sH_*-A\le s(H_*-(q+1)\lambda)+z\lambda
             <1+z\lambda<b+2 .
\]
Hence $A=A_*-1$ and $z\lambda>b$. There is exactly one height
$H_*-1$ besides the designated position. If $\mu<q\lambda$, that
height gets at most one $B$, since
$q\lambda<H_*-\lambda<H_*-1+\lambda$. The designated position
therefore gets at least $z-1$ copies, enough for $q\lambda$ by
$x\ge q-z+1$. The sole other position of height $H_*-1$ must then contain no $B$,
making the last deletion at $d_*$ cost
$x+(z-1)\lambda>H_*-1$. This contradicts~\eqref{low:last}.
All comparisons now hold and the allocation is complete.
\end{proof}

\nextappendix
\section{Pricing the remaining copies of \texorpdfstring{$B$}{B}}\label{app:prices}

Take an event of Appendix~\ref{app:start} with $2\le r_0\le q$.
The original positions use all $k$ copies of $C$ and
$q m_0+(q+1)e=B-r_0$ copies of $B$. Initially leave the $s$ ordinary
positions in $F$ empty. We offer all $r_0$ remaining copies of $B$ to one agent. For an agent in $F$, the deletion bid exceeds the value of the offer net of surplus by $1-\rho_i$. For an agent in $G$ these quantities coincide. We therefore consider agents in $G$ first.

\subsection{A condition for adding copies of $A$}

The minimum-price rule of Lemma~\ref{start:fill} assumed that the
item being added was cheapest in every row. Here we build the
possible loss from deleting a cheaper item into the price comparison.

In this appendix $v_i$ denotes normalized utility. Position $Y_j$
has price $\pi_j$, and observer $i$ has a fixed surplus $\sigma_i$.
Consider the conditions
\begin{equation}\label{prices:slotcond}
\begin{aligned}
 v_i(Y_i)&=\pi_i+\sigma_i,\\
 v_i(Y_j)+1-v_i(x)&\le\pi_j+\sigma_i
    &&(x=A\ \text{or}\ x\in Y_j).
\end{aligned}
\end{equation}
The choice $x=A$ is allowed even when the item is absent from
the current bundle. It bounds the value of the whole bundle, which
is what remains if the next copy of $A$ is itself deleted.

\begin{lemma}\label{prices:slot}
Under \eqref{prices:slotcond}, an EFX allocation remains EFX upon
adding one $A$ to any position of minimum price and raising its price
by one. Both conditions persist.

More generally, start with positions satisfying \eqref{prices:slotcond}
and choose a level $\lambda$. Give each position $j$ exactly
$\lceil\lambda-\pi_j\rceil_+$ copies of $A$, increasing the price by
the same amount. This gives EFX provided that every deletion from
every unchanged position is covered by each observer's new utility.
Any further copies can then be assigned by the minimum-price rule.
\end{lemma}

\begin{proof}
For a position receiving a new copy, the second inequality before
the addition bounds every remainder after it. If the position had
minimum price, each observer's bound is at most her old utility.
Other comparisons persist since utilities do not decrease. Adding
one to both price and value preserves \eqref{prices:slotcond}.
For the simultaneous additions, each changed position ends at a price
strictly below $\lambda+1$, so its deletions cost observer $i$ less
than $\lambda+\sigma_i$. Every new utility is at least that observer's
bound $\lambda+\sigma_i$.
\end{proof}

To apply this rule, first take $\sigma_i=S_i$ from the event.
The standard pairs of bundles and prices are
\begin{equation}\label{prices:standard}
 (\varnothing,0),\qquad(qB,q),\qquad((q+1)B,U),\qquad(C,h).
\end{equation}
The old assignments satisfy the owner equality in \eqref{prices:slotcond}.
In particular $S_i=0$ on ordinary $F$, and every holder of $C$ has
$\kappa_i=K_i=h+S_i$ since $h\ge q\ge2$. The ties at the two pivots allow $I$
to take the upper position and $J$ to take $C$ with the same equality.
For each observer the maximum left side of the second inequality for
these four positions is, respectively,
\[
 0,\qquad (q-1)\rho_i+R_i,\qquad q\rho_i+R_i,\qquad K_i .
\]
The event bounds these by the respective prices plus $S_i$, using
$\rho_i\le R_i$.

For $1\le z\le q$ recall the bid from Appendix~\ref{app:low}.
We also record its maximum at the missing quantity and the
corresponding entry threshold.
\[
 b_i(z)=(z-1)\rho_i+R_i-S_i,\qquad m_*=\max_i b_i(r_0),\qquad
 A_{\rm in}=q(s-1)+\lceil q-m_*\rceil_+ .
\]
For a given observer, the bid is the least price for $zB$ that
satisfies the second inequality of \eqref{prices:slotcond} with surplus $S_i$. It equals $z\rho_i-S_i$
on $G$ and exceeds that quantity by $1-\rho_i$ on $F$. Also
\[
 b_i(z)\le zR_i-q(R_i-1)\le z,\qquad b_J(z)=1+(z-1)\rho_J\ge1 .
\]
In particular $1<m_*\le r_0$. We can now assume $A\ge A_{\rm in}$
by Proposition~\ref{low:bridge}.

\subsection{Offers to agents in $G$}

If an agent leaves a lower position, we need one of the $r_0$ copies of $B$ to fill her former position. We therefore evaluate her bid at $r_0-1$ rather than $r_0$.

\begin{lemma}\label{prices:reserve}
Let $w\in G$. Put $z=r_0-1$ if $w\in L_0$ and $z=r_0$ otherwise.
If $b_w(z)=\max_i b_i(z)$, a complete EFX allocation exists whenever
\[
 A\ge q(s-1)+\lceil q-b_w(z)\rceil_+ .
\]
In particular $A\ge qs$ suffices for such an offer.
\end{lemma}

\begin{proof}
Free the position of $w$. If $w$ holds $C$, give that copy to $J$.
If $w$ holds copies of $B$, give $I$ the upper position and pass
the pivot's $C$ to $J$. To fill the upper position, use the copies
of $B$ previously held by $w$, taking one extra from the unassigned
stock precisely when $w\in L_0$.
This leaves $z$ copies for $w$ and $s-1$ empty positions.
Give $w$ the bundle $zB$ at price $b_w(z)$. Both conditions of
\eqref{prices:slotcond} hold by maximality and $w\in G$.

Apply Lemma~\ref{prices:slot} at $\lambda=q$. The empty positions
need $q$ copies each. The position of $w$ needs the number given
by the ceiling in the statement, at most $q$ by the bid of $J$. All other positions are
already high enough. Each unchanged position leaves at most $q$
copies of $B$ or nothing upon deletion. The new utilities are at
least $q+S_i\ge qR_i$. This covers all deletions and allows the
remaining $A$ copies to be placed.
\end{proof}

\paragraph{When the highest bidder occupies a lower position.}
An original lower owner can maximize the bid at $r_0$ while having
only $r_0-1$ copies available in Lemma~\ref{prices:reserve}. To keep
all $r_0$ copies together we may need someone else to take over that
lower position. For a possible replacement, the quantity
$\eta_i=S_i-q(\rho_i-1)$ is the discount at which agent
$i\in G\setminus L_0$ values the lower bundle exactly at its new
price plus her current surplus. The numbers $\eta_i$ are nonnegative.
For the bids on $F$ write $H(z)=\max_{i\in F}(z\rho_i-S_i)$.

\begin{proposition}\label{prices:ladder}
For $A\ge A_{\rm in}$, either a complete EFX allocation exists or
some $D_*\in F$ maximizes the bid over $F$ with
\[
 p=b_{D_*}(r_0)=1+H(r_0-1),\qquad
 a=m_*-p\ge0,\qquad 1<p\le p+q-r_0\le q-a .
\]
Put $Q_a=q-a$ and $\widetilde S_i=S_i+a\mathbf1_{\{i\in L_0\}}$.
Then $a\le\eta_i$ for $i\in G\setminus L_0$, and for every $i$
\begin{equation}\label{prices:ask}
 (r_0-1)\rho_i+R_i\le p+\widetilde S_i,\qquad
 (q-1)\rho_i+R_i\le Q_a+\widetilde S_i .
\end{equation}
If $q=r_0$ and $L_0\ne\varnothing$, then $p=Q_a$.
\end{proposition}

\begin{proof}
Recall that $p=\max_{i\in F}b_i(r_0)$. We start by pricing $r_0B$ at
$m_*$ and each lower position at $q$. We decrease both prices at the
same rate until either an agent outside $L_0$ bids the current price
of $r_0B$ or an agent in $G\setminus L_0$ can take a lower position
at her original surplus. Denote the stopping price and discount by
\[
 \widehat p=\max\left\{\max_{i\notin L_0}b_i(r_0),\
               \max_{i\in G\setminus L_0}(m_*-\eta_i)\right\},
 \qquad \widehat a=m_*-\widehat p .
\]
Both maxima are over nonempty sets since $J\in F$ and
$I\in G\setminus L_0$. Put $\widehat Q=q-\widehat a$ and
$\widehat S_i=S_i+\widehat a\mathbf1_{\{i\in L_0\}}$.
As $F$ is disjoint from $L_0$, we have
$1<b_J(r_0)\le p\le\widehat p\le m_*\le r_0$.
In particular $\widehat p+q-r_0\le\widehat Q$.

We first verify the two inequalities in~\eqref{prices:ask} at these
temporary prices:
\[
 (r_0-1)\rho_i+R_i\le\widehat p+\widehat S_i,\qquad
 (q-1)\rho_i+R_i\le\widehat Q+\widehat S_i .
\]
For the first inequality use $b_i(r_0)\le\widehat p$ off $L_0$ and
$b_i(r_0)\le m_*=\widehat p+\widehat a$ on $L_0$.
For the second, $q\rho_i=\widehat Q+\widehat S_i$ on $L_0$, and
$\eta_i\ge\widehat a$ on $G\setminus L_0$. On $F$, add
$(q-r_0)\rho_i\le q-r_0$ to the first inequality.

If $\widehat p=p$, choose a maximizer $D_*$ in $F$. Then
$\widehat a=a$, $\widehat Q=Q_a$ and $\widehat S_i=\widetilde S_i$.
If also $q=r_0$ and $L_0\ne\varnothing$, every lower owner bids $q$,
so $m_*=q$ and $p=Q_a$. This proves the second alternative.

Suppose $\widehat p>p$. We construct a complete EFX allocation.
If some $w\in G\setminus L_0$ bids $\widehat p$, free $w$ as in
Lemma~\ref{prices:reserve} and give her $r_0B$. Otherwise choose
$w\in G\setminus L_0$ with $\eta_w=\widehat a$. Every agent outside
$L_0$ bids strictly less than $\widehat p$, so a maximizer $l$ of
$m_*$ belongs to $L_0$. Free $w$ as before, give her the $qB$
formerly held by $l$, and give $r_0B$ to $l$.

In both cases price $r_0B$ at $\widehat p$ and each lower position
at $\widehat Q$, leaving the other prices unchanged. In the first
case the buyer receives $\widehat p+S_w$. In the second,
$l$ receives $m_*+S_l=\widehat p+\widehat S_l$, and $w$ receives
$q\rho_w=\widehat Q+S_w$. The unchanged lower owners also attain
equality. Thus~\eqref{prices:slotcond} holds by the two inequalities
above and $\widehat S_i\ge S_i$.

Give each of the $s-1$ empty positions $q$ copies of $A$ and the buyer
of $r_0B$ another $x=\lceil q-m_*\rceil_+=\lceil\widehat Q-\widehat p\rceil_+$
copies of $A$. This uses exactly $A_{\rm in}$ copies. Every price
is now at least $\widehat Q$, so agent $i$ receives at least
$\widehat Q+\widehat S_i$. This covers all deletions from the buyer's
bundle since $\widehat p+x-1<\widehat Q$.

Every other deletion leaves at most $q$ copies of $A$ or $B$, or the
empty bundle. On $G$ we have $\widehat Q+\widehat S_i\ge q\rho_i$.
On $F$ the assigned bundles are $qA$ or $C$, each worth at least $q$
to its owner. Thus the allocation is EFX. Apply Lemma~\ref{prices:slot}
to distribute any remaining copies of $A$.
\end{proof}

\subsection{An integer bound for the discount}

Write $M=\lceil h\rceil$, $\delta=M-h$. The number of items needed to
bring a lower position up to price $h$ can increase when its starting
price drops by $a$. The increase is an integer even when the discount
is fractional. We show that each observer in $F$ can absorb this
increase through her surplus and her preference for $A$.

\begin{lemma}\label{prices:round}
For the $F$ outcome of Proposition~\ref{prices:ladder} with $A\ge A_{\rm in}$,
either a complete EFX allocation exists or
\[
 \ell_a:=\lceil h-Q_a\rceil-(M-q)=\lceil a-\delta\rceil
 \ \le\ q(1-\rho_i)+S_i\qquad(i\in F).
\]
\end{lemma}

\begin{proof}
Suppose the inequality fails at $u\in F$. Then $a>0$. All bidders
attaining $m_*$ lie in $L_0$ since other bids are at most $p<m_*$.
This time use the value of the whole bundle net of surplus in
place of the deletion bid. This may lower the price at which an
outside bidder can take the bundle. Define
\[
 \bar p=\max\left\{\max_{i\notin L_0}(r_0\rho_i-S_i),\
              \max_{i\in G\setminus L_0}(m_*-\eta_i)\right\},
 \qquad \bar a=m_*-\bar p .
\]
We have $0<\bar p\le p$ since $J$ bids a positive amount and $\widehat p=p$ in the remaining case of Proposition~\ref{prices:ladder}.
The failure at $u$ gives
\[
 \bar p\ge r_0\rho_u-S_u>r_0-\ell_a
\]
since $r_0\le q$. Thus $\lceil\bar p\rceil\ge r_0-\ell_a+1$.
Using $a>\ell_a-1+\delta$ we deduce
\begin{equation}\label{prices:grid}
 b_i(r_0)\le p\le r_0-a< r_0-\ell_a+1-\delta
           \le\lceil\bar p\rceil-\delta\qquad(i\in F).
\end{equation}

\paragraph{The new assignment.}
Set $\bar Q=q-\bar a$ and $\bar S_i=S_i+\bar a\mathbf1_{\{i\in L_0\}}$.
As in \eqref{prices:ask}, for every $i$ we get
\[
 r_0\rho_i\le\bar p+\bar S_i,\qquad q\rho_i\le\bar Q+\bar S_i .
\]
Indeed on $G$ the same slack argument applies, and on $F$ add
$(q-r_0)\rho_i\le q-r_0\le\bar Q-\bar p$ to the first bound.

If an agent outside $L_0$ attains $\bar p$ by the value of the whole
bundle net of surplus, give this agent $r_0B$. Free a buyer in $G$ as before.
A buyer in $F$ uses its empty position or passes its $C$ to $J$.
If instead the slack constraint binds, use the exchange of
Proposition~\ref{prices:ladder} with $\eta_w=\bar a$ and an original
lower owner attaining $m_*$. Thus all $B,C$ are used, $s-1$ positions
are empty, and every owner has value exactly price plus $\bar S_i$
at the new prices $\bar p,\bar Q$ for the buyer and lower positions.
Other prices stay unchanged.

\paragraph{Priority when prices tie.}
Using whole-bundle values may have weakened the deletion bound.
We recover it by controlling the order of additions.
Assign each copy of $A$ to a position of minimum current price,
raising its price by one. Break ties by giving priority first to
agents in $F$ other than the buyer, then to the buyer if in $F$,
and finally to $G$. To reach minimum price $\bar Q$ requires
\[
 (s-1)\lceil\bar Q\rceil_++\lceil\bar Q-\bar p\rceil_+
 \le A_{\rm in},
\]
because $\bar Q-\bar p=q-m_*$. Until the minimum reaches $\bar Q$,
each addition reduces the number still required by exactly one.
At the end all utilities are at least $\bar Q+\bar S_i\ge q\rho_i$.
This covers deletions from all positions receiving no $A$.

For a position receiving $A$, its price just before its last addition
was at most every final price. Hence the argument of
Lemma~\ref{prices:slot} applies whenever the second inequality of
\eqref{prices:slotcond} holds. This includes the empty, upper and
$C$ positions for all observers. For observers in $G$ it also includes the buyer's position and the lower
positions, since deleting a $B$ costs at least one in these rows.

It remains to check an observer $i\in F$ viewing another agent's
position of the form $zB+(k'+1)A$ with $z=r_0$ for the buyer or $z=q$
for a lower position. Write $d=z-r_0+k'$. Its price before the last
addition was at least $\bar p+d$. At that addition the observer had higher tie priority, so her price was strictly above the target's pre-addition price. Prices never decrease, hence her final price $y$ satisfies $y>\bar p+d$.
If $i$ is not the buyer, $y$ is an integer or $h$ plus an integer.
Thus $y\ge\lceil y\rceil-\delta\ge\lceil\bar p\rceil+d-\delta$.
By \eqref{prices:grid} the most valuable remainder satisfies
\[
 (z-1)\rho_i+k'+1
 =b_i(r_0)+S_i+(z-r_0)\rho_i+k'
 \le y+S_i .
\]
If $i$ is the buyer, write $y=\bar p+n$ with $n$ integral. Now
$n\ge d+1$, so its utility $r_0\rho_i+n$ even covers
$z\rho_i+k'+1$ since $\rho_i\le1$. This completes all comparisons.
\end{proof}

The remaining $F$ bid is treated in Appendix~\ref{app:ladder}.
For the later tests one may also use Lemma~\ref{narrow:unit}
and Corollary~\ref{narrow:priced}, which depend only on the original event.

\nextappendix
\section{The ladder of ordinary positions}\label{app:ladder}

Suppose the bidder in $F$ receives all $r_0$ copies of $B$. Her own utility falls short of price plus surplus by $1-\rho_i$, less than one unit. We first determine when rounding alone closes this gap. For the other stocks we split the copies of $B$ among several agents in $F$, leaving the copies of $C$ as singletons.

\subsection{Prices and the endpoint}

Use the $F$ bidder supplied by Proposition~\ref{prices:ladder}. Recall the bid function $H(z)=\max_{i\in F}(z\rho_i-S_i)$. We use the full discount throughout this appendix, so
$\alpha=a$, $Q=q-a$, $S'_i=S_i+a\mathbf1_{\{i\in L_0\}}$, and we abbreviate $r=r_0$. Let $D_*$ denote a maximizing
bidder in $F$ at the mixed bid, and put $\lambda=\rho_{D_*}$ and $p=1+H(r-1)$. We have
\begin{equation}\label{ladder:prices}
\begin{aligned}
 &2\le r\le q,\qquad q-r+p\le Q\le q<h,\\
 &1+(r-1)\rho_i\le p+S_i &&(i\in F),\\
 &r\rho_i\le p+S'_i &&(i\in G),\\
 &S_i\ge q(\rho_i-1)+a &&(i\in G\setminus L_0).
\end{aligned}
\end{equation}
The $F$ inequality is tight at $i=D_*$. In particular
$1+(q-1)\rho_i\le Q+S_i$ on $F$, and $q\rho_i\le Q+S'_i$ everywhere.
Comparing with the same bidder gives the following bounds for integer copy counts $z$.
\begin{equation}\label{ladder:controls}
 z\rho_i-S'_i\le
 \begin{cases}
  1+H(z-1)&1\le z\le r,\\
  H(z)&0\le z<r
 \end{cases}\qquad(i\in G).
\end{equation}
Both bounds apply in the overlap. Indeed, as the argument decreases
from $r$ to $z$, the left side falls by at least $(r-z)\lambda$.
For $z<r$ we have $z+1\le r$, so the first step accounts for a full unit, giving a
decrease of at least $1+(r-1-z)\lambda$. In each case the chosen
bidder supplies a lower bound for the corresponding maximum.

Let $F_0=F\setminus Z_X$. Each time we designate a bidder in $F$,
we start from the event assignment and give the bidder one of
the $s$ ordinary positions. If the bidder held $C$, transfer that copy to $J$
and let the bidder take the place of $J$. The other ordinary $F$ agents
belong to $F_0$ and have $S_i=0$. Every singleton owner receives value
$h+S'_i$. For an ordinary $G$ position $v$, write the base price as
$P_v=Q$ on $L_0$ and $P_v=U$ on $U_0$. A height $x$ means adding
$x$ copies of $A$ to its original $B$ copies. Its owner gets
$P_v+x+S'_v$. If $x>0$, the value to observer $i$ of any deletion
remainder is at most $P_v+x-1+S'_i$, by \eqref{ladder:prices} and
the upper price test. At height zero at most $qB$ remains.

To compare the bidder's value with integer heights, put
\[
 \gamma=\frac{p-1}{r-1},\qquad
 \beta=\lfloor r\gamma\rfloor,\qquad
 \omega=p-1-\beta,\qquad u_*=\lfloor h\rfloor=M-1.
\]
Then $\max_{i\in F_0}\rho_i\le\gamma\le\lambda<1$,
$S_{D_*}=(r-1)(\lambda-\gamma)$ and $0\le\omega+\gamma<1$.
The first count below is the cost of raising the ordinary positions
in G to a given price. The second includes the ordinary positions in F,
with the bidder charged the mixed price. Define
\[
 E(x)=m_0\lceil x-Q\rceil_++e\lceil x-U\rceil_+,\qquad
 A_{\rm fin}=(s-1)M+\lceil h-p\rceil_++E(h).
\]

\begin{theorem}\label{ladder:interval}
A complete EFX allocation exists for every integer stock from
$A_{\rm in}=(s-1)q+\lceil Q-p\rceil_+$ through
\[
 A_{\rm end}=
 \begin{cases}
 su_*-\beta-1+E(h)&s\ge2\ \text{and}\ h-u_*<\omega,\\
 A_{\rm fin}&\text{otherwise}.
 \end{cases}
\]
\end{theorem}

\begin{proof}
Order the increments by the price immediately before each addition.
For a position of base price $P$, the increments have prices
$P,P+1,\ldots$. Taking all prices strictly below $x$ gives height
$\lceil x-P\rceil_+$. At any stopping point, even partway through
a tie, every current price is at least every price already used.
In particular, it is at least the price of the last increment on
any target of positive height. Thus ordinary $G$ agents cover each
other's deletion remainders, and the singleton owners cover them
provided all increments occur below $h$. For targets at height zero
use $q\rho_i\le Q+S'_i$.

\paragraph{One fixed bidder.}
Suppose $\omega\le0$ or $s=1$. Give $D_*$ all $r$ copies of $B$
at price $p$, and start the other ordinary $F$ positions at price zero.
At bidder height $x$, the bidder's own value and the upper bound
on the value of a deletion remainder to an observer are, respectively,
\[
 x+r\lambda=x+p+S_{D_*}-(1-\lambda),\qquad
 x+p-1+S'_i.
\]
For an observer in $F$ the largest remainder results from removing $B$.
For an observer in $G$ the bound also holds at $x=0$ since $\rho_i\ge1$.

Take all increments below $Q$, then any prefix of the remaining
increments strictly below $h$, giving $D_*$ priority at ties.
The first count is $(s-1)\lceil Q\rceil_++\lceil Q-p\rceil_+\le A_{\rm in}$
and the last is $A_{\rm fin}$. The price comparison suffices for every
observer except $D_*$. It covers even the bidder's bundle at height
zero since $p\le Q$.

The bidder covers $qB$ since $x\ge Q-p\ge q-r$. By the tie rule,
any pure $A$ remainder has integer height strictly below $x+p$, hence
at most $x+\beta\le x+r\lambda$ when $\omega\le0$. For $s=1$ there
are no such positions. The same strict comparison for an ordinary $G$
position of positive height $y$ gives $P_v+y-1<x+p$.
For an upper position, $U\ge q+1$ and $p\le r$
give $y<x+r-q$, so $y+q\lambda\le x+r\lambda$.
For a lower position, $Q\ge q-r+p$ gives $y<x+1-(q-r)$,
so $y+(q-1)\lambda\le x+r\lambda$ by integrality.
This proves all bidder comparisons.

\paragraph{The moving layers.}
Assume now $\omega>0$ and $s\ge2$. The preceding rounding argument
for pure bundles no longer suffices. We organize the construction by
the common height of the ordinary pure bundles. Set $u_0=\lfloor Q\rfloor$
and consider integers $u_0\le u\le u_*$. We have
\begin{equation}\label{ladder:floor}
 \beta+1<r,\qquad u\ge q-r+\beta+1\ge q\gamma .
\end{equation}
The first assertion uses $(r-1)\gamma=\beta+\omega$.
The other two follow from $Q\ge q-r+p$ and $r\gamma<\beta+1$.

We will use two cutoffs for the $G$ increments. For $i\in F$ the
largest remainder from a position of positive height $y$ is bounded by
\begin{align}
 u+\omega+S_i &\quad\text{if }P_v+y-1<u+1,\label{ladder:late}\\
 \min\{u+S_i,\ u-1+\omega+\rho_i+S_i\}
   &\quad\text{if }P_v+y-1<u+\omega.\label{ladder:early}
\end{align}
Indeed for an upper position the first price test gives $y+q\le u$,
so $y+q\rho_i\le u-1+\rho_i$. For a lower position use
$Q\ge q-r+\beta+1+\omega$. The first test gives
$y+q+\beta\le u+r$, and the second improves the right side by one.
Now add $(q-1)\rho_i$ to $y$ and use
$(r-1)\rho_i\le\beta+\omega+S_i$ and $\rho_i\le1$.

\paragraph{Concentrating the bid between layers.}
Give $D_*$ height $u-\beta-1$ and all $r$ copies of $B$.
Give the other $s-1$ positions $uA$ each.
First take every $G$ increment priced below $u-1+\omega$.
Then take any prefix of the remaining increments priced below $c$,
where
\[
 u-1+\omega\le c\le\min(h,u+\omega).
\]
This realizes every integer in
\begin{equation}\label{ladder:lag}
 [su-\beta-1+E(u-1+\omega),\ su-\beta-1+E(c)] .
\end{equation}
The bidder's bundle leaves at most $u-1+\omega+S'_i$ after deletion. This includes $u=q-r+\beta+1$ with $q=r$, when the height is zero. Only $B$ can then be removed, and in a $G$ row $(r-1)\rho_i\le r\rho_i-1$.
The bidder receives $u-1+\omega+\lambda+S_{D_*}$, enough for the
pure remainders and the second term of \eqref{ladder:early}.
The other ordinary $F$ agents use the first term of \eqref{ladder:early}.
For the bare $qB$ comparison use $u-\beta-1\ge q-r$ at the bidder
and $u\ge q\gamma$ elsewhere in $F_0$.

\paragraph{Splitting the $B$ copies within a layer.}
Suppose $u+\omega\le h$. To raise the pure positions one at a time,
we first find a bid that uses fewer than all the remaining copies.
Let $v$ maximize $\rho_i$ in $F_0$. Choose a bidder $d'$ and a quantity
$y$ by
\[
 (d',y)=
 \begin{cases}
 (v,\max(1,\lceil\beta/\rho_v\rceil)) &(r-1)\rho_v\ge\beta,\\
 (D_*,r-1)&(r-1)\rho_v<\beta .
 \end{cases}
\]
Then
\[
 \beta+1\le y<r,\quad y\rho_{d'}\ge\beta+S_{d'},\quad
 y\gamma\ge\beta,\quad (y-1)\rho_i\le\beta
\]
where the last test is for every other ordinary $F$ observer.
In the first case the ceiling gives the required quantity, and maximality
among the old ordinary agents gives the last test. In the second case
use $(r-1)\lambda=\beta+\omega+S_{D_*}$ and the strict bound on the
largest ordinary ratio.

Give $d'$ height $u-\beta$ and $yB$. Choose any $c_1$ of the
other ordinary positions for $(u+1)A$, where $0\le c_1\le s-2$.
Give $uA$ to the remaining set $V$, which is nonempty. Write
\[
 r-y=(|V|+1)\nu+\eta,\qquad 0\le\eta\le |V|.
\]
Give $\nu B$ to each member of $V\cup\{d'\}$, and one extra $B$
to $\eta$ members of $V$. The bidder has $y+\nu<r$ copies.

Each member $i$ of $V\cup\{d'\}$ gets at least $u+\nu\rho_i$
and at least $u+S_i$. A remainder of the bidder's bundle for an observer in
$V$ is worth at most $u+\nu\rho_i$ by $(y-1)\rho_i\le\beta$.
Deletions in $V$ leave at most the same value, and pure remainders at most
$u$. The bare $qB$ test follows from \eqref{ladder:floor} for the
old ordinary agents. For the second bidder choice use
$u-\beta\ge q-r+1$ and $y=r-1$.

At these ordinary $F$ positions, a $G$ observer assigns each remainder value at most $u+S'_i$.
Indeed at the bidder the bound is $u-\beta-1+(r-1)\rho_i$,
and in $V$ it is $u-1+(r-y)\rho_i$. Use
$r\rho_i\le p+S'_i$, $y\ge\beta+1$ and $\omega<1$.
For every $F$ observer the same positions have remainders worth at most
$u+\omega+S_i$. At the bidder use \eqref{ladder:prices}.
For a position in $V$ with $x>0$ copies of $B$, we need
$(x-1)\rho_i\le\omega+S_i$. If $\rho_i\le\gamma$ use
$(r-y-1)\gamma\le\omega$. Otherwise subtract $y\rho_i\ge\beta$
from $(r-1)\rho_i\le\beta+\omega+S_i$.
Thus the agents at the higher pure positions and all singleton owners also cover these remainders.

Take all $G$ increments below $u$ and any prefix of those up to
but excluding $u+\omega$. Current $G$ prices are at least $u$,
and the ordinary $F$ observers use \eqref{ladder:early}.
The exact cost interval is
\begin{equation}\label{ladder:split}
 [su-\beta+c_1+E(u),\ su-\beta+c_1+E(u+\omega)] .
\end{equation}

\paragraph{No missing integer.}
At $u_0$, $E(u_0-1+\omega)=0$ and $su_0-\beta-1\le A_{\rm in}$,
since $u_0\le q$ and $Q-p>u_0-\beta-2$.
For $u+\omega\le h$, use \eqref{ladder:lag} through $c=u$,
then \eqref{ladder:split} for $c_1=0,\ldots,s-2$. The first split
interval starts one unit above the preceding endpoint. Each successive
split interval shifts both endpoints up by one. The last right endpoint is $s(u+1)-\beta-2+E(u+\omega)$, exactly one below the left endpoint of~\eqref{ladder:lag} at $u+1$. This last construction also works for $u=u_*+1$
if $u_*+\omega\le h$, taking $c=h$. Its upper endpoint
$sM-\beta-1+E(h)$ is at least $A_{\rm fin}$.
If $u_*+\omega>h$, end instead with \eqref{ladder:lag} at
$u=u_*$ and $c=h$. This gives exactly $A_{\rm end}$.
\end{proof}

\subsection{The two remaining intervals}

\begin{lemma}\label{ladder:exit}
Suppose $A_{\rm end}<A<\widehat A=sM+E(h)$, and put
$n_0=\widehat A-A$. Assume there is no complete EFX allocation.
Then $n_0+k<r$ and the following alternatives hold.
\begin{enumerate}[label=\textup{(\roman*)}]
\item If $A>A_{\rm fin}$ then $H(r-1)\ge n_0-\delta$.
\item Otherwise $h-u_*<\omega$, and there is an integer
$1\le L<s$ with
\[
 n_0=\beta+1+L,\qquad \beta+1-\delta<H(r-1)<\beta+1 .
\]
For the least positive $z$ with $H(z)\ge\beta$ we have
$\beta<z<r$ and $z+L+k<r$.
\end{enumerate}
\end{lemma}
\begin{proof}
In both cases we use $j=0$ and $\alpha=a$. Equations~\eqref{ladder:prices} and~\eqref{ladder:controls} give the support and control inequalities~\eqref{selection:support} and~\eqref{selection:control} through $r_0$. Also $1+H(r_0-1)=p\le r_0-a$. These bounds suffice for the constructions below, independently of Theorem~\ref{selection:frontier}.

In (i), $n_0+\lceil h-p\rceil_++1\le M$ gives
$n_0-\delta\le p-1=H(r-1)$. At the least positive $y$ reaching
$n_0-\delta$ we have $y\ge n_0$ since $H(y)\le y$ and $\delta<1$.
Apply Lemma~\ref{partial:first} with no layers set aside and
\eqref{ladder:controls}. It gives a complete allocation if $r\le y+k$.

In (ii) the short endpoint must apply. Since
$\lceil h-p\rceil_+=u_*-\beta-1$ there, subtracting the two stock
bounds from $\widehat A$ gives $\beta+2\le n_0<\beta+1+s$.
Also $H(r-1)=\beta+\omega$ and $h-u_*=1-\delta$.
Thus $z$ exists and $z>\beta$ since $H(z)<z$ for $z>0$.
The initial construction of Lemma~\ref{second:capacity} with
$j=0$, $w=r$ and $b=\beta$ gives a complete allocation whenever
$r\le z+L+k$. It needs no lower bound on $h-Q$ here. In both alternatives
failure therefore implies $n_0+k<r$.
\end{proof}

\nextappendix
\section{The narrow interval and the last \texorpdfstring{$B$}{B} copies}\label{app:narrow}

The first two results depend only on the original event. We then consider $A>A_{\rm end}$ and $h+a<q+1$. In this range each lower position needs just one $A$ to reach price $h$. Replacing that $A$ by a $B$ gives every ordinary agent in $G$ the same bundle, $(q+1)B$. This lets us test all these bundles at once when assigning the remaining copies.

\subsection{The closed unit interval}

\begin{lemma}\label{narrow:unit}
At an event with $h\le q+1$, put $g_0=m_0+e$. There is a complete EFX allocation if
\[
 B\le(q+1)g_0\qquad\text{or}\qquad A\ge(q+1)s .
\]
\end{lemma}
\begin{proof}
The event gives $\kappa_i\ge qR_i$ on $Z_X$. Off $Z_X$ the lower and upper choices give, respectively,
\[
 \kappa_i\le h+q(R_i-1),\qquad
 \kappa_i\le h+(q+1)R_i-q-t .
\]
Both upper bounds are at most $(q+1)R_i$. Thus $Z_X$ satisfies the valuation bounds at depth $q$ in Proposition~\ref{dense:abundant}. If $A<(q+1)s$ and $B\le(q+1)g_0$, use the sparse construction of Corollary~\ref{first:sparse}. If both stocks reach their respective thresholds, use the abundant construction. The pivots $I,J$ ensure that both groups are nonempty.

Suppose now $A\ge(q+1)s$ and $B<(q+1)g_0$. On $G$ apply Lemma~\ref{premium:entry} with
\[
 x_i=R_i,\qquad d_i=\kappa_i-qR_i-(h-q),\qquad
 u=B-qg_0=e+r_0<g_0,\qquad c=k_G .
\]
Indeed, the old title holders have $d_i\ge0$. By the event comparisons, the gains $R_i-\max(0,d_i)$ are at least $t$ on $U_0$ and at most $t$ elsewhere. Extend $U_0$ to a set of $u$ agents with the largest gains. Outside this set, only old title holders can have positive scores $d_i$. Write $W,T$ for the marked agents and title holders, with prices $p_*,y_*$. The two quotas sum to less than the size of the group, so some agent of $G$ has neither role. This gives $p_*-y_*\ge1$. Extend $T$ by the old $F$ title holders. The same prices work for all agents since $R_i=1$ on $F$ and the sign of $d_i$ there permits the old title decision.

Give each title holder one $C$ and each other agent $q$ copies of her preferred type in $\{A,B\}$. There remain $u$ copies of $B$ and $a_*=A-qs$ copies of $A$. Let $N_0=s+g_0$ and $l=N_0-|W\setminus T|$. The latter counts the unmarked ordinary positions.

If $a_*\le l$, distribute the extras among $a_*+u$ distinct positions. When $a_*+u\le N_0$, use $u$ ordinary $G$ positions for $B$ and any $a_*$ remaining ordinary positions for $A$. Otherwise give one $B$ each to $N_0-a_*$ ordinary $G$ agents including $W\setminus T$, give one $A$ to each of the other ordinary agents, and put the remaining $B$ copies on distinct members of $W\cap T$. The inequalities $|W\setminus T|\le N_0-a_*<u$ ensure this is possible. Every agent gets at least $qR_i$, enough for all ordinary deletions and a lone $B$. If we put a $B$ beside a title, every ordinary agent also receives value at least $\kappa_i$. Indeed, an unmarked ordinary agent has $d_i\le0$ and receives an extra item worth at least one. For a marked ordinary agent, $d_i\le y_*$, so its bid gives
\[
 p_*\le R_i-\max(0,d_i)+y_*,\qquad
 R_i\ge 1+\max(0,d_i)\ge d_i+h-q .
\]
This agent belongs to $G$, so the extra $B$ is worth $R_i$. This verifies the comparison after deleting $B$ from $C+B$.

If $a_*>l$, give the $u$ extra $B$ copies to the agents in $W$, one each. Use the raised values $(1,R_i,K_i)$, which agree with the original values on each owner's items because titles require $d_i\ge0$. Price the four choices ordinary, marked ordinary, title, marked title at
\[
 0,\qquad p_*-y_*,\qquad h-q,\qquad h-q+p_* .
\]
The assigned option maximizes value minus price when we use $qR_i$ as the ordinary value for observer $i$. This follows from Definition~\ref{premium:priced}. Raising $\kappa_i$ to $K_i$ preserves the comparisons since $K_i=1$ when raised and $qR_i\ge1$. The actual ordinary bundle may be worth less to another observer, which only relaxes the comparison.

Give one $A$ to every unmarked ordinary agent, using $l$ copies. Raise each recipient's price by one. All prices are now at least $h-q$, so comparison with the title guarantees each agent value at least $K_i$, while comparison with the ordinary option guarantees $qR_i$. These bounds cover every deletion from a position that received no $A$ increment. Give the remaining copies of $A$ one at a time to a position of minimum price, raising its price by one. At each position that received an increment, the price just before its last increment is at most every final price. Since every deletion loses at least one in the raised values, the maximizing comparisons cover all these remainders. This proves EFX and exhausts all supplies.
\end{proof}

\begin{corollary}\label{narrow:priced}
At any event, if $B<(q+1)g_0$ and
\[
 A\ge qs+(s+g_0)\lceil h-q\rceil_+,
\]
there is a complete EFX allocation.
\end{corollary}
\begin{proof}
The priced choice in Lemma~\ref{narrow:unit} required only the strict bound on $B$. Put the marks exactly on $W$ and use the same four prices. At each position with price $b$ give $\lceil h-q-b\rceil_+$ copies of $A$ and increase its price accordingly. Title holders need no copies. Each other position needs at most $\lceil h-q\rceil_+$, within the stated budget. All prices now reach $h-q$, and every increment used a price strictly below $h-q$. We can therefore add any remaining copies at minimum price. The deletion comparisons in the preceding proof apply unchanged.
\end{proof}

\subsection{Replacing the lower positions}

\begin{theorem}\label{narrow:finish}
Under the hypotheses of Appendix~\ref{app:ladder}, if $A>A_{\rm end}$ and $h+a<q+1$, a complete EFX allocation exists.
\end{theorem}
\begin{proof}
Assume the contrary. Use the full discount $\alpha=a$. By the perturbation $q<h$, so $M=q+1$, $U>h$ and $0<h-Q<1$. By Lemma~\ref{narrow:unit},
\[
 A<sM,\qquad B>Mg_0,\qquad
 \widehat A=sM+m_0,\qquad n_0=\widehat A-A>m_0 .
\]
Lemma~\ref{ladder:exit} gives $n_0+k<r_0$. Replace every ordinary $G$ bundle by $V=MB$. Each former lower position uses one of the missing copies and releases its entire height. To track the new deficit and the remaining stock, put
\[
 n=n_0-m_0,\quad r=r_0-m_0,\qquad
 A=sM-n,\quad B=Mg_0+r,\quad 0<n<n+k<r\le r_0\le q .
\]
A former lower agent now earns $M\rho_i>q\rho_i+(h-Q)=h+S'_i$, and a former upper agent earns $U+S'_i>h+S'_i$. Hence
\begin{equation}\label{narrow:types}
 \kappa_i\le h+S'_i<M\rho_i\quad(i\in G\setminus Z_X),
 \qquad \kappa_i=h+S'_i>q\rho_i\quad(i\in G\cap Z_X).
\end{equation}

\paragraph{Choosing the initial bundles.}
For a positive integer $z$ specified below, choose $\nu\in F$ attaining $H(z)$. Give this agent a distinguished bundle $D$ in an ordinary position. If $\nu$ held $C$, move that copy to $J$. Let $T$ denote the resulting set of singleton owners in both groups. Every member has value $h+S'_i$. The other $s-1$ ordinary $F$ agents form a set $P_0$ with
\begin{equation}\label{narrow:plain}
 S_i=0,\qquad \kappa_i\le h,\qquad \rho_i\le\rho_\nu
 \qquad(i\in P_0).
\end{equation}
The last comparison uses $z>0$ and maximality at $z$. Write $P=MA$.

\begin{enumerate}[label=\textup{(\roman*)}]
\item If $H(r)\ge n-\delta$, take the least positive $z$ reaching $n-\delta$ and give
\[
 D=(M-n)A+zB,\qquad P\text{ to each member of }P_0 .
\]
Here $z\ge n$ since $H(z)<z$. This case always applies when $A>A_{\rm fin}$, since $H(r_0-1)\ge n_0-\delta$ and decreasing the argument by one decreases $H$ by at most one.

\item Otherwise Lemma~\ref{ladder:exit} gives $n_0=\beta+1+L$, $0<L<s$, with the least positive $z$ reaching $\beta$ satisfying $z>\beta$ and $z+L+k<r_0$. If $n>\beta+1$, put $m'=L-m_0=n-\beta-1$. Give
\[
 D=(q-\beta)A+zB,\qquad qA+B\text{ to }m'\text{ members of }P_0,
 \qquad P\text{ to the rest}.
\]
Here $0<m'<s$ and $z+m'<r$.

\item In the remaining case $n\le\beta+1$, we have $H(r)\ge n-1$. Indeed, if the $z$ of (ii) exceeds $r$, then $z-r<m_0-L=\beta+1-n$ and the bid falls by less than one per step. Otherwise $H(r)\ge\beta$. Reset $z=r$ and use the bundles of (i).
\end{enumerate}

All three choices exhaust the stock $A$ and assign all $k$ copies of the scarce type. The unassigned $B$ count is $r-z$ or, in (ii), $r-z-m'$. To check EFX, write $D=xA+zB$ and let $w=n-\delta$ in (i) and (iii) and $w=\beta$ in (ii). In each case $H(z-1)\le w$. In the first two cases this follows from minimality. In the third it follows because (i) did not apply.

For an $F$ observer the largest remainder from $D$ has value $x+(z-1)\rho_i$, and for $G$ it has value $x-1+z\rho_i$. Both are at most $x+w+S'_i$ by \eqref{ladder:controls}. Here $x+w=h$ in (i) and (iii), and $x+w=q$ in (ii). Every agent reaches the corresponding lower bound on her own value except possibly $\nu$ in (iii). That agent earns at least $q+S_\nu$ and need only cover remainders at other positions. All deletions outside $D$ cost at most $qR_i$. Thus EFX holds with every agent earning at least $q\rho_i$, and every $G$ agent at least $h+S'_i$. In (iii) the allocation is complete.

\paragraph{Adding $B$ to a position.}

In (i) and (ii) we still have to distribute the remaining copies. Keep the initial bundles as labeled positions. Write $Y^j$ for position $Y$ with $j$ additional copies of $B$. Agents may exchange entire positions, including any additions. Maintain EFX, the floor $q\rho_i$ and the rule that no $G$ agent holds a position containing $A$. In (ii) maintain also the stronger $G$ floor $h+S'_i$. In (i) fix each member of $G\cap T$ at its initial position, permitting additions there. All agents except those fixed are active.

Before each addition, among the permitted permutations that weakly improve every agent, choose one maximizing the sum of utilities. This preserves EFX because each observer faces the same set of targets and her own utility does not fall. Draw an arrow between active agents when the first strictly envies the second and may take the second agent's position. Rotating along a directed cycle would strictly improve the sum. The graph is therefore acyclic and has a source, an agent with no incoming arrow. Two $F$ agents cannot strictly envy one another simultaneously: both exchanges are admissible, so the two edges would form a directed cycle. Write $u_i$ for current utility.

On a position without $A$, one can append $B$ whenever nobody envies the current bundle. Deleting $B$ returns the old bundle and deleting $C$, when present, leaves at most $rB$, covered by the floor. On a position $xA+yB$ with $x>0$, it suffices that no $F$ agent envies it and
\begin{equation}\label{narrow:append}
 x+(y+1)\rho_i\le u_i+1\qquad(i\in G).
\end{equation}
Indeed the most expensive deletion removes $B$ for $F$ and $A$ for $G$.

\paragraph{Finishing (ii).}
All agents are active. If every observer can take the source's position, nobody envies it. On a position containing $A$, let $Y$ denote its total number of $B$ copies after the proposed addition. For $D$, $qA+B$, and $P$ respectively, the stock bounds are
\[
 Y\le r-1,\qquad Y\le r-z,\qquad Y\le r-z-1 .
\]
These bounds follow by counting the initial $B$ copies elsewhere. In particular, the other mixed positions account for at least one such copy. Since $z>\beta$, each bound gives $x+Y\le q+r_0-\beta-1$. By \eqref{ladder:prices}, for $i\in G$,
\[
 x-1+Y\rho_i
 \le x-1+p+S'_i-(r_0-Y)
 \le q-\beta-2+p+S'_i<q+S'_i
\]
as $p=1+\beta+\omega$ with $\omega<1$. Thus \eqref{narrow:append} holds. Every agent in F may take the source's position, so no such agent envies it. Together with the bound for G, this lets us place the next $B$. This completes (ii).

\paragraph{Finding a position in (i).}
Suppose there is still a $B$ to place and no permitted addition has yet been found. We may assume all positions based on $C$ are equal, say $C^c$. Otherwise give $B$ to a shortest one. Deleting a $B$ from a longer one shows that nobody envies the shortest one. Likewise all positions based on $V$, if present, are $V^d$. Set $d=c$ if none are present.

Our first goal is to find a position containing $A$ that no $F$ agent envies. Consider a position with no incoming arrow. If it is $C^c$, no active agent envies it, and neither does any fixed agent, so append there. If it is $V^d$, we can likewise append there unless some fixed agent envies it. In that case $c\le d$ by \eqref{narrow:types}. Each active $G$ agent values her own bundle at least as much as $V^d$ and hence must occupy a $V^d$ position, since $C^c$ would be worth less to that agent. Now no $G$ agent envies $C^c$. By counting, all the pure B bundles are now in G. Repeat the maximization just on $F$. A position with no incoming arrow there either allows an addition at $C^c$ or is the required position. This argument retains the absence of mutual envy within $F$.

Consider \emph{any} position $xA+yB$ with $x>0$ that no $F$ agent envies. Unless it allows an addition, some $i\in G$ violates \eqref{narrow:append}. If $V$ is present, EFX gives
\[
 (q+d)\rho_i\le u_i < x-1+(y+1)\rho_i\le(x+y)\rho_i .
\]
Hence $x+y\ge M+d$. Every $F$ agent strictly prefers this position to $V^d$ since $\rho_i<1$ on $F$ and at least one of its items is of the preferred type. Thus no $F$ agent holds $V^d$, and by counting, all ordinary $G$ agents occupy the $V^d$ positions. If $d<c$, even the fixed agents cover the full value of $V^d$ by \eqref{narrow:types}, so append there. Consequently $c\le d$, also valid in the absence of $V$. We obtain
\begin{equation}\label{narrow:reserve}
 u_i\ge h+S'_i+c\rho_i\ge\kappa_i+c\rho_i\qquad(i\in G).
\end{equation}
Some $F$ agent must therefore envy $C^c$, or we could append there. Moreover, the position under consideration has at least $c$ additional $B$ copies. Otherwise even after the addition the initial bound $h+S'_i$ on deleting $A$, together with \eqref{narrow:reserve}, would give \eqref{narrow:append}.

This position cannot be $P^y$. Indeed, $y\ge c$ and the absence of envy toward this position would force every $F$ agent holding $C^c$ to have $\kappa_i\ge M>h$, hence to belong to $Z_X$. The fixed $G$ agents on the $C$ positions are exactly $G\cap Z_X$. Thus all $k$ positions based on $C$ would be occupied by the $k$ members of $Z_X$. All remaining $F$ agents have $\kappa_i\le h$ and value their own positions at least as much as $P^y$, ruling out envy of $C^c$. So each $P$ position has an incoming arrow from $F$. They all have the same supplement $y$, since otherwise removing one extra copy from a longer one shows that nobody envies the shortest one. Thus the position that no $F$ agent envies must be $D^x$ for some $x\ge c$. In particular if $V$ is present then
\begin{equation}\label{narrow:size}
 M-n+z+x\ge M+d .
\end{equation}

\paragraph{Returning the distinguished bundle.}
The original bidder $\nu$ strictly prefers $D^x$ to $C^c$. Indeed, the original $D$ gives the bidder at least $h+S_\nu\ge\kappa_\nu$, and the perturbation excludes equality with $\kappa_\nu$ because the mixed bundle has value on the coarser grid while the singleton does not. Since $\nu$ does not envy $D^x$, the bidder occupies $D^x$ or $P^y$.

Suppose a holder of $P^y$ envies $C^c$. No $F$ holder of $C^c$ can then envy $P^y$, by absence of mutual envy. All positions built on this pure base are identical, so the incoming arrow to one of them from $F$ must come from the holder of $D^x$. Whether $\nu$ occupies $P^y$ or $D^x$, this gives
\begin{equation}\label{narrow:transfer}
 M+y\rho_\nu\ge M-n+(z+x)\rho_\nu\ge h+c\rho_\nu .
\end{equation}
It follows that $M+y\rho_i\ge\kappa_i+c\rho_i$ for every $i\in P_0$, by \eqref{narrow:plain}. If $y<c$, use $(c-y)\rho_i\le(c-y)\rho_\nu$, and otherwise use $M>h$. These comparisons are strict by the same grid argument. Thus no member of $P_0$ can be on $C^c$, since it would envy $P^y$. The agents in $P_0\cup\{\nu\}$ fill all the $P$ and $D$ positions. None of those on $P$ envies $C^c$, a contradiction.

Hence the only agent envying $C^c$ is the current holder $o$ of $D^x$. The bidder $\nu$ occupies $P^y$, so \eqref{narrow:transfer} and its consequence for $P_0$ hold again. Give $D^x$ back to $\nu$. If $o\in P_0$, give $o$ the freed $P^y$. Otherwise some $v\in P_0$ is on $C^c$ by counting. Give $v$ the freed $P^y$ and $o$ that $C^c$. All agents except possibly $\nu$ weakly improve and now cover the full value of $C^c$.

It remains to check the bidder, whose utility may have fallen. The bidder now covers $q\rho_\nu$, $C^c$, and $V^d$ when present by \eqref{narrow:size}. For $y=0$ a deletion from $P$ costs only $q$. For $y>0$, the old EFX comparison against $P^y$ gives, respectively,
\[
 (z+x-y+1)\rho_o\ge n>0
 \qquad\text{or}\qquad
 (c-y+1)\rho_v\ge M-\kappa_v\ge M-h>0 .
\]
The coefficients are positive, so \eqref{narrow:plain} lets us replace each ratio on the left by $\rho_\nu$. In the first case this directly covers $M+(y-1)\rho_\nu$ from $D^x$. In the second case use $M+(y-1)\rho_\nu\le h+c\rho_\nu$. This restores EFX for the bidder too. Now append one $B$ to a $C^c$ position.

Each round ends with one fewer unassigned copy of $B$ and preserves all the required conditions, even when the last reassignment is needed. Induction on the remaining stock completes (i), contradicting the assumption of failure.
\end{proof}

\nextappendix
\section{Choosing the discount and the number of layers}\label{app:selection}

Suppose $A>A_{\rm end}$ and no complete EFX allocation exists. Each ordinary layer we set aside increases the deficit of $A$ by $f$ and reduces the number of available copies of $B$ by $g$. We choose the last layer for which the saving from the remaining copies can cover the deficit, treating separately the case in which even the initial saving is insufficient.

\subsection{The price and the range of comparisons}

First compare the stock with the cost of raising all positions
to at least the price of a singleton at the original prices. Put
\[
 A_0=sM+m_0(M-q)+e\lceil h-U\rceil_+,\qquad
 \alpha=
 \begin{cases}a&A<A_0,\\0&A\ge A_0.\end{cases}
\]
Set $Q=q-\alpha$, $v=h-Q$, $d_L=\lceil v\rceil$,
$\ell=d_L-(M-q)$ and $S'_i=S_i+\alpha\mathbf1_{\{i\in L_0\}}$.
The cost and the signed deficit before reserving any layers are
\[
 \widehat A=sM+m_0d_L+e\lceil h-U\rceil_+,\qquad
 n_0=\widehat A-A .
\]
Here $\widehat A\ge A_0$, with equality when $\alpha=0$.
The discount can raise the number of copies required on each lower
position, so we omit it when the original construction is affordable.
The event and the perturbation give $q<h$ and $0<\delta=M-h<1$.
If $A\ge A_0$ and $h\le q+1$, then $M=q+1$ and
$A\ge s(q+1)$, covered by Lemma~\ref{narrow:unit}.
If $A<A_0$ and $h+a<q+1$, use Appendix~\ref{app:narrow}.
Henceforth $v\ge1$. In particular the lower positions have positive height.

For either discount, \eqref{ladder:prices} gives the support bounds
\begin{equation}\label{selection:support}
 \begin{aligned}
 1+(q-1)\rho_i&\le Q+S_i &&(i\in F),\\
 q\rho_i&\le Q+S'_i &&(i\in G).
 \end{aligned}
\end{equation}
Indeed, removing the discount relaxes the first bound everywhere and
the second off $L_0$, while $Q+S'_i$ is unchanged on $L_0$. Consequently
$z\rho_i-S'_i\le z-\alpha$ for $i\in G$ and $0\le z\le q$.
We also need to compare the bids across groups. For an integer
$w_*\ge1$, we have \emph{control through $w_*$} if both bounds below
hold for every integer $z$ in their respective ranges.
\begin{equation}\label{selection:control}
 z\rho_i-S'_i\le
 \begin{cases}
 1+H(z-1)&1\le z\le w_*,\\
 H(z)&0\le z<w_*
 \end{cases}
 \qquad (i\in G).
\end{equation}
It suffices to check the first bound at $w_*\ge1$. As $z$ decreases,
the left side falls by at least one per step and the right by at most
one. For integer $z<w_*$ we have $z+1\le w_*$, so applying the first
bound at $z+1$ gives the second at $z$.

\begin{lemma}\label{selection:range}
There is control through $r_0$ if $A<A_0$ or $L_0=\varnothing$,
and through at least $r_0-1$ in every case.
\end{lemma}
\begin{proof}
The first assertion follows from \eqref{ladder:controls}, since only
agents in $L_0$ lose surplus when we remove the discount. For $A\ge A_0$,
take a global maximizer of the original mixed bid
\[
 b_i(z)=(z-1)\rho_i+R_i-S_i,\qquad z=r_0-1\ge1 .
\]
If the maximizer lies in $L_0$, this is precisely a lower-position
offer with one copy of B charged to the old position. The reserve
construction of Lemma~\ref{prices:reserve} then gives a contradiction.
Its cost is at most $sq\le A$, since the maximum is at least
$b_J(z)\ge1$. If the maximizer lies in $F$, its bid equals
$1+H(z-1)$. If it lies in $G\setminus L_0$, its surplus is unchanged,
so its bid is at most $1+H(z-1)$ by the discounted comparison.
In either case that number bounds every original $G$ bid.
\end{proof}

\begin{lemma}\label{selection:regular}
For every $i\in G$ we have $\kappa_i-q\rho_i\ne h+\alpha-q$
and $\rho_i\ne t+\alpha$. Moreover $h+\alpha\notin\mathbb Z$,
so $v\ge1$ implies $d_L\ge2$.
\end{lemma}
\begin{proof}
The two arithmetic scales from Appendix~\ref{app:start} serve different
purposes. At the finer scale $\Lambda=WL_*/2$ every $\Lambda\rho_i$
is an integer, as is $\Lambda \kappa_i$ for $i\in F$, whereas
$\Lambda \kappa_i$ for $i\in G$ is nonintegral. Thus $h=\kappa_J$ is
on the grid. On $F$ each $S_i$ is zero or $\kappa_i-h$, so
$p=1+H(r_0-1)$ is on the grid too. When $a>0$, a row
attaining the original maximum $p+a$ must lie in $L_0$, by
\eqref{ladder:prices}. There
$p+a=r_0\rho_i-q(\rho_i-1)$. Hence both possible discounts are on
the grid. The first excluded equality would put $\kappa_i$ on the grid.
The second would do the same for $\kappa_I=(q+1)\rho_I+h-q-t$.

The finer grid does not rule out an integral $h+\alpha$. For this we use the coarser scale $W$. If $\alpha=0$,
then $Wh=W\kappa_J\notin\mathbb Z$. If $\alpha=a>0$, the formula
on $L_0$ gives $Wm_*=W(p+a)\in\mathbb Z$. For a maximizer
$D_*\in F$ at $r_0-1$ we have
\[
 h+a=(h+S_{D_*})+m_*-1-(r_0-1)\rho_{D_*}.
\]
Here $h+S_{D_*}$ is either $\kappa_J$ or $\kappa_{D_*}$.
Only this term is nonintegral after multiplication by $W$.
Thus $W(h+\alpha)\notin\mathbb Z$ in either case. Since $W$ and
$q$ are integers, $v=h+\alpha-q$ is nonintegral as well.
\end{proof}

\subsection{Real bids and integer savings}

\begin{lemma}\label{selection:depth}
For integers $0\le x\le y$ let
\[
 H(x)=\max_{i\in F}(x\rho_i-S_i),\qquad D(x)=\lfloor H(x)+\delta\rfloor .
\]
Then $H(0)=D(0)=0$ and
\[
 0\le H(y)-H(x)\le y-x,\qquad 0\le D(y)-D(x)\le y-x .
\]
The real bounds are strict for $x<y$. Also
$H(x)+H(y)\le H(x+y)$. For $0<c\le D(y)$ integral the first
quantity $u$ with $D(u)\ge c$ satisfies
\begin{equation}\label{selection:hit}
 c\le u\le y,\quad D(u)=c,\qquad H(u-1)<c-\delta\le H(u).
\end{equation}
\end{lemma}
\begin{proof}
Every surplus is nonnegative and $S_J=0$. Comparing the maximizing
rows at the two endpoints gives the real bounds since $0<\rho_i<1$
on $F$. Taking floors preserves the integer increment bound. For
superadditivity, choose the larger slope among the maximizers at $x,y$
and evaluate its bid at $x+y$. This can only increase the sum of the
linear terms, and the omitted intercept is nonpositive.
Finally, $D(u)\ge c$ is equivalent to $H(u)\ge c-\delta$.
A first crossing cannot skip an integer, and $D(u)\le u$.
\end{proof}

\subsection{The three possible residual balances}

For $j\ge0$ whole layers put
\[
 r=r_0-jg,\qquad n=n_0+jf .
\]
If $n<0$, the reference allocation leaves $-n$ copies of $A$ unassigned. If $n>0$, we need to save $n$ copies of $A$. The following theorem reduces the proof to three cases.

\begin{theorem}\label{selection:frontier}
After the exits above, one of the following holds for some $j$.
\begin{enumerate}[label=\textup{(\roman*)}]
\item A second crossing, with $w=r\ge2$, control through $w$ and
integers $b\ge0$, $0<L<s$ such that
\[
 n=b+1+L,\qquad b+1-\delta<H(w-1)<b+1 .
\]
\item A spread, with $w=r-g>0$ and control through $w+1$. There
are integers $b\ge0$, $0\le E<s$ satisfying
\[
 b=n+h_F+E,\qquad b\le H(w),\qquad H(w-1)\le b+1-\delta .
\]
\item A transfer, with $w=r-g>0$, control through $w+1$ and
\[
 0\le P=n+h_F-D(w)\le h_F,\qquad D(w)-\delta\le H(w-1).
\]
\end{enumerate}
In (ii) and (iii), $n\le D(w)<n+f$ and $n>0$ implies $n+k<r$.
\end{theorem}

\begin{proof}
We first check whether even the largest available bid can cover the
initial deficit. If $n_0>D(r_0)$, then $A<A_0$ and $\alpha=a$.
The first alternative of Lemma~\ref{ladder:exit} is impossible, since
it gives $n_0\le D(r_0-1)$. The other gives (i) with $j=0$.

Otherwise take the largest $j$ such that $r>0$ and $n\le D(r)$.
The initial index is admissible, and $g\ge1$ bounds the set of
admissible indices. If $r>g$ then maximality gives
\begin{equation}\label{selection:stop}
 D(r-g)<n+f .
\end{equation}

If $n\le0$ then $\alpha=0$. When $r\le g$, the menu of
Lemma~\ref{partial:active} assigns all $r$ extra copies of B
to $G$ and completes the allocation, since $A\ge A_0+jf$.
When $r>g$ we already have $n\le D(r-g)$.

If $n>0$ there is control through $r$. Indeed $j>0$ implies
$r<r_0$, and $j=0$ implies $A<\widehat A$ and hence $A<A_0$.
Use \eqref{selection:hit} with $c=n$, obtaining $u\le r$.
If $r-u\le k$, Lemma~\ref{partial:first} completes the allocation
because the least quantity reaching $n-\delta$ is $u$.
If $1\le r-u\le g$, use the menu of Lemma~\ref{partial:active}
for $r-u$ extra copies of B. Its cost is at most $\widehat A$
including the $sM$ term. Control through $u+1$ gives the strong
comparison at $u$. Apply Theorem~\ref{minimum:main} with $(y,\nu,z)=(u,n,r-u)$, since $A+n=\widehat A+jf$. Thus $r-u>\max(k,g)$, implying $n+k<r$
and $n\le D(r-g)$ by monotonicity.

In both remaining cases put $w=r-g$. Then $w>0$,
$n\le D(w)<n+f$ by \eqref{selection:stop}, and we have control
through $w+1$. The only endpoint needing attention is $w+1=r_0$.
It requires $g=1$, so the sole member $I$ of $G$ owns C and
$L_0=\varnothing$.

If $0\le H(w-1)<D(w)-\delta$, then $D(w)>0$. Apply Theorem~\ref{minimum:main} with $(y,\nu,z)=(w,D(w),g)$. Control through $w+1$ gives the comparison at $w$. Since $n\le D(w)$, we have $A+D(w)\ge\widehat A+jf$ even when $n$ is negative.

It remains to consider $H(w-1)\ge D(w)-\delta$. Write $d=D(w)$
locally. If $d\le n+h_F$, we have (iii). Otherwise the excess
$E=d-n-h_F$ satisfies $0<E<s$. To obtain (ii) we need a saving
that the real bid reaches. If $d\le H(w)$, use (ii) with
$b=d$, since $H(w-1)<H(w)<d+1-\delta$. If $H(w)<d$, then
$d\ge1$ and $H(w)\ge d-\delta>d-1$. For $H(w-1)\le d-\delta$
we may therefore use (ii) with $b=d-1$ and $E-1$ extra positions.
The only remaining possibility is
\[
 d-\delta<H(w-1)<H(w)<d.
\]
Here $w\ge2$ because $H(0)=0$. Reserving one more layer turns
the excess into a shortage. Increase $j$ by one. The residual
stock is now $w$ and the deficit is $n+f=d+(s-E)$. Taking
$b=d-1$ and $L=s-E$ gives (i).
\end{proof}

\nextappendix
\section{Partial layers and the first crossing}\label{app:partial}

\subsection{Deletion bounds and restoration}

For agent \(i\), recall the normalized value \(V_i(xA+yB+cC)=x+y\rho_i+c\kappa_i\).
We say that \(i\) \emph{covers} \(Y\) at level \(L\) when
\[
 V_i(Y)-V_i(p)\le L\quad(p\text{ present in }Y),
 \qquad V_i(Y)-R_i\le L .
\]
For a bare \(C\), the second inequality is what allows us to add
another layer. For a bundle containing \(A\) or \(B\), it follows
from the first.

\begin{lemma}\label{partial:restore}
Suppose that the bundles use \(A-jf,B-jg,k\) units, and that each
agent covers every bundle at the value of its own bundle. Give \(j\)
copies of \(A\) to each member of \(F\) and \(j\) copies of \(B\) to
each member of \(G\). The allocation is complete and EFX.
\end{lemma}
\begin{proof}
Agent \(i\) gains \(jR_i\). After deletion of an old item from a
target, the remainder gains at most \(jR_i\). After deletion of a
new item, the remainder has value at most \(V_i(Y)+(j-1)R_i\),
where \(Y\) is the old target. In this case use the second inequality.
\end{proof}

For the rest of the appendix, let \(r=r_0-jg\) and
\(n=\widehat A+jf-A\). We use the support inequalities of
Appendices~\ref{app:ladder} and~\ref{app:selection},
\begin{equation}\label{partial:support}
 \alpha\ge0,\qquad
 q\rho_i\le Q+S'_i\quad(i\in G),\qquad
 1+(q-1)\rho_i\le Q+S_i\quad(i\in F).
\end{equation}
Here \(Q=q-\alpha\) and \(S'_i=S_i+\alpha\) on \(L_0\), with
\(S'_i=S_i\) elsewhere. In particular
\(h+S'_i\ge\max\{K_i,qR_i\}\).
In \(G\) the original bases \(qB,(q+1)B,C\) have prices \(Q,U,h\).
Every \(i\in G\) assigns each base a value of at most its price plus \(S'_i\),
with equality on her own original base. For the \(C\) bound we may
even use \(K_i\) in place of \(\kappa_i\).

\subsection{A first crossing with room on the C positions}

\begin{lemma}\label{partial:first}
Suppose \(n>0\) and \(1\le R\le r\). Assume
\[
 H(R)\ge n-\delta,\qquad
 R\rho_i-S'_i\le 1+H(R-1)\quad(i\in G).
\]
Let \(y\) be the least positive integer with \(H(y)\ge n-\delta\).
If \(r-y\le k\), a complete EFX allocation exists. In particular
\(r\le n+k\) suffices.
\end{lemma}
\begin{proof}
The first crossing has two uses. It gives the bidder enough value
to cover the deficit and bounds what others see after one deletion.
The slopes of \(H\) lie in \((0,1)\). For integer \(z\), stepping
down from \(R\) gives
\[
 \begin{aligned}
 z\rho_i-S'_i&\le1+H(z-1) &&(1\le z\le R),\\
 z\rho_i-S'_i&\le H(z) &&(0\le z<R)
 \end{aligned}
 \qquad(i\in G),
\]
with both bounds valid on the overlap. The left side falls by at
least one per step, so the first bound propagates to the left.
Using it one step ahead gives the second bound, starting at \(R-1\).
As \(H(0)=0\), we have \(H(y-1)<n-\delta\) and
\(n-1<n-\delta\le H(y)\le y\). Hence \(n\le y\le r\le q<M\).

Choose \(d_*\in F\) attaining \(H(y)\). If this bidder held \(C\),
move that copy to \(J\). This leaves \(h_F\) holders in \(F\), each
with \(\kappa_i=h+S_i\). All ordinary \(F\) agents except \(d_*\)
have \(S_i=0\). Give \(d_*\) the bundle \((M-n)A+yB\), the other
ordinary \(F\) agents \(MA\), and each ordinary \(G\) agent her old
base plus \(\lceil h-\pi\rceil_+\) units of \(A\) at base price
\(\pi=Q\) or \(U\). Give one \(B\) each to \(r-y\) distinct holders
of \(C\) in either group. The \(A\) count is \(\widehat A-n=A-jf\),
and exactly \(r\) extra copies of \(B\) were used.

Every agent receives value at least \(h+S'_i\), including \(d_*\)
since \(M-n+H(y)\ge h\). This level also covers the bidder's bundle.
The most valuable remainder comes from deleting \(B\) for observers
in \(F\) and \(A\) for observers in \(G\). Indeed,
\[
 (y-1)\rho_i-S_i\le H(y-1)\quad(i\in F),\qquad
 y\rho_i-S'_i\le1+H(y-1)\quad(i\in G).
\]
For an ordinary \(G\) base with \(b\) copies of \(B\),
\(b\rho_i\le\pi+S'_i\) on \(G\) and
\(1+(b-1)\rho_i\le\pi+S_i\) on \(F\), by
\eqref{partial:support} and \(U\ge q+1\).
Thus at positive height \(x=\lceil h-\pi\rceil_+\), the last
increment has price \(x-1+\pi<h\), which suffices for coverage.
At height zero a deletion leaves at most \(qB\).
The remaining targets are \(MA,C,C+B\), covered by
\(M-1<h\) and \(h+S'_i\ge\max\{K_i,qR_i\}\).
Apply Lemma~\ref{partial:restore}.
\end{proof}

\subsection{A partial B layer on G}

For each possible number of extra copies of $B$ we construct a collection of bundles and prices on $G$, which we call a \emph{menu}. The prices determine how many copies of $A$ suffice to reach $h$. We also bound the value of each remainder after subsequent additions of $A$, since Appendix~\ref{app:minimum} uses the same menu with a bidder in $F$.

\begin{lemma}\label{partial:active}
Assume \eqref{partial:support}, \(v=h-Q\ge1\), and the separation
conditions \(\kappa_i-q\rho_i\ne v,\ \rho_i\ne t+\alpha\) for \(i\in G\)
from Lemma~\ref{selection:regular}. For every integer \(0\le z\le g\)
there are bases \(Y_l=b_lB+c_lC\) on \(G\), prices \(\pi_l\), and
surpluses \(\sigma_i\) with the following properties.
\begin{itemize}
\item There are \(k_G\) single copies of \(C\) in distinct bases, and
\(\sum_{l\in G} b_l=q m_0+(q+1)e+z\). On ordinary bases
\(q\le b_l\le q+2,\ \pi_l\ge b_l-\alpha\). On bases containing \(C\),
\(b_l\le1,\ \pi_l\ge h+b_l\).
\item We have \(\sigma_i=S_i\) on \(F\), \(\sigma_i\ge\max\{\alpha,S'_i\}\)
on \(G\), and \(V_l(Y_l)=\pi_l+\sigma_l\) on \(G\).
Every agent \(i\) covers \(Y_l\) at \(h+\sigma_i\) and covers
\(Y_l+(x+1)A\) at \(\pi_l+x+\sigma_i\) for every integer \(x\ge0\).
\item The cost \(C_A=sM+\sum_{l\in G}\lceil h-\pi_l\rceil_+\)
satisfies
\[
 C_A\le\widehat A,\qquad
 \widehat A-C_A\ge
 \begin{cases}
 z-k_G &\text{if }U<h,\\
 z-k_G-e &\text{if }U\ge h,\ d_L\ge2 .
 \end{cases}
\]
\end{itemize}
If \(r=z\) and \(A\ge C_A+jf\), the allocation can be completed.
\end{lemma}
\begin{proof}
We first reduce the deletion checks to two price comparisons.
In addition to the counts, price bounds and equalities for the owners
above, require for \(i,l\in G\)
\begin{equation}\label{partial:demand}
 b_l\rho_i+c_l K_i\le\pi_l+\sigma_i,\qquad
 b_l=q+2\ \Longrightarrow\ (q+1)\rho_i\le h+\sigma_i.
\end{equation}
On \(F\), \eqref{partial:support} and \(h-Q\ge1\) imply
\((q+1)\rho_i\le h+S_i\). This covers the longest possible
ordinary remainder at height zero. The bounds for \(C\) and \(C+B\)
are immediate. For positive heights it suffices to have
\[
 b_l\rho_i+c_lK_i\le\pi_l+\sigma_i,\qquad
 1+(b_l-1)\rho_i+c_l\kappa_i\le\pi_l+\sigma_i\quad(b_l>0).
\]
The first bound handles deletion of \(A\) or \(C\), and the second
handles deletion of \(B\). On \(G\) both follow from \eqref{partial:demand}.
On \(F\), for ordinary bases start at \(q\) in \eqref{partial:support}.
Each additional copy raises the left side by \(\rho_i\le1\), and the
price lower bound rises by one. For a \(C\) base use
\(K_i\le h+S_i\) and \(\pi_l\ge h+b_l\).

\paragraph{One common premium.}
Write \(N_*=\{i\in G:\rho_i>v\}\). If \(U\le h\) or
\(z\ge |N_*|\), take a set \(W\) of the \(z\) highest ratios in \(G\).
Let \(\beta\) be the largest unselected ratio, or \(1\) if all are
selected. More generally one may use any separating price \(\beta\ge1\)
with \(U\le h\) or \(\beta\le v\). Our choice has this property.
Keep the old bases and add \(B\) exactly on \(W\). Their prices and
surpluses become
\[
 \pi_l=\pi_l^0+\beta\,\mathbf{1}_{l\in W},\qquad
 \sigma_i=S'_i+(\rho_i-\beta)_+\quad(i\in G),\qquad
 \pi_l^0\in\{Q,U,h\}.
\]
The separating price ensures equality for the owner. The extra
surplus covers either choice for any observer in \(G\). Also
\(S'_i\ge\alpha\) by \eqref{partial:support}. The second part of
\eqref{partial:demand} follows from the old upper price if \(U\le h\).
Otherwise use \(q\rho_i\le Q+S'_i\) and \(Q+\beta\le h\).
Each selected ordinary position of positive height saves at least
one \(A\). Among the selected positions, only those holding C or
already at height zero can fail to contribute. The prices determine
the exact cost, including at ties.

\paragraph{Two quotas.}
Suppose \(U>h\) and \(z<|N_*|\). Relative to the lower position, put
\[
 x_i=\rho_i-v,\qquad d_i=K_i-q\rho_i-v,\qquad
 T=U-h=t+\alpha-v .
\]
The separation hypothesis gives \(d_i\ne0\) since \(q\rho_i+v>1\) on \(G\).
The old choices maximize \(0,d_i,x_i-T\) for the lower position,
\(C\), and the upper position, respectively. In \(N_*\) the old
\(C\) holders satisfy \(d_i>0,\ x_i-d_i\le T\), the lower agents satisfy
\(d_i\le0,\ x_i\le T\), and the upper agents satisfy
\(x_i>T,\ d_i\le x_i-T\). All old upper agents belong to \(N_*\).
Thus we can choose both the title holders and the recipients of
extra copies by Lemma~\ref{premium:flags}. The construction in
Lemma~\ref{excess:bonus} supplies \eqref{partial:demand}, the owner
and price conditions, and \(e+z\) extra copies of \(B\) in total above
a baseline of \(q\) on each ordinary position and zero on each
\(C\) position. If \(u\) ordinary positions receive at least one
extra copy, the construction gives \(u\ge e\), and all \(u\)
have price at least \(h\). An ordinary position can receive at most
two extra copies, and a position holding C at most one. Since \(2u+k_G\ge e+z\),
\[
 C_A\le sM+(m_0+e-u)d_L,\qquad
 \widehat A-C_A\ge(u-e)d_L .
\]
This proves both applicable bounds, using \(2(u-e)\ge z-k_G-e\)
when \(d_L\ge2\).

\paragraph{Using the remaining A stock.}
Extend the menu to \(F\) using the original empty or \(C\) bases at
prices \(0,h\). The same coverage bounds and equalities for owners
hold directly. Give each position height \(x_l=\lceil h-\pi_l\rceil_+\).
Add any remaining copies of \(A\), apart from the \(jf\) set aside,
one at a time to a position minimizing \(\pi_l+x_l\). Throughout,
\[
 \pi_i+x_i\ge h,\qquad
 x_l>0\ \Longrightarrow\ \pi_l+x_l-1\le\pi_i+x_i
 \quad\text{for all }i.
\]
Indeed, the left side of the second comparison is initially below \(h\).
Whenever a position receives an increment, its new left side is the
previous minimum. Since agent \(i\) receives value \(\pi_i+x_i+\sigma_i\),
the coverage bounds allow us to apply Lemma~\ref{partial:restore}.
In particular, with \(\alpha=0\) and \(h\ge q+1\), the condition
\(A\ge A_0+jf\) suffices whenever
\(0\le r\le g\).
\end{proof}

\subsection{One full G layer and the remaining F positions}

Once we give every agent in $G$ a copy of $B$, we may take an $A$ from some of their bundles. We must choose the bundles in $F$ so that these transfers preserve EFX in both directions.
Assume \(v\ge1\) and use the rounded bound from
Appendix~\ref{app:prices},
\begin{equation}\label{partial:rounded}
 \ell=d_L-(M-q)=\lceil\alpha-\delta\rceil
 \le q(1-\rho_i)+S_i\qquad(i\in F).
\end{equation}
Here \(p\) counts lower positions promoted before we give everyone
in \(G\) one \(B\). Normally \(p=0\). For \(p>0\) assume
\(U\ge h\) and choose the \(p\) positions from
\(\{i\in L_0:\rho_i>v\}\). For the remaining quantity we require
\[
 w=r-g-p\ge0,\qquad  w\rho_i-S'_i\le H(w)\quad(i\in G).
\]
The last bound follows, for example, from the weak bid bound at
\(w+1\) as in Lemma~\ref{partial:first}. In particular \(w\le q\)
by the stock bound.

We use the following conclusions of Appendix~\ref{app:transfer}.
Let \(\tau\) count the additional transfers after the \(p\) promotions,
so \(0\le\tau\le m-p\) and \(0\le p+\tau\le m\). The \(G\)
allocation has released \(p d_L+\tau\) copies of \(A\), used \(g+p\)
extra copies of \(B\), and retained \(k_G\) copies of \(C\).
All internal comparisons hold, including coverage. Set
\(\epsilon=\mathbf{1}_{p+\tau=0}\). Each \(i\in G\) receives value at
least \(h+S'_i+\epsilon\). For an observer \(i\in F\) to cover all \(G\)
targets it suffices to reach \(h+S_i\) and, when \(p+\tau<m\),
to reach \(d_L+q\rho_i\) as well.

\begin{lemma}\label{partial:plan}
Let \(b,y,E\) be integers with \(0\le b\le y\le w,\ 0\le E<s\),
where \(E>0\) requires \(p+\tau=0\). Assume
\begin{equation}\label{partial:balance}
 p d_L+\tau+b=n+h_F+E .
\end{equation}
For a complete EFX allocation it suffices to find \(d_*\in F\) such that
\begin{align}
 y\rho_{d_*}-S_{d_*}&\ge b-\delta\,\mathbf{1}_{E=0}, \label{partial:meet}\\
 y\rho_{d_*}&\ge b-q+\ell+q\rho_{d_*}
       &&\text{if }p+\tau<m, \label{partial:pay}\\
 (y-1)\rho_i-S_i&\le b &&(i\in F),\label{partial:prev}\\
 w\rho_i-S'_i&\le b+1-\delta+\epsilon &&(i\in G).\label{partial:side}
\end{align}
If \(y<w\), require also
\(H(y)\ge b,\ H(w-1)\le b+1-\delta\).
\end{lemma}
\begin{proof}
Make an ordinary position available to \(d_*\) as in
Lemma~\ref{partial:first}. Give each \(F\) holder of \(C\) an \(A\),
give \(d_*\) the bundle \((M-b)A+yB\), and give \(MA\) to every
other ordinary \(F\) agent. Give one more \(A\) to \(E\) of these
agents, which is possible since \(E<s\). The balance equation now
gives the exact \(A\) count
\(\widehat A-p d_L-\tau-b+h_F+E=A-jf\).

Every \(F\) agent except \(d_*\) reaches \(M+S_i\) and hence, by
\eqref{partial:rounded}, \(d_L+q\rho_i\). For \(d_*\) the required
bounds follow from \eqref{partial:meet} and \eqref{partial:pay}.
Thus \(G\) targets are covered. Every agent
covers \(C+A\) and \(MA\). If \(E>0\), all reach \(M\), including
the bidder by \eqref{partial:meet} and \(G\) by \(\epsilon=1\).
This covers \((M+1)A\). The bidder's bundle is covered by all other
\(F\) agents by \eqref{partial:prev}. For \(G\), \eqref{partial:side}
even gives
\[
 M-b+w\rho_i-1\le h+S'_i+\epsilon .
\]

It remains to place \(w-y\) copies of \(B\). Restrict attention to
\(d_*\) and the ordinary \(F\) agents of initial height \(M\) without
the extra \(A\). Before each addition rotate bundles along strict
envy cycles within this group until none remain. Each rotation increases
the sum of the participants' utilities, and there are only finitely
many permutations. Choose a bundle envied by nobody in the group
and append a \(B\). Internal coverage follows since \(B\) is their
cheaper item. The participants' utilities never decrease.

To check observers outside this group, follow the bundles even when
their owners change. Each modified bundle is either \((M-b)A+zB\) with
\(z\le w\), or \(MA+zB\) with \(z\le w-y\). On \(G\) its value is at
most \(M-b+w\rho_i\), since \(y\ge b\). A fixed \(F\) observer has
value at least \(h+1+S_i\). When \(z=0\) the bundle is pure and each remainder is worth at most \(M-1\). Suppose \(z\ge1\). After a \(B\) deletion the first shape
costs at most \(M-b+H(w-1)+S_i\). For the second use
\[
 H(z-1)+b\le H(z-1)+H(y)\le H(z-1+y)\le H(w-1).
\]
The middle inequality follows by convexity and \(H(0)=0\). Both
residuals therefore cost at most \(h+1+S_i\). This consumes exactly
\(w\) copies on \(F\), including the bidder's initial \(y\).
Restore the \(j\) layers.
\end{proof}

\begin{lemma}\label{partial:spread}
With \(p=\tau=0\), let \(0\le E<s\), \(b=n+h_F+E\ge0\) and
\(w\ge1\). If
\[
 b\le H(w),\qquad H(w-1)\le b+1-\delta ,
\]
a complete EFX allocation exists.
\end{lemma}
\begin{proof}
Use the least nonnegative \(y\) with \(H(y)\ge b\), and a maximizer
at \(y\). Then \(b\le y\le w\), \eqref{partial:meet} holds, and
\eqref{partial:pay} follows by \eqref{partial:rounded}.
Minimality gives \eqref{partial:prev}, also true directly for \(y=0\).
For \eqref{partial:side} use \(H(w)\le H(w-1)+1\) and \(\epsilon=1\).
Apply Lemma~\ref{partial:plan}. The same least-\(y\) choice works for
any \(p,\tau\) satisfying its hypotheses whenever \eqref{partial:side}
is checked separately, also for \(w=b=0\) with no remaining copies.
\end{proof}

\begin{lemma}\label{partial:funded}
Let \(d'=D(w)\) and \(P'=n+h_F-pd_L-d'\).
If \(0\le P'\le m-p\), a complete EFX allocation exists. In
particular this covers \(0\le P\le m\) without promotions.
\end{lemma}
\begin{proof}
Start with \(E=0,\ \tau=P',\ b=d'\), so
\eqref{partial:balance} holds. We have
\[
 b-\delta\le H(w)<b+1-\delta .
\]
This gives \eqref{partial:side}. If \(H(w)\ge b\), use the least-\(y\)
choice of Lemma~\ref{partial:spread}. This includes \(w=0\), when \(b=D(0)=0\) and \(y=0\). Otherwise \(b>0\), \(w\ge b\),
and we first try \(y=w\). Then \eqref{partial:prev} is automatic.
The remaining question is whether the bidder can cover a lower
position that keeps its full height.

If \(H(w-1)\ge b-\delta\), use a maximizer \(d_*\) at \(w-1\).
It meets \eqref{partial:meet}. Dropping the subscript on its ratio
and surplus, we obtain
\[
 w\rho-b+q(1-\rho)
 \ge S+\rho+q(1-\rho)-\delta
 \ge 1+\alpha-\delta>\ell
\]
by \eqref{partial:support}. This is \eqref{partial:pay}.

Now \(H(w-1)<b-\delta\). A maximizer at \(w\) meets
\eqref{partial:meet}. It suffices if \(p+\tau=m\) or \(w-b\ge\ell\),
since \(w\rho-b+q(1-\rho)\ge w-b\).
Otherwise $p+\tau<m$, so we may increase $\tau$ by one and decrease $b$ by one. This preserves~\eqref{partial:balance}.
The new depth satisfies
\[
 b-1\le H(w),\qquad H(w-1)<(b-1)+1-\delta .
\]
For the new \eqref{partial:side}, integrality gives
\(w-b\le\ell-1<\alpha-\delta\). For \(i\in G\) use \(w\le q\)
and \eqref{partial:support} to obtain
\[
 w\rho_i-S'_i\le Q-(q-w)\rho_i\le w-\alpha<b-\delta .
\]
Thus the least-\(y\) choice applies at depth \(b-1\). This completes
the construction even when the initial bidder cannot pay the
unchanged lower positions.
\end{proof}

\nextappendix
\section{Extending an allocation to larger stocks of \texorpdfstring{$A$}{A}}\label{app:minimum}

\subsection{A sufficient menu and an exact crossing}

Fix an event as in Appendix~\ref{app:start} and a discount $\alpha\ge0$. Set aside $j$ layers, reserving $jf$ copies of $A$ for $F$ and $jg$ copies of $B$ for $G$. By Lemma~\ref{partial:restore} it suffices to cover every target at each observer's own utility before restoring these layers.

Fix a menu on $G$ with bases $W_v$, prices $\pi_v$, and surpluses $\sigma_i$. On $F$ put $\sigma_i=S_i$. We need only the following properties from Appendix~\ref{app:partial}.
\begin{enumerate}[leftmargin=*]
\item Each $W_v$ has one of two forms. An ordinary base $u_vB$ satisfies $u_v\ge q$ and $\pi_v\ge u_v-\alpha$. A base $C+u_vB$ satisfies $\pi_v\ge h+u_v$. There are $k_G$ bases containing C.
\item For $v\in G$, $V_v(W_v)=\pi_v+\sigma_v$, $\sigma_v\ge S'_v$ and $\sigma_v\ge\alpha$.
\item In every row $i$, $W_v$ is covered at $h+\sigma_i$. For every integer $x\ge0$, $W_v+(x+1)A$ is covered at $\pi_v+x+\sigma_i$.
\end{enumerate}
In particular $\sigma_i\ge0$ and $\kappa_i\le h+\sigma_i$ everywhere. Let the menu use the original B count on $G$ plus $z\ge1$ copies. After reserving the bidder's share, the two stock identities are
\[
 r_0=y+jg+z,\qquad \sum_{v\in G}u_v=q m_0+(q+1)e+z.
\]

Write $\nu$ for the saving required from the bidder. It need not equal the signed deficit $n$ in~\eqref{main:shift}.

\begin{theorem}\label{minimum:main}
Suppose $y,\nu\ge1$ are integers, and
\begin{equation}\label{minimum:rise}
 H(y-1)\le \nu-\delta\le H(y),\qquad
 y\rho_i-\sigma_i\le H(y)\quad(i\in G).
\end{equation}
Then there is a complete EFX allocation whenever
\[
 A+\nu\ \ge\ jf+sM+\sum_{v\in G}\lceil h-\pi_v\rceil_+.
\]
\end{theorem}
The second bound in~\eqref{minimum:rise} follows from $(y+1)\rho_i-S'_i\le1+H(y)$ on $G$ since $\sigma_i\ge S'_i$ and $\rho_i>1$. We allow equality at either end of the first bound.

\subsection{Checkpoints and the order of increments}

\begin{proof}
Write $\beta=H(y)-\nu$. This offset measures the difference between the real bid and the integer saving. Since $0\le\delta<1$, $H(y)\le y$, and $H(y)-H(y-1)\le1$,
\[
 1\le \nu\le y<q\le M,\qquad -\delta\le\beta\le1-\delta.
\]
The strict bound $y<q$ uses $r_0\le q$ and $z\ge1$. Choose a maximizer $b\in F$ at $y$. If $b$ held C in $X$, give that copy to the tied ordinary agent $J$, for whom $\kappa_J=h$ and $S_J=0$. This leaves $s$ ordinary positions including $b$. The other ordinary agents in F have zero surplus, and every F holder of C has $\kappa_i=h+S_i$. Each time we change bidder, we apply this rule anew to the event assignment.

We first construct a sequence of allocations at increasing price thresholds. For each integer $c\ge0$ put $P=M+c$ and $\lambda=h+c=P-\delta$ locally. At this checkpoint use the following bundles.
\[
\begin{array}{ll}
 v\in G & W_v+\lceil\lambda-\pi_v\rceil_+ A,\\
 i\in F\text{ holding C} & C+cA,\\
 b & (P-\nu)A+yB,\\
 \text{other ordinary agents in }F & PA.
\end{array}
\]
The bidder $b$ receives value $P+\beta+S_b$, and every agent reaches at least $\lambda+\sigma_i$. On $F$ the most valuable remainder of the mixed ordinary bundle results from deleting B and is worth at most $\lambda+S_i$ by \eqref{minimum:rise}. On $G$ deletion of A leaves at most $P-1+\beta+\sigma_i\le\lambda+\sigma_i$. A pure A bundle leaves at most $P-1$. These bounds also give the comparison obtained by subtracting $R_i$ from the full value.

The C targets on $F$, even with $c+1$ copies of A, are covered at level $\lambda+\sigma_i$, since $h\ge1$. For $G$ use the menu tests. At each position of positive height the last A was added at a price below $\lambda$.

The A count at this checkpoint is
\[
 C_c=sM+fc-\nu+\sum_{v\in G}\lceil\lambda-\pi_v\rceil_+.
\]
These counts tend to infinity, so it suffices to realize every count between $C_c$ and $C_{c+1}$. First give one A to each F holder of C, in any order. The preceding coverage bound allows these additions.

To raise the price cutoff in G from $l$ to $w$, where $h\le l\le w$, start at heights $\lceil l-\pi_v\rceil_+$ and repeatedly increase a minimum current price $\pi_v+x_v<w$ by one. The final heights are $\lceil w-\pi_v\rceil_+$. At each position of positive height the price of the last increment is at most the current minimum. At height zero use coverage at $h+\sigma_i$, since the minimum price stays at least $l\ge h$. This handles every comparison within G. We still have to check the F observers and the changing ordinary F bundles.

We use two intermediate cutoffs to coordinate the increments in the two groups. Put
\[
 W=P+\begin{cases}\beta,&\alpha\ge1,\\ \max(0,\beta),&\alpha<1,\end{cases}
 \qquad L=\min(P,W),\qquad
 \lambda\le L\le W\le\lambda+1.
\]
Raise $G$ to $L$. Every G observer now receives at least $P$ because $L=P$ or $\sigma_i\ge\alpha\ge1$. At $W$ the observer also reaches $P+\beta+\sigma_i$. Every F observer other than $b$ already covers increments up to $L$. So does $b$ unless $\beta<0$ and $\alpha<1$.

In this exceptional case, check the bidder's comparison directly by counting items. Consider a G position with new positive height $x$ and $u$ copies of B. Its price satisfies $\pi+x<P+1$. Without C, $x+u<P+1+\alpha$, hence $x+u\le P+1$. The most valuable remainder for $b$ is therefore bounded by
\[
 x+(u-1)\rho_b\le P-(u-1)(1-\rho_b)
 \le P-\nu+y\rho_b,
\]
using $u-1\ge q-1\ge y\ge \nu$. With C we have $x+u+h<P+1$, so $x+u\le c+1$ by integrality. Deleting A or B leaves value at most $c+\kappa_b\le\lambda+S_b$, and deleting C leaves at most $c+1\le\lambda$. This proves coverage in the exceptional case as well.

\paragraph{Nonnegative offset.} If $\beta\ge0$, then $L=P$. Give each of the $s-1$ pure positions in $F$ one more A. Every observer now has value at least $P$. Raise $G$ from $P$ to $W=P+\beta$. Both $b$ and the other F agents cover these increments. Give the next A to $b$.

\paragraph{Negative offset.} If $\beta<0$, then $L=W$. The bidder may fall short of the value required to cover a higher pure position. We show below how to realize each of the next $s-1$ counts separately. After $s$ increments we can return to the original ordinary F assignment with one more A at every position.

At the common endpoint the mixed bundle is $(P+1-\nu)A+yB$. Its largest remainder is covered at $\lambda+1+S_i$ on $F$ and at $P+\beta+\sigma_i$ on $G$. Pure A bundles leave at most $P$. The bidder reaches $P+1+\beta+S_b\ge\lambda+1+S_b$, so all remaining G increments through $\lambda+1$ are safe. We have reached the next checkpoint.

\subsection*{The missing counts for a negative offset}
For each intermediate count we rebuild the $F$ assignment from the event, keeping the current $G$ heights. Each $F$ holder of $C$ in that assignment receives exactly $c+1$ copies of $A$. We ask the bidder to save one fewer $A$. Let $e'=\nu-1$ and choose the least nonnegative $z'$ with $H(z')\ge e'$. It exists since $H(y)\ge \nu-\delta>e'$, and $e'\le z'\le y$. Take a maximizing bidder at $z'$ using the C transfer rule above. If $z'=0$, choose an ordinary bidder with zero surplus.

For each $0\le u<s-1$ give the new bidder $(P-e')A+z'B$, give $u$ other ordinary agents $(P+1)A$, and give the remaining ordinary agents $PA$. Every F agent now reaches $P+S_i$. At the new mixed position, deleting B when present leaves at most $P+S_i$ in each F row by minimality. When $z'=0$ the position is pure. All $F$ observers cover the G targets because the cutoff is at most $P$.

Keep the $u$ higher positions and all C positions fixed. Distribute the other $y-z'$ copies of B among the remaining ordinary F positions. Before each addition, rotate bundles along strict envy cycles within this nonempty group until no cycle remains. Each rotation increases the participants' utilities, and only finitely many permutations exist. Choose a source in the resulting acyclic envy graph. No participant envies its bundle, so adding B there preserves internal coverage since $\rho_i\le1$.

For observers outside the group, track the bundles through the permutations. The bundle of height $P-e'$ receives at most $y$ copies of B in total, and each bundle of height $P$ at most $y-z'$. For a G observer the largest remainder in either case is worth at most
\[
 P-e'-1+y\rho_i\le P+\beta+\sigma_i,
\]
since $z'\rho_i\ge e'$ on $G$. The fixed F observers reach $\lambda+1+S_i$. For the first bundle a B deletion leaves at most $P-e'+H(y-1)+S_i\le\lambda+1+S_i$. For another bundle containing B, use
\[
 H(y-z'-1)\le H(y-1)-H(z')\le1-\delta.
\]
The first inequality follows from superadditivity of $H$, since $H$ is convex and $H(0)=0$. Its argument is nonnegative whenever needed. Pure remainders are covered at $P$. We have thus used exactly $1+u$ additional copies of A, one at the bidder and the rest on the higher pure positions. Together with the common endpoint this fills the interval, including when $s=1$. Restoring the reserved layers proves the claim.
\end{proof}

\nextappendix
\section{Releasing whole units in a layer}\label{app:transfer}

After adding one $B$ to each bundle in $G$, we can take one $A$ from some of the bundles of positive height. An agent who loses an $A$ must still satisfy EFX with respect to agents who keep theirs. We show that choosing the highest-priced bundles suffices, independently of how we distribute the released copies in $F$.

A promotion replaces $d_L A+qB$ by $(q+1)B$, releasing $d_L$ copies of $A$ at the cost of one additional $B$. We count a common layer separately: a promoted position ends with $(q+2)B$ in Lemma~\ref{transfer:layer} and $(q+1)B$ in Lemma~\ref{transfer:repair}.

\subsection{Choosing the bundles of positive height}
For each ordinary position $u\in G$ let $(b_u,P_u)$ denote its B count and base price, namely $(q,Q)$ on $L_0$ and $(q+1,U)$ on $U_0$. Define the height in copies of A, the price at that height and the number of positive heights by
\[
 x_u=\lceil h-P_u\rceil_+,\qquad \pi_u=P_u+x_u,\qquad
 m=|\{u\in G\setminus Z_X:x_u>0\}|.
\]
If $x_u>0$ then $h\le\pi_u<h+1$. For every observer, the support inequalities~\eqref{selection:support} and the upper price comparison give
\begin{equation}\label{transfer:price}
 b_u\rho_i\le P_u+S'_i,\qquad b_u\rho_u=P_u+S'_u.
\end{equation}
For $u\in L_0$ the discount in $P_u$ cancels the increase of $S'_u$. For upper positions the old comparison still holds because no surplus decreased.

\begin{lemma}\label{transfer:layer}
Assume $v=h-Q\ge1$. Fix $T\subseteq\{u\in L_0:\rho_u>v\}$ of size $p$, requiring $h\le U$ if $p>0$. For any $0\le \tau\le m-p$ one can use $g+p$ extra copies of $B$ in $G$ and release $pd_L+\tau$ copies of $A$ from the heights $x_u$. The $k_G$ copies of $C$ stay in place. All internal comparisons satisfy the coverage conditions of Lemma~\ref{partial:restore}. Moreover,
\begin{enumerate}
\item each $i\in G$ receives at least $h+S'_i+\rho_i-1$, and at least $h+S'_i+\rho_i$ if $\tau=0$,
\item for $i\in F$ a level at least $h+S_i$ covers every target in $G$ if it also reaches $d_L+q\rho_i$ whenever $p+\tau<m$.
\end{enumerate}
\end{lemma}
\begin{proof}
We first take one copy of A from each selected position, postponing the promotions until the end. Choose the $p+\tau$ largest prices $\pi_u$ among positions of positive height, breaking ties to include $T$ in the chosen set $D$. This is possible when $T$ is nonempty because $h\le U$ leaves positive height only on $L_0$, with all prices there equal. Write $e_u=\mathbf1_{\{u\in D\}}$. Give every member of $G$ one more $B$. The intermediate bundles are
\[
  (x_u-e_u)A+(b_u+1)B\quad (u\in G\setminus Z_X),\qquad C+B\quad (u\in G\cap Z_X).
\]
Write $V_i$ here for the value received by $i\in G$. For ordinary owners use~\eqref{transfer:price}, and for owners of C use the fact that their old bundles have price equal to the threshold. In either case
\[
 V_i\ge h+S'_i+\rho_i-e_i
 \ge h-Q+q\rho_i+\rho_i-1\ge(q+1)\rho_i .
\]
Thus the pure $B$ targets of height zero are safe. For $C+B$ the remainders have values $\kappa_i,\rho_i$, both covered by $V_i$. Consider an ordinary target of positive original height. Its value before deletion is at most $\pi_u+S'_i+\rho_i-e_u$. If $e_u=1$ or $e_i=0$, this is less than $V_i+1$ because the price interval has width one and excludes its upper endpoint. The only remaining comparison has $e_i=1,e_u=0$. Here our choice of the most expensive positions gives $\pi_u\le\pi_i$, and $V_i=\pi_i+S'_i+\rho_i-1$. Again the target costs at most $V_i+1$. Every deletion saves at least one unit.

For $i\in F$, deleting $B$ gives the largest ordinary remainder because this is the cheaper of the two ordinary goods. When $e_u=1$, its value is at most $\pi_u-1+S_i<h+S_i$. At original height zero we use
\[
 (q+1)\rho_i\le Q+S_i+2\rho_i-1\le h+S_i .
\]
For any positive height left unchanged, $x_u+b_u\rho_i\le d_L+q\rho_i$, since $U-Q\ge1$ gives $x_u\le d_L-1$ on an upper position. The two remainders of $C+B$ cost at most $h+S_i$. Every target contains $B$, so these comparisons include the additional coverage condition.

Finally replace the bundle of each $u\in T$ by $(q+2)B$. Its owner gains because $\rho_u>v>d_L-1$. In fact $(q+2)\rho_u\ge h+S'_u+\rho_u$ by~\eqref{transfer:price}. All observers can already pay $(q+1)B$ by the bounds above. These replacements release $p(d_L-1)$ further copies of $A$ and use $p$ copies of $B$. This proves the count. When there are no further reductions, every position that gave up an A in the first step has now been promoted, so the stronger bound holds throughout the group.
\end{proof}

\subsection{Reassigning the low places after a stop}

In alternative~(i) of Theorem~\ref{selection:frontier}, we lower $L$ ordinary positions in $F$ by one unit each. Promoting a lower position in $G$ frees copies of $A$ that we can use to restore some of these positions. Since the bundles may have changed hands, we must specify who receives the restored bundles. Recall that
\[
 u=M-1,\quad w=r_0-jg,\quad n=\widehat A+jf-A=b+1+L,\quad
 T_0=\{i\in L_0:\rho_i>v\},\quad p_0=|T_0|.
\]
Both constructions use the deletion estimates \eqref{second:ordinary}
and \eqref{second:caps} from Appendix~\ref{app:second}.
In particular, an $F$ observer starting at $u+S_i$ covers every
original ordinary $G$ target after restoration. Indeed, a $G$ target
already containing B acquires no new type of item. The observer
gains more than the target at each layer and can therefore use the
difference $j(1-\rho_i)$ in the comparison before restoration.

\begin{lemma}\label{transfer:repair}
Consider a stopping placement as in Lemma~\ref{second:capacity}.
Suppose $0\le a_1=p_0d_L-h_F\le L$. We can remove any $a_1$
of the $L$ low bundles other than the marked bundle, replacing
them and the current $F$ singletons by $a_1$ copies of the bundle
$MA$ and $h_F$ copies of $C+A$. The retained low bundles and the
marked bundle stay with their current owners. Each other $F$ agent
then attains at least $M+S_i$. We can carry out this reassignment while preserving all deletion comparisons by promoting every member of $T_0$ and giving one $B$ to each holder of $C$ in $G$. Only copies of B may remain unassigned outside the reserve.
\end{lemma}
\begin{proof}
An agent's surplus depends on her original role, even if her bundle
has changed. We must therefore choose the recipients of the pure
bundles with care. Let $V$ be the set of current owners of the $a_1$
selected low bundles, $C_*$ the current $F$ singleton owners and
$C_0=F\cap Z_X$ the original ones. Choose the recipients $D_*$
of $MA$ so that
\[
 V\setminus C_0\subseteq D_*\subseteq(V\cup C_*)\setminus C_0,
 \qquad |D_*|=a_1 .
\]
Indeed $V$ and $C_*$ are disjoint and $|C_*|=|C_0|=h_F$.
Hence excluding the original singleton owners from the union leaves
at least as many eligible recipients as there are selected low bundles.
Every member of $D_*$ originally held an ordinary position and has $S_i=0$.
Give $C+A$ to the remaining $h_F$ members of $V\cup C_*$. Each
such agent in $V$ was originally a C owner by the first inclusion,
so $\kappa_i=h+S_i$. For each such agent in $C_*$ the singleton
already gave $\kappa_i\ge u+S_i$ at the stop. Thus all these agents reach
$M+S_i$, as do the previously frozen owners of $MA$.

Every $F$ observer still reaches $\max(u+S_i,K_i)$ since
$M+S_i\ge K_i$. This covers all remainders of $MA$ and $C+A$.
The agents who keep their active bundles still cover each other's
targets. The newly frozen observers cover the retained bundles
by the bounds following \eqref{second:caps}. In $G$ each promoted lower position
now receives $(q+1)B$, worth more than $q\rho_i+v=h+S'_i$
to its owner. The $G$ holders of C gain a B. Thus all $G$ floors
$h+S'_i$ persist and cover the new $F$ remainders. The new $G$
remainders are $qB$, C or B, covered by these floors on $G$ and
by $\max(u+S_i,K_i)$ on $F$, using $u\ge q$. Unchanged ordinary
targets use the original estimates.

Each selected low bundle needs one more A to reach the full
height, and each singleton needs one A as a companion. The extra
A cost on $F$ is therefore $a_1+h_F=p_0d_L$, exactly the saving on $G$.
The new B count on $F$ satisfies $B'_F\le B_F-a_1$ since each
removed low bundle contained at least one B. As $B_F+k<w$,
\[
 w-B'_F\ge k+1+a_1=k_G+1+p_0d_L\ge k_G+p_0.
\]
This suffices for both the companions and the promotions in $G$.
No C is lost. The remaining $w-B'_F-k_G-p_0$ copies of B are handled in
Lemma~\ref{second:unfunded}.
\end{proof}

\subsection{Direct placement after all promotions}

We are in the second crossing of Theorem~\ref{selection:frontier},
where \(v\ge1\). After all promotions, a single bidder may be able to
supply the remaining saving. The required utility depends on where the remaining
copies of B go. If the bidder takes them all, the other positions
receive no further increments and a lower utility can suffice.

\begin{proposition}\label{transfer:direct}
In the same second crossing, assume $h\le U$ and put
$n'=b+1+L-p_0d_L$. A complete EFX allocation exists in either case below.
\begin{enumerate}[label=\textup{(\roman*)}]
\item For some integer $y$,
\[
 \begin{gathered}
  0<n'\le y,\qquad y+p_0\le w\le y+k+e+2p_0,\\
  H(y-1)<n'-\delta\le H(y).
 \end{gathered}
\]
\item $p_0d_L=L$, $y=w-p_0>0$ and $b\le H(y)<b+1-\delta$.
\end{enumerate}
\end{proposition}
\begin{proof}
Choose a maximizer $d'\in F$ at $y$. If this agent owned C in $X$, move
that C to $J$. Give $d'$ the bundle $(M-n')A+yB$ and the remaining
ordinary $F$ places $MA$. The height is positive since $y\le q<M$
and $n'\le y$ in (i), while $n'=b+1<w\le q$ in (ii). Give
$(q+1)B$ to all of $U_0\cup T_0$, and $d_L A+qB$ to the surviving
lower positions. Start the C owners with C alone. The saving is
$n'+p_0d_L=n$, so exactly $A-jf$ copies of A are used.

In (i) the bidder reaches $h+S_{d'}$. All other agents attain
$h+S'_i$ in both cases, by their roles, $h\le U$ and the promotion
test. The bidder's largest remainder in an $F$ row is bounded by
$M-n'+H(y-1)+S_i$. In a $G$ row the bound is
\[
 M-n'-1+y\rho_i\le M-n'+H(y-1)+S'_i
\]
by control through $w$. In (i) both bounds are below $h+S'_i$.

In (i) there are $w-y-p_0$ more copies of B to place. Distribute
them one per position, first among the C owners and then among
$U_0\cup T_0$. The upper bound on the stock ensures that the
capacity $k+e+p_0$ suffices. Each $C+B$ is covered
since $h+S'_i\ge\max(\kappa_i,\rho_i)$. The only larger remainder
is $(q+1)B$ when an upper position receives a further B. Our order
ensures that every $C$ owner has then received a $B$. In $G$, these owners attain $(q+1)\rho_i$ or more since
$\kappa_i\ge q\rho_i$. The surviving lower owners do so by
$\rho_i\le v\le d_L$, and the upper owners already have $q+1$
copies. For $i\in F$, \eqref{selection:support} gives
\[
 h+S_i\ge1+(q-1)\rho_i+v\ge(q+1)\rho_i .
\]

In (ii) the bidder gets at least $M-(b+1)+b+S_{d'}=u+S_{d'}$.
There are no more copies of $B$ to place. For a surviving lower target, \eqref{second:ordinary} gives
\[
 d_L+(q-1)\rho_{d'}\le u+S_{d'}+j(1-\rho_{d'}).
\]
Restoring the layers adds $j\rho_{d'}$ to this remainder and $j$ to the bidder's utility. A promoted or upper position leaves $qB$, worth at most $q\le u$ before restoration, while a pure $A$ position leaves at most $M-1=u$. For a lone C the full value
less $R_i$ is at most $u+S_i$ on $F$. Every other observer covers
the bidder's remainders by the same estimates as in (i), since
$H(y-1)\le H(y)<b+1-\delta=n'-\delta$. The bidder's comparison
with its own bundle is automatic.

All stocks are exact after returning the $j$ layers. For $G$ targets
already containing B, use the comparison with the reserved increment
as above. Elsewhere a deletion of A or B bounds the full value less
$R_i$, and the singleton test was checked above. Restoration therefore
preserves all comparisons.
\end{proof}

\nextappendix
\section{Two quotas and an integer crossing}\label{app:premium}

\subsection{Two decisions at a common pair of prices}

We wish to give a prescribed number of agents an extra $B$ and a prescribed number of agents a $C$. An agent may receive both. We call the right to an extra $B$ a \emph{mark}. A \emph{title} denotes the choice of $C$ in the first construction and the choice of an ordinary position in the reversed construction.

\begin{definition}\label{premium:priced}
All mark and title quotas are nonnegative integers. On a finite set \(N_*\) of size \(a_*\), let \(x_i>0\) and \(d_i\in\mathbb R\) be the scores of a mark and a title. Write
\[
 g_i=x_i-\max(0,d_i),\qquad B_i(y)=\max\{x_i,g_i+y\}.
\]
A priced choice consists of sets \(W,C_*\subseteq N_*\) of marked agents and title holders and prices \(p,y\), with \(y\ge0\), satisfying
\[
\begin{aligned}
 i\in W &\ \Longrightarrow\ B_i(y)\ge p,&
 i\notin W &\ \Longrightarrow\ B_i(y)\le p,\\
 i\in C_* &\ \Longrightarrow\ d_i\ge y\,\mathbf1_{i\in W},&
 i\notin C_* &\ \Longrightarrow\ d_i\le y\,\mathbf1_{i\in W}.
\end{aligned}
\]
\end{definition}

The charge for a mark is \(p\) with a title and \(p-y\) without one. The best net scores without and with a mark are \(\max(0,d_i)\) and \(x_i-p+\max(y,d_i)\). Their difference, marked minus unmarked, is \(B_i(y)-p\). The first comparison therefore chooses between the two best scores, and the second implements the corresponding title decision. The resulting choice maximizes the net score over all four possibilities, including at ties.

\begin{lemma}\label{premium:entry}
Let \(u,c\) be integers with \(0\le u<a_*\) and \(0\le c\le a_*\). Suppose at least \(c\) agents have \(d_i\ge0\). Suppose a set of \(u\) largest gains \(g_i\) leaves at most \(c\) agents with \(d_i>0\) outside it. Then there is a priced choice of \(u\) marks and \(c\) titles.
\end{lemma}
\begin{proof}
We vary the discount for taking a mark without a title, keeping the mark count fixed. At each \(y\) take agents with the \(u\) largest bids, breaking ties arbitrarily. For this set \(W\) the title count ranges from the number who strictly prefer a title to the number who weakly prefer one. Each indifferent agent decides independently, so every intermediate integer is attainable.

At \(y=0\) at least \(c\) titles are possible. Choose a positive endpoint \(y\) larger than every \(d_i\). There all bids equal \(g_i+y\), and only unmarked agents can take titles. With the marked set from the hypothesis, at most \(c\) unmarked agents strictly prefer a title. Let all indifferent agents decline.

On this interval consider the discounts admitting at least \(c\) titles and those admitting at most \(c\). Both sets are closed. For each fixed assignment the title comparisons and the ordering of marked against unmarked bids are weak inequalities between continuous functions. There are only finitely many assignments. The two nonempty closed sets cover the interval, so they meet.

At a common discount the two assignments may use different sets \(W\). These top-\(u\) sets differ only within the tie at the cutoff. If the first set already allows exactly \(c\) titles, use it. Otherwise exchange tied bids one pair at a time, starting with the set allowing fewer than \(c\) titles. The number of forced titles can increase by at most one per exchange, since only the agent losing a mark can develop a strict preference for a title. Just before the first exchange allowing at least \(c\) titles, at most \(c-1\) were possible. Immediately afterwards at most \(c\) are forced. Take exactly \(c\), and set \(p\) to the largest unmarked bid.
\end{proof}

\paragraph{Reversing the scores.}
A negative charge for a mark without a title gives the gain condition for the opposite title convention. Write \(d'_i=x_i-d_i\) and \(m_*=a_*-c\). If \(p<y\), every unmarked agent satisfies \(g_i<0\), hence \(d_i>x_i\) and holds a title. All \(m_*\) agents without titles are marked. The \(u-m_*\) marked title holders have \(d_i\ge y\) and \(x_i=B_i(y)\ge p\). Their reversed gains \(\min(x_i,d_i)\) are at least \(p\), while outside \(W\) these gains are at most \(p\). We may therefore take \(u-m_*\) largest reversed gains inside \(W\). All positive \(d'_i\) lie in \(W\), leaving at most \(m_*\) of them outside the chosen subset. This proves the gain condition of Lemma~\ref{premium:entry} for the reversed scores.

\begin{lemma}\label{premium:neighbors}
Let \(u\) be a nonnegative integer. Suppose \(x_i\ge1\) for every \(i\in N_*\), \(d_i\ge0\) on \(S_*\subseteq N_*\), and \(d_i\le x_i\) off \(S_*\). Put \(c=|S_*|\). If \(u+c<a_*\), one of the following priced choices exists, with \(p\ge1\) and \(p\ge y\ge0\) in either case. The alternatives are
\[
 (d,u,c)\qquad\text{or}\qquad (x-d,u+c,a_*-c),
\]
where the entries are title scores, mark count and title count. In the first alternative \(p-y\ge1\).
\end{lemma}
\begin{proof}
Try Lemma~\ref{premium:entry} for the first choice. An agent with neither mark nor title then has \(d_i\le0\) and gives \(p\ge x_i+y\). If the gain condition fails, the second choice meets it by counting the agents outside any \(u+c\) marks. The complement of \(S_*\) supplies enough eligible agents. An unmarked bid gives \(p\ge1\). If \(p<y\), reversing the scores again would give precisely the gain condition that failed for the first choice.
\end{proof}

\subsection{Keeping enough ordinary positions}

In Appendix~\ref{app:excess}, an ordinary position that receives an extra $B$ needs no $A$. We therefore count the distinct ordinary positions receiving at least one extra $B$. In the reversed construction, an ordinary title itself supplies one such copy.

\begin{lemma}\label{premium:flags}
Let \(S_*,U_0\) be disjoint subsets of \(N_*\), with \(c=|S_*|\), \(e=|U_0|\), \(m_*=a_*-c\). Assume \(T>0\) and
\[
\begin{array}{c|cc}
 S_* & d_i>0 & x_i-d_i\le T\\
 U_0 & x_i>T & d_i\le x_i-T\\
 N_*\setminus(S_*\cup U_0) & d_i\le0 & x_i\le T .
\end{array}
\]
For \(0\le z<a_*\), put \(E=e+z\). There is a priced choice with \(p\ge y\ge0\) of one of the two forms
\[
\begin{aligned}
 &d,\quad |W|=E,\quad |C_*|=c,\quad |W\setminus C_*|\ge e,\quad p-y\le T,\\
 &x-d,\quad |W|+m_*=E,\quad |O_*|=m_* .
\end{aligned}
\]
Here \(O_*\) is the set of title holders in the reversed choice.
\end{lemma}
\begin{proof}
If \(E<a_*\), the gains on \(U_0\) are at least \(T\) and those elsewhere at most \(T\). Extend \(U_0\) to a set of \(E\) largest gains. Positive title scores outside that set occur only on \(S_*\). Lemma~\ref{premium:entry} applies. A price \(p<y\) gives the reversed gain condition for \(E-m_*\) marks. If \(E\ge a_*\), we start directly with the reversed scores. The gain condition then holds because at most as many agents remain unmarked as there are titles. In either situation requiring reversal, \(0\le E-m_*<a_*\), and \(x_i-d_i\ge0\) off \(S_*\).

Consider first the reversed choice. We show that a negative charge can be raised to zero without changing the assignment. If \(p<y\), each unmarked agent has \(x_i-d_i>x_i\), so \(S_*\subseteq W\). As \(|W|<c+e\), some member of \(U_0\) is unmarked and \(p>T\). On \(S_*\) the reversed scores are at most \(T<p<y\), forcing \(O_*=N_*\setminus S_*\). Lower \(y\) to \(p\). Title decisions still hold. Unmarked bids can only decrease. Marked title holders had \(x_i\ge p\), and the marked agents in \(S_*\) have nonnegative reversed gain. Thus all marked bids remain at least \(p\).

Now consider the first choice with \(p\ge y\). If \(p-y\le T\), an agent with neither mark nor title has \(d_i\le0\) and \(x_i\le p-y\le T\). The table excludes both of the first two groups, so there are at most \(m_*-e\) such agents. This gives the required number of marked ordinary positions.

If \(p-y>T\), we adjust the prices and redistribute the marks. First observe that every member of \(S_*\) must hold a title. Otherwise the agent would be marked with \(d_i\le y\) and bid at most \(T+y<p\). Thus \(C_*=S_*\), and marks outside \(S_*\) occur only on \(U_0\). At least \(z\) members of \(S_*\) are marked, each with \(x_i\ge p\). Retain the \(z\) largest \(x_i\) in \(S_*\) and mark all of \(U_0\). Choose a cutoff \(p'\ge p\) separating the retained and remaining scores in \(S_*\), taking it above all scores if \(z=0\). Put \(y'=p'-T\ge y\). Retained agents have \(d_i\ge x_i-T\ge y'\), while the others in \(S_*\) bid at most \(p'\). On \(U_0\) we have \(d_i\le y\) by the original title decision and \(g_i\ge T\). The remaining agents have \(d_i\le0\) and \(x_i\le T\). These comparisons verify the new prices.
\end{proof}

For use with the event, take
\[
\begin{gathered}
 N_*=\{i\in G:R_i>v\},\quad S_*=N_*\cap Z_X,\quad
 T=t+\alpha-v,\\
 x_i=R_i-v,\qquad d_i=K_i-qR_i-v .
\end{gathered}
\]
When \(T>0\), the support inequalities at prices \(Q,U,h\) give the table. Indeed \(d_i\) compares the title to the lower position and \(x_i-T=R_i-t-\alpha\) compares the upper to the lower. We use the separation of \(d_i\) from zero and \(R_i\) from \(t+\alpha\) supplied by Lemma~\ref{selection:regular}. In particular \(U_0\subseteq N_*\). Lemma~\ref{excess:bonus} converts the two choices into bundles.

\subsection{An exact saving from the two groups}

We next seek an exact saving in copies of A. Giving more copies of B to one group leaves fewer for the other, so the total saving need not be monotone. We arrange the changes so that the total can drop by at most one at each step.

Work at the event after setting aside \(j\) full layers. Thus \(r=r_0-jg\) and \(A-jf=\widehat A-n\). Assume \(U\ge h,\ v\ge1\). Write
\[
 T_0=\{i\in L_0:\rho_i>v\},\qquad p_0=|T_0|,\qquad
 \Lambda_i=h+S'_i .
\]
Here \(p_0\) counts lower positions that can lose their entire height in exchange for one \(B\). The support bounds used below are
\[
\begin{aligned}
 \Lambda_i&\ge\max(K_i,\rho_i),\\
 \Lambda_i&\ge q\rho_i+v &&(i\in G),\\
 \Lambda_i&\ge 1+(q-1)\rho_i+v &&(i\in F).
\end{aligned}
\]
On \(L_0\) the second bound is an equality. On \(U_0\) we have \(\Lambda_i=(q+1)\rho_i+h-U\), and on \(Z_X\) we have \(\Lambda_i=\kappa_i\). For \(i\in G\) the control from Appendix~\ref{app:selection} gives
\begin{equation}\label{premium:bounds}
 z\rho_i-S'_i\le
 \begin{cases}
 H(z)&0\le z\le r-2,\\
 1+H(z-1)&z=r-1,\ z>0 .
 \end{cases}
\end{equation}
At \(z=0\) the first bound always holds. Recall \(H(0)=0\) because of \(J\). Convexity on the nonnegative axis gives \(H(x)+H(y)\le H(x+y)\) by comparing both arguments with the chord from \(0\) to \(x+y\). Slopes in \((0,1)\) give \(D(0)=0\), \(D(z)\le z\), and successive differences of \(D\) in \(\{0,1\}\).

\begin{proposition}\label{premium:integer}
Under these hypotheses let \(p_0>0,\ r>g\), and \(m_0+D(r-g)\le n+h_F\). A complete EFX allocation exists if
\begin{equation}\label{premium:test}
 n+h_F\le p_0 d_L+D(r-p_0).
\end{equation}
\end{proposition}
\begin{proof}
We seek an exact saving of \(n+h_F\) units of \(A\). The extra \(h_F\) will place one \(A\) beside each \(C\) in \(F\), so that the remaining \(B\)'s can be distributed among the ordinary positions of \(F\).

\paragraph{A sequence on \(G\).}
Start with the old \(B,C\) assignments and \(d_L\) copies of \(A\) on each lower position. Give one extra \(B\) to each member of \(T_0\), removing all their \(A\)'s. Write \(W\) for those given an extra \(B\). Add the agents of \(N_*\cap Z_X\) to \(W\) individually, then those of \(N_*\cap U_0\). The premium is initially \(\beta=v\). Now decrease it to \(1\), marking each agent as \(\beta\) passes \(\rho_i\). At equality one may choose any subset of the tied agents. At this stage all \(\rho_i>\beta\) in \(G\) are marked.

While the initial marks are being assigned, marked lower positions stay at height zero. Once all agents with \(\rho_i>v\) are marked, keep each marked lower position at height \(b_\beta=\lceil v-\beta\rceil\) as the premium falls. When \(v-\beta\) is integral we may raise any subset \(V\subseteq W\cap L_0\) by one. This lets us raise heights individually before continuing across an integer. At simultaneous events first add the desired tied marks at the lower height, then raise the heights one by one. All other positions keep their original heights. Thus the saving on \(G\) and the total to track are
\begin{equation}\label{premium:tally}
 s_G=|W\cap L_0|(d_L-b_\beta)-|V|,\qquad
 s_G+D(r-|W|).
\end{equation}
Raising a height lowers the total by one. Adding a mark cannot lower it by more than one, since \(D\) changes by at most one. At the start, just after marking the eligible lower positions, the total is the right side of \eqref{premium:test}. At \(\beta=1\) take all marks and the lower height \(d_L-1\), obtaining \(m_0+D(r-g)\). Hence the integer total hits \(n+h_F\) exactly, even if some steps increase it.

Write \(z=r-|W|,\ d_*=D(z)\) at such a hit. Control is weaker at the largest possible residual stock. If \(|W|=1\) and \(D(z-1)=D(z)\), mark the old \(G\) holder \(I\) of \(C\): replace \((W,z)\) by \((W\cup\{I\},z-1)\). The new residual lies in \([0,r-2]\), so the first bound of~\eqref{premium:bounds} applies even if it is zero. The unique previous mark was on a lower position. The new bundle \(C+B\) uses exactly the released \(B\) and no \(A\), so both \(s_G\) and \(D(z)\) remain unchanged. Even if \(\rho_I<\beta\), the owner gains \(\rho_I\), and deleting either item leaves a singleton covered by \(\Lambda_i\ge\max(K_i,\rho_i)\) for every observer \(i\). After this possible adjustment we have
\begin{equation}\label{premium:cap}
 z\rho_i-S'_i\le d_*+1-\delta \qquad (i\in G).
\end{equation}
Indeed if \(z\le r-2\) use \eqref{premium:bounds} and \(H(z)<d_*+1-\delta\). Otherwise \(D(z-1)<D(z)\) implies \(H(z-1)<d_*-\delta\), which suffices for the second line of \eqref{premium:bounds}.

\paragraph{Checks on \(G\).}
Every agent \(i\in G\) receives value at least \(\Lambda_i\). A marked lower position has height \(a_i\) satisfying
\[
 v-\beta\le a_i\le v-\beta+1,\qquad \rho_i\ge\beta .
\]
Thus marked agents receive at least \(\Lambda_i+\rho_i-\beta\), a bound that also holds for any unmarked agent with \(\rho_i\le\beta\). This bound will cover the extra copy left by a marked bundle after deletion. We check all deletions, using \(\Lambda_i\) alone for observers in \(F\).

A \(C\) with at most one \(B\) leaves at most \(\max(K_i,\rho_i)\). An unmarked lower bundle leaves at most \(d_L-1+q\rho_i\) in \(G\) and \(d_L+(q-1)\rho_i\) in \(F\), bounded by support. A bare \((q+1)B\) leaves \(q\rho_i\). A marked lower bundle of positive height \(a_x\) leaves at most
\[
 a_x-1+(q+1)\rho_i\le\Lambda_i+\rho_i-\beta
 \quad(i\in G),\qquad
 a_x+q\rho_i\le\Lambda_i\quad(i\in F).
\]
For the latter use \(a_x\le v\) and \(\rho_i<1\). At a positive marked height all unmarked agents have \(\rho_i\le\beta\).

A marked upper bundle leaves \((q+1)\rho_i\), covered in \(F\) by \(v\ge1\). In \(G\) this is at most \(\Lambda_i+\rho_i-\beta\). When any upper is marked, every unmarked lower or \(C\) holder has \(\rho_i\le\beta\) by the order of addition. An unmarked upper already owns \((q+1)B\). This proves the required comparisons.

\paragraph{Deploying \(z\) copies of \(B\) on \(F\).}
We choose the bid quantity to realize the saving and control the value of any copies left over. The construction covers \(z=0\) when \eqref{premium:cap} holds. We have \(d_*\le z\le r_0\le q\le M\). Choose \(y=z\) if \(z=0\) or \(H(z-1)\le d_*\). Otherwise take the least \(y\) with \(H(y)\ge d_*\). In every case
\[
 H(y)\ge d_*-\delta,\qquad
 y>0\ \Longrightarrow\ H(y-1)\le d_*,\qquad
 y<z\ \Longrightarrow\ H(y)\ge d_* .
\]
Choose an agent attaining \(H(y)\). If this agent formerly held \(C\), transfer that \(C\) to \(J\), who has \(\kappa_J=h\) and \(S_J=0\). Give each of the \(h_F\) current holders \(C+A\), the chosen agent \((M-d_*)A+yB\), and every other ordinary agent \(MA\). All reach their floors \(\Lambda_i\), since the other ordinary agents have \(S_i=0\) and the chosen agent attains \(H(y)\). Deletions from \(C+A\) and pure \(A\) bundles are covered by the floors. For any other ordinary agent the chosen bundle after deleting its cheapest item is worth at most \(M\), by \(H(y-1)\le d_*\) when \(y>0\).

Append the remaining \(z-y\) copies of \(B\) within the ordinary group of \(F\). Before each addition rotate along strict envy cycles within this group until none remain. Each rotation strictly improves the participants, so finiteness ensures termination. Give the next \(B\) to a source with no incoming envy. Deleting the new \(B\) restores a bundle envied by none in this group, and any other deletion leaves at most as much, since \(\rho_i<1\). The participants' own values never decrease, so all comparisons with unchanged targets persist.

It remains to protect observers outside this group. Each ordinary bundle in this group keeps its initial height as it changes hands. Even if all further copies go to that one bundle, it is bounded componentwise by one of
\[
 (M-d_*)A+zB,\qquad MA+(z-y)B.
\]
For \(i\in G\) the first is worth at most \(\Lambda_i+1\) by \eqref{premium:cap}. For the second, use \(M<h+1\) if \(y=z\), and \(y\rho_i\ge y\ge H(y)\ge d_*\) otherwise. Deleting any item removes at least one unit of value. In \(F\), current \(C\) holders have value \(\Lambda_i+1\). They cover even the full first bundle by \(H(z)<d_*+1-\delta\), and the second by \(M<h+1\) if \(y=z\). When \(y<z\), the second is covered by
\[
 H(z-y)\le H(z)-H(y)<1-\delta .
\]
These checks also cover the initial placement.

The reduced allocation uses \(\widehat A-s_G-d_*+h_F=A-jf\) copies of \(A\), all \(k\) copies of \(C\), and the old \(B\) stock on \(G\) plus \(|W|+z=r\). Restore the \(j\) layers. In each layer every observer gains a most valued item among \(A,B\), so old deletion comparisons persist. Deleting the new item leaves the old full bundle, covered by the old deletion of an \(A\) or \(B\) and the observer's increment when such an item exists. A lone \(C\) is already covered by the floor.
\end{proof}

\nextappendix
\section{Promotion after the integer test fails}\label{app:promotion}

If the promotions and the bid in~\eqref{premium:test} save too few copies of $A$, we give each agent in $G$ an additional $B$. This allows further transfers from the unpromoted positions.

We use the discount, support and control of
Appendix~\ref{app:selection}, $v\ge1$, and the rounded bound
\[
 \ell\le q(1-\rho_i)+S_i\qquad(i\in F)
\]
from Lemma~\ref{prices:round}. Throughout this appendix $h\le U$.
Thus the positive ordinary heights in $G$ are exactly those of $L_0$.
Write
\[
 m=m_0,\qquad m+e+k_G=g,\qquad h_F+k_G=k,\qquad
 T_0=\{i\in L_0:\rho_i>v\},\qquad p_0=|T_0|>0 .
\]
Promoting $i\in T_0$ replaces $d_L A+qB$ by $(q+1)B$ before any
common B increments. The owner receives more than $q\rho_i+v=h+S'_i$.
Each promotion saves $d_L$ copies of $A$, but it also leaves one fewer $B$ for the bidder. Thus the net saving may be smaller than $d_L$.

\subsection{A full layer after promotion}

\begin{lemma}\label{promotion:adjusted}
Let $r=r_0-jg$ and $n=\widehat A+jf-A$. Choose $T\subseteq T_0$
of size $u>0$ and suppose
\begin{equation}\label{promotion:balance}
 r=g+u+x,\qquad P'=n+h_F-u d_L-D(x)\ge0,\qquad x\ge0,
\end{equation}
with control through $x+1$. A complete EFX allocation exists in each
of the following circumstances.
\begin{enumerate}[label=\textup{(\roman*)}]
\item $P'\le m-u$.
\item $x=0$ and $P'\le m-u+h_F$.
\item $T=T_0$, $u d_L<h_F$ and $P'\le h_F$.
\end{enumerate}
\end{lemma}
\begin{proof}
Apply the construction for a promoted set in Appendix~\ref{app:transfer}.
The common layer uses $g$ copies of B. Of the $m$ positive heights,
promotion removes $u$, leaving up to $m-u$ heights that can each
be reduced by one. The total saving needed, including one A beside each C in
$F$, is $n+h_F$. Thus (i) is the funded construction in
Lemma~\ref{partial:funded} with $p=u$ and $w=x$, by~\eqref{promotion:balance}.
The construction may lower the bid by one and make one more
transfer. This correction is allowed since
$x\rho_i-S'_i\le x-\alpha$ on $G$ by \eqref{selection:support}.

Suppose $P'>m-u$. In Propositions~\ref{excess:short} and~\ref{excess:long} we take $\tau=u$, $m'=m-u$ and $w=x$. Put $d'=D(x)$ and take the first quantity $y$
reaching $d'-\delta$, using $y=0$ if $d'=0$. Put $R=x-y$.
The short construction of Proposition~\ref{excess:short} works whenever
\[
 P'\le m-u+h_F,\qquad R\le\min(P',h_F).
\]
In (ii), $x=0$ gives $d'=y=R=0$, so both inequalities hold even if only some positions were promoted. This also settles (iii) for $R\le P'$.

It remains to check the estimates required by Proposition~\ref{excess:long}
when $T=T_0$ and $R>P'>m-u$. The circulation can add several whole
layers of B to the ordinary positions. A final partial layer may reach
the bare upper positions as well. We check these two requirements
separately. Every surviving lower position satisfies
$\rho_i\le v\le d_L$. With the common B layer, its owner therefore
values its bundle at least as much as $(q+2)B$. This also holds for
every bare ordinary upper position, which now has exactly $(q+2)B$.
We have $g\ge2$ since the holder $I$ and a promoted position are
distinct. Also $R\ge2$.

The first estimate bounds the rounding cost when some lower position
survives. In this case $m\ge2$ and
\begin{equation}\label{promotion:charge}
 2\ell+2\le d'+P' .
\end{equation}
Indeed, for $\alpha=0$ we have $\ell=0$ and $P'\ge2$. Otherwise
$A<A_0$ and $\widehat A-A_0=m\ell$, so $n\ge m\ell+1$.
Together with $h_F-u d_L\ge1$ this proves \eqref{promotion:charge}.

To bound the number of further layers, compare a maximizing row at
$y$ with its bid at $x$. Since its surplus is nonnegative,
\[
 (y+2)H(y)\le xH(y)\le yH(x),\qquad
 d'-\delta\le H(y),\qquad H(x)<d'+1-\delta .
\]
For $y>0$ this gives $2(d'-1)<y$, also true at $y=0$ since then
$d'=0$. The two integer bounds $y\ge2d'-1$ and $y\ge d'$ imply
$2y\ge3d'-1$. For any $a'\ge0$ additional complete layers with
$a'g\le R$, use $2a'\le R$ and $P'+1\le R$ to get
\[
 2x=2y+2R\ge3d'+P'+2a'.
\]
If a lower position survives, \eqref{promotion:charge} gives $2x\ge 2d'+2\ell+2+2a'$, so $x\ge d'+\ell+a'+1$. Using $H(x)<d'+1-\delta$ we obtain, for $i\in F$,
\begin{align}
 d_L+(q+a')\rho_i
 &\le M-q+\ell+(q-x)+a'+H(x)+S_i \notag\\
 &\le h+S_i . \label{promotion:guard}
\end{align}
This includes the initial comparison $a'=0$. It covers every deletion
from $d_L A+(q+1+a')B$, since deleting B leaves the most valuable
remainder for $F$.

For a bare upper we also need the last partial layer. If $a'\ge1$
and $(a'-1)g<R$, then $a'+1\le R$ by $g\ge2$ and $R\ge2$.
This includes the complete layers with $a'g\le R$.
The largest remainder of $(q+2+a')B$ has value
\[
 (q+1+a')\rho_i
 \le q-x+1+a'+H(x)+S_i
 \le q+1-\delta+S_i\le h+S_i ,
\]
using $d'\le y$, $a'+1\le x-y$ and $M\ge q+1$.
The two estimates protect the ordinary targets throughout the long
construction. We need not assign any of the $R$ remaining copies to
the C holders in advance.
\end{proof}

\begin{proposition}\label{promotion:between}
In the transfer of Theorem~\ref{selection:frontier}\textup{(iii)},
suppose the integer test \eqref{premium:test} fails, so
\[
 p_0d_L+D(r-p_0)<n+h_F .
\]
Then there is a complete EFX allocation.
\end{proposition}
\begin{proof}
Here $w=r-g>0$ and $P=n+h_F-D(w)\le h_F$.
Since $p_0\le g$, monotonicity gives $p_0d_L<P$.
Thus even promoting every eligible position cannot save too much.
Take $u=\min(p_0,w)$ promotions and put $x=w-u$. The new balance is
\[
 P'=P-u d_L+D(w)-D(x),\qquad 0<P'\le P .
\]
The upper bound uses $D(w)-D(x)\le u$ and $d_L\ge1$.
Control through $w+1$ suffices. Either $x=0$ or every eligible
position was promoted. Use Lemma~\ref{promotion:adjusted}(ii) or (iii).
\end{proof}

\subsection{A common capacity test at the second crossing}

At the second crossing the accounting starts one step earlier.
Here $w=r=r_0-jg$ is the stock \emph{before} a common B layer.
In the notation of Theorem~\ref{selection:frontier}(i), put
\[
 n=b+1+L,\qquad c_0=p_0d_L,\qquad n'=n-c_0.
\]
The signed integer $n'$ is the amount still to be saved after all
promotions. A negative value means that we must place spare copies
of A. Assume for the rest of this appendix
\begin{equation}\label{promotion:failed}
 \begin{gathered}
  d_L\ge2,\qquad 0<c_0<h_F,\qquad
  c_0+D(w-p_0)<n+h_F,\\
  w>p_0,\qquad w\le g\ \Longrightarrow\ w<n+k_G+e .
 \end{gathered}
\end{equation}

The next lemma gives sufficient conditions for assigning a full layer of $B$ to $G$. The integer $y$ counts copies offered to the bidder, and $c$ bounds the additional saving we require from reductions in height.

\begin{lemma}\label{promotion:recover}
Suppose
\begin{equation}\label{promotion:over}
 w>n'+k+e+2p_0 .
\end{equation}
A complete EFX allocation exists if $n'\le0$ or if some integers
$y,c\ge0$ satisfy
\begin{equation}\label{promotion:witness}
 \begin{gathered}
 n'\le D(y)+c,\qquad y+c+k+e+2p_0\le w,\\
 c=0\quad\text{or}\quad c+h_F+p_0\le m .
 \end{gathered}
\end{equation}
\end{lemma}
\begin{proof}
By $c_0<h_F$, \eqref{promotion:over} implies $w>n+k_G+e$,
so \eqref{promotion:failed} forces $w>g$.
Take $u=\min(p_0,w-g)$ promotions and put $x=w-g-u$.
The balance $P'$ in \eqref{promotion:balance} is positive by
$x\le w-p_0$, $u d_L\le c_0$ and \eqref{promotion:failed}.
We have control through $x+1$ since $x+1\le w$.

If $x=0$, the layer and the promotions exhaust the remaining B stock.
Use $w=g+u$ in \eqref{promotion:over} to get
\[
 P'+u=n+h_F-u d_L+u
 <m+2u-2p_0+c_0-u d_L\le m+h_F .
\]
This is Lemma~\ref{promotion:adjusted}(ii).
Otherwise $u=p_0$ and $P'=n'+h_F-D(x)$. If $n'\le0$ use (iii).
For a pair satisfying \eqref{promotion:witness}, compare the actual
bid quantity with the proposed one. If $x\le y$, the saving can
fall by at most one per missing copy, giving
\[
 P'\le h_F+c+y-x\le m-p_0 ,
\]
where the last inequality uses $w=x+g+p_0$ and $g=m+e+k_G$.
If $y<x$ then $P'\le h_F+c$, which is at most $h_F$ when $c=0$,
and at most $m-p_0$ otherwise. These are (i) and (iii).
\end{proof}

\subsection{Finishing after the failed test}

\begin{lemma}\label{promotion:spare}
If $n'\le0$, $k_G\le w-p_0$ and $w\le n'+k+e+2p_0$, there is
a complete EFX allocation.
\end{lemma}
\begin{proof}
Put $x_A=-n'$ and $z_B=w-p_0$. Since
$A=\widehat A+jf-c_0+x_A\ge sM$, the case $h\le q+1$ follows
from Lemma~\ref{narrow:unit}. Suppose $h>q+1$.

Promote all eligible positions and keep the old C owners. Give each ordinary $F$
position $MA$, each surviving lower position $d_L A+qB$, and each
upper or promoted position $(q+1)B$. Give a B to every $G$ holder
of C. This leaves $x_A$ copies of A and $z_B-k_G$ copies of B
after reserving the $j$ layers. The upper bound on the B stock
ensures that their sum is at most $h_F+e+p_0$. Place these items
one per position among the $F$ holders of C and the $e+p_0$ bare uppers.

Before these last additions every observer $i$ has value at least
both $h+S'_i$ and $(q+1)R_i$. On $F$ use $h>q+1$. On $G$ use
$\rho_i\le v\le d_L$ at surviving lower positions and
$\kappa_i\ge q\rho_i$ at C positions. The original deletion bounds
hold at $h+S'_i$ for unmodified positions, by \eqref{selection:support}
and the ordinary height rule. For C with one companion the remainders
are singletons. For an upper with one extra item any remainder consists
of $q+1$ items of types A and B, worth at most $(q+1)R_i$.
These bounds also cover the full target less $R_i$, including a lone C
since $\kappa_i\le h+S'_i$. Thus the reserved layers can be restored.
\end{proof}

\begin{theorem}\label{promotion:after}
In a second crossing as above, assume \eqref{promotion:failed}, where
$w>p_0$ may be omitted. Let $z$ be the least positive quantity
with $H(z)\ge b$. Suppose
\[
 b<z,\qquad z+L+k<w .
\]
Then a complete EFX allocation exists.
\end{theorem}
\begin{proof}
The assumptions give $p_0\le c_0<h_F\le k$, so $w-p_0>z$ and
$w-p_0\ge k_G$. In particular $H(w-p_0)\ge b$.

\paragraph{The savings cover the $L$ places.}
Suppose $c_0\ge L$. If $n'\le0$, use Lemma~\ref{promotion:recover}
when \eqref{promotion:over} holds, and Lemma~\ref{promotion:spare}
otherwise. If $0<n'\le D(w-p_0)$, let $y$ be the first quantity
reaching $n'-\delta$. By \eqref{selection:hit},
$n'\le y\le w-p_0$ and $D(y)=n'$. When $w>y+k+e+2p_0$,
\eqref{promotion:over} holds and $(y,0)$ satisfies
\eqref{promotion:witness}. Otherwise the direct construction of
Proposition~\ref{transfer:direct}(i) applies with this $y$ and saving $n'$.
In the last possibility $D(w-p_0)<n'\le b+1$. Since
$H(w-p_0)\ge b$, we must have $n'=b+1$ and $c_0=L$.
Now $b\le H(w-p_0)<b+1-\delta$, exactly the case of assigning
the entire reduced bid to one bidder in Proposition~\ref{transfer:direct}(ii).

\paragraph{Some of the $L$ places remain.}
Suppose $c_0<L$ and put $L'=L-c_0$. Use $T=T_0$ and bidder
quantity $z$ in Proposition~\ref{circulation:launch}. We have
$H(z-1)\le b$, including $z=1$. Surviving lower positions satisfy
$\rho_i\le d_L$ and $\ell\le d_L\le c_0<L\le b+L$.
There are $m-p_0$ positive heights and $e+k_G+p_0$ zero heights
in the group receiving B. The unused B stock is $w-p_0-z-L'$.
By Proposition~\ref{terminal:run} it suffices that
\[
 m-p_0\le L'+h_F\qquad\text{or}\qquad
 w-p_0-z-L'\le e+k_G+p_0+h_F .
\]
If neither bound holds, the same two failures give enough positions
and enough copies for the preceding capacity test. Indeed
\[
 L'+1+h_F+p_0\le m,\qquad z+L'+1+k+e+2p_0\le w.
\]
These are exactly the capacity bounds in \eqref{promotion:witness}
for $(y,c)=(z,L'+1)$. Indeed $D(z)\ge b$ and $n'=b+1+L'$.
Moreover $z>b$ gives \eqref{promotion:over}. Lemma~\ref{promotion:recover}
therefore finishes using a full layer instead of that circulation.
\end{proof}

\nextappendix
\section{Partial layers and transfers beyond the positive heights}\label{app:excess}

We first turn the two quota choices of Appendix~\ref{app:premium} into the bundles required by Lemma~\ref{partial:active}. We then consider a full layer on $G$ when taking one $A$ from each remaining positive height still leaves too few copies to give one to every $C$ owner in $F$.

\subsection{Converting flags to goods}

Use the supporting prices of Appendix~\ref{app:selection}, so that
\begin{equation}\label{excess:support}
 \begin{aligned}
 S'_i&=\max\{q\rho_i-Q,\ (q+1)\rho_i-U,\ K_i-h\}
     &&(i\in G),\\
 1+(q-1)\rho_i&\le Q+S_i &&(i\in F).
 \end{aligned}
\end{equation}
The old roles attain the maximum in the first line. Assume \(v=h-Q\ge1\)
and \(h<U\). Define
\[
 N_*=\{i\in G:\rho_i>v\},\quad S_*=N_*\cap Z_X,\quad
 x_i=\rho_i-v,\quad d_i=K_i-q\rho_i-v,\quad T=U-h.
\]
On \(N_*\), subtracting the net value \(q\rho_i-Q\) of the lower
position from the old alternatives leaves \(0,x_i-T,d_i\) for the
lower, upper and C positions respectively. Thus \(U_0\subseteq N_*\setminus S_*\).
The old \(C\) holders satisfy \(d_i\ge0,\ x_i-d_i\le T\), lower
holders satisfy \(d_i\le0,\ x_i\le T\), and upper holders satisfy
\(x_i\ge T,\ d_i\le x_i-T\). In applications of
Lemma~\ref{premium:flags} the stated regularity tests
\(d_i\ne0\) and \(\rho_i\ne t+\alpha\) give the required strict
inequalities. The conversion itself only needs the output of that lemma.
We call each entitlement to one extra copy of B a \emph{flag}.
A mark gives one flag. In the reversed choice an ordinary title
gives another, so an agent may have both.

\begin{lemma}\label{excess:bonus}
For \(0\le z<|N_*|\), either priced choice in
Lemma~\ref{premium:flags} yields the \(G\) positions of an active menu
as in Appendix~\ref{app:partial}, using \(k_G\) copies of \(C\) and
\(qm_0+(q+1)e+z\) of \(B\). Let \(D_+\) count ordinary positions
receiving at least one flag. The number \(C_A\) of \(A\) units
needed to bring the prices up to \(h\), including the ordinary \(F\)
positions, satisfies
\begin{equation}\label{excess:saving}
 D_+\ge e,\qquad
 C_A+(D_+-e)d_L\le\widehat A,\qquad
 d_L\ge2\ \Longrightarrow\
 C_A+z\le\widehat A+k_G+e .
\end{equation}
\end{lemma}

\begin{proof}
Write \(W\) for the agents receiving marks and \(C_*\) or \(O_*\)
for those receiving titles. Denote the title set by \(J_*\), and let
the charge \(c_j\) be zero off \(W\),
\(p\) on \(W\cap J_*\), and \(p-y\) on \(W\setminus J_*\).
All charges are nonnegative because \(0\le y\le p\).
Use \(Z\) for the new \(G\) holders of \(C\), and \(V\) for the agents
who receive an extra copy of B through an ordinary title.
Outside \(N_*\) keep each old role.
Inside \(N_*\) use the following assignments.
\[
\begin{array}{c|cccc}
 & Z\cap N_* & V & J_* & \text{quota difference }D_i\\ \hline
 \text{first} & C_* & \varnothing & C_* & d_i\\
 \text{second} & N_*\setminus O_* & O_* & O_* & x_i-d_i
\end{array}
\]
Write \(\nu_j=\mathbf 1_{\{j\in V\}}+\mathbf 1_{\{j\in W\}}\).
The bundle contains a \(C\) exactly on \(Z\). Its \(B\) count and price are
\begin{equation}\label{excess:bill}
 B_j^0=q\mathbf 1_{\{j\notin Z\}}+\nu_j,\qquad
 \pi_j=
 \begin{cases} h&j\in Z,\\ Q&j\notin Z\end{cases}
 +v\nu_j+c_j\qquad(j\in G).
\end{equation}
In the reversed choice an ordinary title supplies one flag. The unmarked active ordinary position therefore has \((q+1)B\) at price \(Q+v=h\). A mark adds another \(v\) and the charge \(c_j\).
In either choice \(|Z|=k_G\)
and \(|V|+|W|=e+z\), giving the claimed stock.

\paragraph{Net values.}
For an active observer \(i\), let
\[
 r_i(D)=\max\{0,D_i,x_i-p+y,x_i+D_i-p\}.
\]
The four terms correspond to taking neither option, a title alone,
a mark alone and both together. The priced choice attains this maximum
even if some patterns have no holders. Substitution in \eqref{excess:bill}
shows that the assigned surplus is
\[
 \sigma_i=
 \begin{cases}
 q\rho_i-Q+r_i(d),&\text{first choice},\\
 K_i-h+r_i(x-d),&\text{second choice}.
 \end{cases}
\]
Indeed a title changes the base net value by \(D_i\), and a mark
adds \(x_i-c_j\). Every active target has net
value at most \(\sigma_i\). In the first choice the terms \(0,d_i\)
cover the ordinary lower and \(C\) alternatives. The condition
\(p-y\le T\) gives \(x_i-p+y\ge x_i-T\), covering the old upper one.
In the second choice the terms \(0,x_i-d_i\) cover \(C\) and
\((q+1)B\) at price \(h\). The latter dominates both old ordinary
alternatives because \(x_i>0\) and \(h<U\).

For \(i\in G\setminus N_*\) use \(\sigma_i=S'_i\).
Every flag costs at least \(v\ge\rho_i\) in these rows, so no
combination of flags can raise the net value of the base. No old
upper belongs to this group. The unchanged roles outside
\(N_*\) offer only the old lower and \(C\) alternatives. Thus for all
\(i,j\in G\),
\begin{equation}\label{excess:demand}
 B_j^0\rho_i+\mathbf 1_{\{j\in Z\}}K_i\le\pi_j+\sigma_i,
 \qquad \sigma_i\ge S'_i ,
\end{equation}
with equality in the first inequality for \(i=j\).
We still need equality at the owner's actual valuation, since we
used a value of at least one for the scarce item. A position
with \(C\) has at most one \(B\) and price at least \(h+B_j^0\).
Moreover
\(\sigma_i\ge q\rho_i-Q\ge\rho_i-1+\alpha\). Since
\(h+\alpha=q+v\ge2\), we have
\(1+B_j^0\rho_i<\pi_j+\sigma_i\) for \(i\in G\). Equality at a
holder therefore forces \(K_i=\kappa_i>1\).

\paragraph{The deletion comparisons.}
A base with \(C\) leaves at most \(C\) or \(B\) after deletion, both
covered at \(h+\sigma_i\), taking \(\sigma_i=S_i\) on \(F\).
An ordinary base has between \(q\) and \(q+2\) copies of \(B\).
For at most \(q+1\) copies the deletion bound is \(q\rho_i\).
If \(q+2\) occurs, we are in the second choice. Its surplus bound at
price \(h\) gives \((q+1)\rho_i\le h+\sigma_i\) on \(N_*\).
Off \(N_*\) in \(G\) use \(\rho_i\le v\) and the lower bound
\(q\rho_i-Q\). On \(F\) use
\((q+1)\rho_i\le Q+S_i+2\rho_i-1\le h+S_i\).

To apply the filling rule we also need bounds after raising a base
by any positive height. For \(G\) observers, \eqref{excess:demand} bounds each deletion
from a base enlarged by \(a'+1\) copies of \(A\) at
\(\pi_j+a'+\sigma_i\). Indeed \(B\) is worth at least one there, and using \(K_i\ge1\)
in the demand inequality also accounts for a deletion of \(C\).
For \(i\in F\) and an ordinary base,
\[
 1+(B_j^0-1)\rho_i\le Q+S_i+(B_j^0-q)\le\pi_j+S_i .
\]
For a base with \(C\) use \(K_i\le h+S_i\),
\(\pi_j\ge h+B_j^0\) and \(\rho_i\le1\). These bounds give the same
enlarged-position comparison on \(F\), including deletion of a \(B\)
when present. This proves the menu conditions for the filling rule
of Appendix~\ref{app:partial}.

\paragraph{The cost.}
The first choice has \(|W\setminus C_*|\ge e\). The second has
\(|V|=|N_*\setminus S_*|\ge e\). The first flag already raises an ordinary price to at least \(h\).
An unflagged ordinary position needs at most \(d_L\) copies of \(A\). Since \(h<U\), the old upper height is zero. Thus
\[
 C_A=sM+\sum_{j\in G}\lceil h-\pi_j\rceil_+
 \le sM+(m_0+e-D_+)d_L .
\]
Moreover \(e+z=|V|+|W|\le2D_++k_G\), since an ordinary position
can carry two flags but only the mark is possible with \(C\). If \(d_L\ge2\), then
\((D_+-e)d_L\ge z-e-k_G\), proving \eqref{excess:saving}.
\end{proof}

\begin{remark}\label{excess:common}
For \(\alpha=0\), the first choice also gives a common menu without
the bound \(p-y\le T\). Only the old upper surplus bound used this
inequality. In that choice no base has \(q+2\) copies, so the lower
and \(C\) bounds suffice. Retain the \(F\) roles at prices \(0,h\)
and use \(R_i\) in the demand inequalities there. Since \(R_i=1\le v\)
on \(F\), every added flag has nonpositive net gain in those rows.
The common filling rule therefore completes the allocation if
\(r_0=jg+z\) and \(A_0+jf\le A\).
\end{remark}

\subsection{A bid for the positions in F}

We now return to the original roles and allow the promotions of
Appendix~\ref{app:promotion}. From now on \(T\) denotes the set
of promoted positions, possibly empty. Here \(\tau=|T|\) counts promotions and \(c\) counts the subsequent one-unit reductions (denoted by \(\tau\) in Lemma~\ref{transfer:layer}). Write
\[
 w=r_0-jg-g-\tau\ge0,\qquad d'=D(w),\qquad
 P'=n-\tau d_L+h_F-d',\qquad m'=m-\tau .
\]
The first \(g\) extra copies of \(B\) go to \(G\). Each promotion spends
one further copy and releases \(d_L\) units of \(A\). The four quantities
above record the remaining B stock, the bid saving, the deficit if we
give each singleton in the bidding group an A, and the number of
heights still available for transfer. With \(T\) empty we recover \(w,P,m\)
of the ordinary transfer. We keep
\(v\ge1\) and \eqref{excess:support}, and use the bounds
\begin{equation}\label{excess:window}
 \ell\le q(1-\rho_i)+S_i\quad(i\in F),\qquad
 w\rho_i-S'_i\le H(w)\quad(i\in G).
\end{equation}
The second follows from control through \(w+1\) in Appendix~\ref{app:selection}. In particular
\(d'\le w\le q-g<M\).

We commit as few copies as possible to the bid, leaving the rest
available as companions or for further layers. Choose the least
integer \(0\le y\le w\) for which
\(H(y)\ge d'-\delta\) and a maximizer \(D_*\in F\) at \(y\). Then
\begin{equation}\label{excess:probe}
 d'\le y,\qquad y\rho_{D_*}-S_{D_*}=H(y),\qquad
 H(w)<d'+1-\delta .
\end{equation}
Indeed \(H(y)\le y\) and \(0\le\delta<1\). When \(d'=0\), take \(y=0\)
since \(H(0)=0\). Put \(R=w-y\).

Give \(D_*\) the position \((M-d')A+yB\). If \(D_*\) held a \(C\),
move that copy to \(J\), whose \(\kappa_J=h\) makes it a valid
recipient. Now every \(F\) holder of \(C\) values it at \(h+S_i\).
The other \(s-1\) ordinary \(F\) agents have \(S_i=0\) and get
\(MA\) each. The bidder reaches \(h+S_{D_*}\) by \eqref{excess:probe}.
Thus all \(F\) agents reach \(h+S_i\) even before we assign any
companions to the positions with \(C\).

Each observer covers these initial positions even if we put one
\(A\) or one \(B\) beside any of the copies of \(C\). The required
level is \(h+S'_i\).
Indeed removing either item from a pair leaves a single item of value
at most \(\max\{\kappa_i,R_i\}\le h+S'_i\), and \(M-1<h\).
For the bidder's position and \(y>0\), minimality of the bid
quantity bounds the largest deletion remainder in \(F\) by
\[
 M-d'+(y-1)\rho_i\le M-d'+H(y-1)+S_i<h+S_i .
\]
When \(y=0\) the pure deletion bound applies. For observers in \(G\)
we need a stronger estimate, since the bidder may later receive
additional copies. Even with all \(w\) copies, the largest deletion costs
at most
\[
 M-d'-1+w\rho_i\le M-d'-1+H(w)+S'_i<h+S'_i .
\]
These bounds also cover the whole target less \(R_i\), as needed for
restoring reserved layers.

\paragraph{Utility bounds for observers in \(F\).}
Use the transfer of Appendix~\ref{app:transfer}, with the chosen
promotions and with \(c\) further positive \(G\) heights decreased by
one, \(0\le c\le m'\). It preserves the comparisons within \(G\)
and gives each \(G\) owner at least \(h+S'_i+\rho_i-1\), with the
stronger floor \(h+S'_i+\rho_i\) if \(c=0\).
All \(G\) deletions are covered at \(h+S_i\) in \(F\) if \(c=m'\).
Otherwise it suffices that each such observer also attain the following threshold:
\begin{equation}\label{excess:need}
 W_i=d_L+q\rho_i\le
 \min\{M+S_i,\ h+S_i+\rho_i\}\qquad(i\in F).
\end{equation}
Indeed the largest deletion from an ordinary position with a new
\(B\) leaves the old position at the retained height. An old upper
with positive height has height at most \(d_L-1\). Thus \(W_i\)
bounds these remaining comparisons. The first inequality in the
minimum follows from \eqref{excess:window}. For the other use
\(d_L<v+1=h-Q+1\) and \eqref{excess:support}.

\subsection{Completing a short remainder}

\begin{proposition}\label{excess:short}
Suppose \(m'<P'\le m'+h_F\) and \(R\le\min(P',h_F)\).
Then the bid and the transfer give a complete EFX allocation.
\end{proposition}
\begin{proof}
We first try to use every remaining copy of B as a companion to C.
Each such companion replaces one unit of the required saving in A.
The transfer can supply at most one further unit per positive height.
Accordingly, set
\[
 c=\min\{m',P'-R\},\qquad a_F=h_F+c-P',\qquad b_F=R .
\]
Use \(C+A\) at \(a_F\) positions in \(F\) and \(C+B\) at \(b_F\)
other positions. All counts are nonnegative and \(a_F+b_F\le h_F\) because
both candidates in the minimum are at least \(P'-h_F\), and
\(c\le P'-R\). If \(c=m'\), every positive height available for transfer has been
reduced and no additional comparison is needed.
If \(c<m'\), equality \(c=P'-R\) means every \(C\) in \(F\) has a
companion. All \(F\) agents except possibly \(D_*\) now attain \(W_i\)
by \eqref{excess:need}. The first bound applies to owners of pure A
bundles, and the second to owners of pairs.

Suppose the bidder falls short. Then \(H(y)<d'\), since the bidder
attains \(M-d'+H(y)+S_{D_*}\) and \(W_{D_*}\le M+S_{D_*}\).
Hence \(d'>0\) and \(y>0\). Also \(R=P'-c>0\).
We can now make one more transfer, since a positive height remains
untouched. Fix the order of the positive heights by decreasing price, breaking ties in favor of \(T\), as in Lemma~\ref{transfer:layer}. Take one \(A\) from the next height, replace one \(C+B\) by \(C+A\) and give the released \(B\) to the bidder. The final counts are
\[
 (c+1,\ a_F+1,\ b_F-1,\ y+1)
\]
in place of \((c,a_F,b_F,y)\). This is feasible since \(c<m'\), \(b_F=R>0\) and \(y+1\le w\). In the following comparisons \(y\) still denotes the original bid quantity. The bidder now attains \(W_{D_*}\) by the second bound in
\eqref{excess:need}. For an agent holding only copies of $A$, the new remainder has value
\[
 M-d'+y\rho_i\le M-d'+H(y)+S_i\le M+S_i .
\]
For a pair owner the same deletion is at most \(h+S_i+\rho_i\) by
the old deletion bound at \(y-1\). The bidder satisfies EFX with respect to her own bundle,
and \(y+1\le w\) gives the \(G\) comparisons already proved.

In either outcome, using the final \(c,a_F,b_F\), the total \(A\)
stock used is
\[
 \underbrace{\widehat A-sM-\tau d_L-c}_{G}
 +\underbrace{sM-d'+a_F}_{F}
 =\widehat A-\tau d_L-d'+h_F-P'=A-jf .
\]
The bidder and the \(b_F\) companions use exactly \(w\) copies of
\(B\) together. With the \(G\) layer and the promotions this uses
\(B-jg\) copies. The \(C\) count is unchanged. Restore the \(j\)
reserved layers to finish.
\end{proof}

\subsection{Entering the long circulation}

When \(T\ne\varnothing\), we use the hypotheses of
Lemma~\ref{promotion:adjusted}\textup{(iii)}. In particular, the full
promotion has \(T=T_0\) and \(|T|d_L<h_F\). The proof of that lemma
establishes the layer estimates before invoking the next proposition.

\begin{proposition}\label{excess:long}
Suppose \(m'<P'\le h_F\) and \(R>P'\). When \(h\le U\), assume every
unpromoted lower holder has \(\rho_i\le d_L\).
For \(T=\varnothing\) assume \(\ell=0\) or \(\ell<d'\).
For \(T\ne\varnothing\) use the full promotion and the layer estimates
of Appendix~\ref{app:promotion}. Then the construction completes.
\end{proposition}
\begin{proof}
Here the remaining copies will circulate between the two groups.
We take no further units from the positive heights, so that the
owners in the group receiving a full layer keep their entire gain.
Set \(c=0,\ a_F=h_F-P'\). Give an \(A\) to \(a_F\) distinct holders
of \(C\) in \(F\), leaving the other \(P'\) copies bare. Do not yet
spend the \(R\) remaining copies of \(B\). The previous \(A\) identity
still applies. The initial \(G\) layer has positions \(C+B\) and
\(x_jA+(u_j+1)B\). Here \(x_j,u_j\) are the ordinary heights and
\(B\) counts before this layer, after any promotion. All \(u_j\)
are \(q\) or \(q+1\).

First consider the case without promotion. To cover the ordinary
positions after further layers, we need a lower bound on the bid
quantity. We have \(R\ge2\) and \(w>0\). Comparing the winning
bidder's offers at the two quantities gives
\[
 wH(y)=wy\rho_{D_*}-wS_{D_*}
 \le y(w\rho_{D_*}-S_{D_*})\le yH(w).
\]
Consequently \(2(d'-1)<y\). Indeed \(H(y)\ge0\),
\(2H(y)\le (w-y)H(y)\le y(H(w)-H(y))\le y\) and
\(H(y)\ge d'-\delta>d'-1\). Thus \(y\ge d'+\ell\). For \(\ell=0\) use \(y\ge d'\), and otherwise the integrality gives
\(y\ge2d'-1\) and \(\ell\le d'-1\). For \(i\in F\) and
\(1\le b'\le R\),
\begin{equation}\label{excess:longguard}
 \begin{aligned}
 W_i+(b'-1)\rho_i-S_i
 &\le M+\ell+H(w)-w+R-1\\
 &< h+\ell+d'-y\le h .
 \end{aligned}
\end{equation}
The first line uses \(q\ge w\), \(\rho_i\le1\) and
\(W_i=M-q+\ell+q\rho_i\).
Every ordinary base costs at most \(W_i\), including a bare upper
since \(d_L\ge1\). Thus \eqref{excess:longguard} bounds every remainder
through level \(b'=R\), including the initial comparison at \(b'=1\).

More precisely, Proposition~\ref{circulation:long} needs coverage at
\(h+S_i\) for the ordinary targets at level \(p+1\) when \(pg\le R\),
and for the zero-height ones when \((p-1)g<R\), where \(p\ge1\).
If such an ordinary target exists, \(g\ge2\) because \(I\) holds \(C\).
The weaker count \((p-1)g<R\) gives \(p+1\le R\) for \(p\ge2\),
and for \(p=1\) use \(R\ge2\). After promotion use exactly these
two estimates from Appendix~\ref{app:promotion}, together with
\(W_i\le h+S_i\) for the initial comparison if \(m'>0\).
For \(m'=0\) the initial comparison needs no \(W_i\).

The remaining checks are the same with and without promotions.
The key count is the number of positions with no A, since these
can receive copies from a final incomplete layer.
There are \(g-m'\) zero-height positions on \(G\) and \(P'\) on \(F\),
more than \(g\) altogether. A zero-height ordinary position must
have \(u_j=q+1\) and \(h\le U\). In that event each ordinary \(G\)
owner receives utility at least \((q+2)\rho_i\) after the first layer. This is immediate on an
upper or promoted position, and on a surviving lower position follows
from \(d_L\ge\rho_i\). The \(F\) heights are \(M-d'\) and \(M\),
with \(y+R=w\) and \(d'+R\le w\), and each \(F\) position with \(C\)
has at most one companion. The floors are \(h+S_i\) in \(F\) and
\(h+S'_i+\rho_i\) in \(G\). Finally \(w+g\le q\) and the initial
comparisons hold by the bid checks and the transfer.
Proposition~\ref{circulation:long} now spends precisely \(N_B=R\)
copies and permits restoration of the reserved layers.
\end{proof}

\nextappendix
\section{The second crossing and its repair}\label{app:second}

At the second crossing the mixed bundle saves $b+1$ copies of $A$. We save the other $L$ copies by giving $M-1$ instead of $M$ copies to $L$ other agents in $F$. We keep track of the first $B$ added to each of these bundles, since we may need those copies to complete a layer in $G$.

\subsection{Entering the crossing}

Write $u=M-1=\lfloor h\rfloor$ locally. We have set aside $j$
layers and are given
\begin{equation}\label{second:data}
\begin{gathered}
 w=r_0-jg,\quad 2\le w\le q,\qquad
 n=\widehat A-A+jf=b+1+L,\qquad b\ge0,\quad 1\le L<s,\\
 b+1-\delta<H(w-1)<b+1 .
\end{gathered}
\end{equation}
Assume the support bounds \eqref{selection:support} and control
\eqref{selection:control} through $w$. For $j=0$ use
$1+H(w-1)\le w-\alpha$ from \eqref{ladder:prices}.
For $j\ge1$ we use the rounded bound
$\ell\le q(1-\rho_i)+S_i$ on $F$ from Lemma~\ref{prices:round}.
The initial construction also applies in the unshifted case of
Lemma~\ref{ladder:exit}. In particular, it does not require
$v\ge1$.

We use the lower integer height as the reference for the bid.
Take $z=\min\{t\in\mathbb Z_{\ge1}:H(t)\ge b\}$ and choose $d'\in F$ attaining $H(z)$. In particular $z=1$ when $b=0$, so the marked bundle always contains a $B$. We have
\begin{equation}\label{second:bid}
\begin{gathered}
 b<z<w,\qquad H(z-1)\le b\le H(z),\qquad D(w-1)=b+1,\\
 z\rho_{d'}\ge b+S_{d'},\qquad
 (z-1)\rho_i\le b+S_i\ (i\in F),\qquad
 z\rho_i\le b+1+S'_i\ (i\in G).
\end{gathered}
\end{equation}
Indeed $H(w-1)>b$ and $H(z)<z$. The bid thus occurs strictly
before the endpoint. For the last inequality we may use the
stronger control bound at $z$ and monotonicity of the envelope.
At the endpoint we also have
\begin{equation}\label{second:limits}
 (w-1)\rho_i<b+1+S_i\ (i\in F),\qquad
 w\rho_i<b+2+S'_i\ (i\in G).
\end{equation}

\paragraph{Which comparisons to keep.}
Restoration gives $jA$ to each agent in $F$ and $jB$ to each agent
in $G$. An observer $i$ gains $jR_i$, at least the value of any
other agent's increment. For a target in $G$ already containing
$B$, an $F$ observer may therefore use an extra
$j(1-\rho_i)$ in its comparison with the old remainder.
This allowance is valid because restoration adds only items of a
type already present in this target. Elsewhere we keep the usual
deletion inequalities. If a new type appears in a target, it
suffices to bound the old target's value by the observer's own
value plus $R_i$. Indeed, after a new item is deleted, the target
retains one fewer new item than the observer receives. A target
containing $A$ or $B$ already satisfies this by an old deletion.
For a singleton $C$ we have $\kappa_i\le h+S'_i$, so it is enough to
maintain the following lower bounds on the observers' own values.
\begin{equation}\label{second:floors}
 u+S_i\ (i\in F),\qquad h+S'_i\ (i\in G).
\end{equation}

Keep the original ordinary $G$ bundles at heights $d_L$ and
$\lceil h-U\rceil_+$. Their owners attain the required lower bound. For $G$ observers their deletions are covered by price,
since the price before the last addition was strictly below $h$.
If the height is zero, deletion leaves at most $qB$. On $F$ the upper positions
have remainders worth at most $u$. Indeed for positive height $x$
we have $x+q\le u$ by $U\ge q+1$ and $x+U-1<h$.
For a lower position the required bound is
\begin{equation}\label{second:ordinary}
 d_L+(q-1)\rho_i\le u+S_i+j(1-\rho_i),\qquad i\in F .
\end{equation}
If $j\ge1$, substitute $d_L=M-q+\ell$ and use the rounded bound.
If $j=0$, then
\[
 d_L+Q-1<h=u+1-\delta,\qquad
 Q\ge q-w+1+H(w-1)>q-w+b+2-\delta .
\]
Thus $d_L+q+b<u+w$. Integrality saves a full unit here. To
obtain \eqref{second:ordinary}, use \eqref{second:limits} for
the first part of the remainder and bound each additional copy
by one, using $q\ge w$.

\paragraph{The initial assignment.}
Give $d'$ the marked bundle $(u-b)A+zB$. Transfer the bidder's
$C$ to $J$ if necessary. Choose $L$ other ordinary positions in
$F$ to receive $uA$ each and give $MA$ to the rest. All $C$ positions are singletons.
The $F$ cost is $sM-(b+1)-L$, giving total cost
$\widehat A-n=A-jf$. There are $w-z$ unassigned copies of $B$
outside the reserve. The marked owner reaches $u+S_{d'}$.
Other ordinary $F$ owners have zero surplus. The largest deletion
remainder of the marked bundle is worth at
most $u+S'_i$ by \eqref{second:bid}. It comes from removing $B$
in an $F$ row and $A$ in a $G$ row. Each unmarked pure bundle
on the bidder's side leaves at most $u$ copies.
Give one $B$ to each of the $L$ low places, stopping if the stock
runs out. The resulting remainders cost at most $u$ on $F$ and
$u-1+\rho_i$ on $G$, where $S'_i\ge\rho_i-1$.

\subsection{A stopping rule that preserves the bundles}

Freeze the $MA$ positions and all of $G$. The active agents are the
initial owners of the marked bundle, the $L$ other low bundles and
the $h_F$ singletons in $F$. From now on the labels \emph{marked}
and \emph{low} follow the bundles through permutations. The active
agents will check one another's bundles by an envy comparison.
For the frozen observers we need bounds independent of ownership.
For an ordinary active target let $x$ count its $B$ copies. The
bounds we shall maintain are
\begin{equation}\label{second:caps}
 \begin{array}{ll}
 (u-b)A+xB & z\le x<w\quad\text{(marked)},\\
 uA+xB & 1\le x\le w-z\quad\text{(other low)}.
 \end{array}
\end{equation}
Every deletion from either bundle is covered at $M+S_i$ on $F$ and
$h+S'_i$ on $G$. For the marked bundle these assertions follow
from \eqref{second:limits}, using $x\le w-1$ and $\rho_i\ge1$
on $G$. For any other low bundle, $x\rho_i\le w\rho_i-z\rho_i
<1+S'_i$ on $G$ because $z\ge b+1$. On $F$ we need
$(x-1)\rho_i\le1+S_i$. If $\rho_i\ge\rho_{d'}$, subtract
$z\rho_i\ge b$ from the $F$ bound in \eqref{second:limits}.
Otherwise
\[
 (x-1)\rho_i\le(w-1)\rho_{d'}-z\rho_{d'}<1
\]
by \eqref{second:bid} and \eqref{second:limits}.

\begin{lemma}\label{second:capacity}
Under \eqref{second:data} and the entrance bounds, completion is
possible if $w\le z+L+k$. Otherwise we can either complete or
reach a placement with the following properties.
\begin{enumerate}[label=\textup{(\roman*)}]
\item The marked place and the $L$ low places satisfy
\eqref{second:caps}. All $k$ copies of $C$ are still singletons.
The frozen places are unchanged.
\item Every agent in $F$ receives at least $\max(u+S_i,K_i)$.
The checked comparisons, including \eqref{second:ordinary}, hold.
\item If $B_F$ is the number of $B$ copies now in $F$, then
$z+L\le B_F$ and $B_F+k<w$.
\end{enumerate}
\end{lemma}
\begin{proof}
If the first additions to low places exhausted the stock, restore
the layers. Otherwise each low place now has a $B$. Draw an edge
from each active agent to every active agent whose bundle it
strictly prefers to its own. Rotate bundles along strict cycles.
Utilities never fall, so the comparisons persist. The exceptional
comparison in \eqref{second:ordinary} is used only for fixed $G$
targets. Finitely many permutations and strict improvement on each
cycle guarantee that we reach an acyclic graph. A source in this
graph holds a bundle that no active agent envies.

At an ordinary source add a $B$. No active agent envies the source, and deleting $B$ leaves the most valuable remainder in each active row. Every frozen
observer covers the new remainders by \eqref{second:caps}, since the
marked place retains at least $z$ copies and at least one other
ordinary place retains a $B$. Repeat until the stock is exhausted
or a source holds a singleton $C$.

The first singleton at a source makes \emph{every} singleton
available for an extra copy. Indeed all active agents now have utility at least $\kappa_i$, and the frozen agents do as well by
$M+S_i$ or $h+S'_i$. Every agent also has utility at least $\rho_i$ by \eqref{second:floors}. If at most $k$ copies remain,
put each beside a different $C$ and restore the layers. Otherwise
stop before adding anything to a $C$. This gives (i)--(iii), and
(iii) implies $w>z+L+k$.
\end{proof}

\subsection{Two ways to use the stopping rule}

\begin{lemma}\label{second:direct}
If $h\le U$ and $\rho_i\le d_L$ on $L_0$, then
$w\le b+1+L+k+e$ suffices for completion.
\end{lemma}
\begin{proof}
Apply Lemma~\ref{second:capacity}. If it stops without completing
the allocation, put one $B$ beside every $C$. There are
$w-B_F-k\le e$ copies left by the lower bound on the number
already assigned and $z\ge b+1$. Put the remaining copies on
distinct old upper positions, all of which have height zero.
Their remainders are $(q+1)B$. In $G$ a lower owner attains at least $(q+1)\rho_i$ by
$d_L\ge\rho_i$, an upper owner already had $(q+1)B$, and a $C$
owner had utility at least $q\rho_i$ before the addition. On $F$ every ordinary bundle
has at least $q+1$ items of types $A,B$ by $u\ge q$ and $z>b$.
Each $F$ singleton owner had value at least $u$ and just gained
a $B$. These are all the new tests. Restore the $j$ layers.
\end{proof}

Write $T_0=\{i\in L_0:\rho_i>v\}$ and $p_0=|T_0|$.
Promoting $T_0$ to bare upper places frees $p_0d_L$ copies of $A$.
Raising every current singleton in $F$ by one costs $h_F$ of
these copies.
The difference determines whether the stopped allocation can be
repaired directly.

\begin{lemma}\label{second:unfunded}
Suppose $p_0>0$, $d_L\ge2$ and
\begin{equation}\label{second:fail}
 p_0d_L+D(\max\{0,w-p_0\})<n+h_F .
\end{equation}
Unless there is a
complete EFX allocation, $p_0d_L<h_F$.
\end{lemma}
\begin{proof}
Use Lemma~\ref{second:capacity} and assume we have stopped.
Then $n+h_F\le z+L+k<w$, so \eqref{second:fail} gives $p_0<w$.
By \eqref{second:bid} and the unit increments of $D$,
\[
 D(w-p_0)\ge b+1-(p_0-1),\qquad
 L+h_F\ge p_0(d_L-1)+2\ge p_0+2 .
\]
Thus $w-p_0>z$, whence $D(w-p_0)\ge D(z)\ge b$.
Substitution into \eqref{second:fail} now gives $p_0d_L\le L+h_F$.

Suppose $a_1=p_0d_L-h_F\ge0$. We just proved $a_1\le L$.
The released copies therefore suffice to raise every singleton
on the bidder's side, and the surplus fits on the low positions. Apply
Lemma~\ref{transfer:repair} of Appendix~\ref{app:transfer} to the
current owners. In $F$ it
replaces $a_1$ low bundles and the $h_F$ singletons by $a_1$
pure $MA$ bundles and $h_F$ bundles $C+A$. The marked place
and the other low places keep their occupants. In $G$ promote
$T_0$ and append a $B$ to each $G$ singleton. The net $A$ change
is $a_1+h_F-p_0d_L=0$. If $B'_F$ denotes the new count in $F$,
then $B'_F\le B_F-a_1$. Consequently
\[
 w-B'_F\ge k+1+a_1=k_G+1+p_0d_L\ge k_G+p_0.
\]
This suffices for every required addition in $G$.

The repair preserves the within-group inequalities. For the
comparisons across groups, the changed $G$ targets leave $qB$,
$C$ or $B$, all covered by $\max(u+S_i,K_i)$ on $F$. Other $G$
targets still satisfy \eqref{second:ordinary} or the upper test.
The $G$ floor $h+S'_i$ covers $C+A$, pure $MA$ and the active
remainders by \eqref{second:caps}. Freeze all $G$ places and all
$F$ places except the marked and remaining low ones. Every frozen
$F$ observer reaches $M+S_i$ by the repair. The active set is
nonempty and contains no $C$, so the ordinary source operation
uses all $w-B'_F-k_G-p_0$ remaining copies. At least one $B$ is
spent on promotion and the marked position retains its $z$ copies,
so \eqref{second:caps} holds to the end. Restore the layers to
obtain the required allocation.
\end{proof}

\subsection{More remaining copies than agents in $G$}

\begin{proposition}\label{second:large}
Every second crossing of Theorem~\ref{selection:frontier} with
$w>g$ admits a complete EFX allocation.
\end{proposition}
\begin{proof}
We can now test the cost of a full layer in the second group.
We have $v\ge1$ and $h+\alpha$ is nonintegral by the perturbation
of Appendix~\ref{app:start}. Hence $d_L\ge2$. Assume no completion exists.
Lemma~\ref{second:capacity} gives $z+L+k<w$.
Put $x=w-g>0$ and
\[
 P=n+h_F-D(x)\ge L+h_F>0,
\]
using $D(x)\le D(w-1)=b+1$. If $P\le m$, apply the funded
construction of Lemma~\ref{partial:funded} with one full $G$
layer, residual $x$, and transfer count $P$. Its balance is
$A+P+D(x)=\widehat A+jf+h_F$. Control through $x+1$ follows
from $g\ge1$, and $x\rho_i\le x-\alpha+S'_i$ on $G$ follows
from \eqref{selection:support}. We conclude that
\begin{equation}\label{second:gap}
 m+D(w-g)<n+h_F .
\end{equation}

If $U<h$ or every lower ratio is at most $d_L$, use
Corollary~\ref{terminal:plain} with $y=z$. Indeed $\ell\le b+L$.
For $\alpha=0$ this is immediate. Otherwise $A<A_0$ and
$m_0\ge1$ by the maximizing lower bid, so
$n\ge n_0=A_0-A+m_0\ell>\ell$. The remaining count condition
is exactly \eqref{second:gap}.

Otherwise $h\le U$, $m=m_0$, and a lower ratio exceeds $d_L\ge v$,
so $p_0>0$. Use Proposition~\ref{premium:integer} with $r=w$.
Its lower bound follows from \eqref{second:gap}, and its upper
test \eqref{premium:test} finishes unless \eqref{second:fail}
holds. Lemma~\ref{second:unfunded} then gives $0<p_0d_L<h_F$.
Apply Theorem~\ref{promotion:after}. Its count bound
conditional on $w\le g$ is vacuous here, and the required bid and
stock inequalities are \eqref{second:bid}, $z+L+k<w$ and
\eqref{second:fail}. This gives the final contradiction.
\end{proof}

The initial assignment, Lemma~\ref{second:direct} and
Lemma~\ref{second:unfunded} also apply when $w\le g$.
Appendix~\ref{app:short} uses them in that range.

\nextappendix
\section{A second crossing with at most one layer of B}\label{app:short}

Suppose $w\le g$. We can mark at most $w$ agents in $G$, so the sequence in Appendix~\ref{app:premium} may stop before all agents with $\rho_i>v$ have received a mark. We distinguish the cases according to whether there are more than $w$ such agents.

\begin{theorem}\label{short:main}
In alternative \textup{(i)} of Theorem~\ref{selection:frontier}, under the event and discount assumptions of Appendix~\ref{app:selection}, if \(w\le g\) there is a complete EFX allocation.
\end{theorem}

Retain the notation of Appendix~\ref{app:second} and write
\[
 \begin{gathered}
 w=r_0-jg,\qquad n=b+1+L,\qquad 0<L<s,\\
 N_*=\{i\in G:\rho_i>v\},\qquad
 T_0=N_*\cap L_0,\qquad p_0=|T_0| .
 \end{gathered}
\]
The last set consists of lower agents who can give up their entire height in exchange for a single extra copy. Control through \(w\) gives the stronger of the two comparisons in \eqref{selection:control} at every smaller argument, so
\begin{equation}\label{short:strong}
 u\rho_i-S'_i\le H(u)<D(u)+1-\delta
 \qquad(i\in G,\ 0\le u<w).
\end{equation}
In particular this bound holds at \(u=w-1\), the quantity left after the very first mark. Thus we can dispense with the extra mark used at the endpoint in Appendix~\ref{app:premium}.

\subsection{Stopping at the last affordable premium}

\begin{lemma}\label{short:limited}
Suppose \(U\ge h,\ p_0>0,\ |N_*|\le w\le g\), and
\begin{equation}\label{short:test}
 n+h_F\le p_0d_L+D\bigl(\max(0,w-p_0)\bigr).
\end{equation}
Then a complete EFX allocation exists.
\end{lemma}
\begin{proof}
We first specify the endpoint, where the marks account for all the remaining copies. Let \(W_*\) consist of the agents with the \(w\) largest ratios \(\rho_i\) in \(G\), breaking ties arbitrarily. Choose \(1\le\beta_*\le v\) with every selected ratio at least \(\beta_*\) and every omitted ratio at most \(\beta_*\). This is possible since every ratio above \(v\) was selected. For instance, take the maximum of \(1\) and all omitted ratios. The saving at this endpoint is
\[
 s_* = |W_*\cap L_0|
       \bigl(d_L-\lceil v-\beta_*\rceil\bigr).
\]
The common premium of Appendix~\ref{app:partial} charges \(\beta_*\) for the extra \(B\) on each marked position. Only lower positions have positive initial height since \(U\ge h\). Each marked lower position now requires \(\lceil v-\beta_*\rceil\) copies of \(A\), so the cost including ordinary \(F\) is \(\widehat A-s_*\). If \(s_*\ge n\), this cost is at most \(A-jf\). The minimum-price extension in Lemma~\ref{partial:active} allocates the remaining stock.

Suppose \(s_*<n\). The endpoint alone then saves too little. We look earlier in the sequence, when the unspent copies can still contribute to the saving through a bid. Follow the sequence of Proposition~\ref{premium:integer} from \(T_0\) until exactly \(W_*\) is marked at \(\beta_*\). Keep the smaller height at the final tie. All intermediate marks can be confined to \(W_*\). Indeed the initial additions above \(v\) belong to \(W_*\), as do all agents strictly above \(\beta_*\). At \(\beta_*\) add just the selected tied agents. The total in \eqref{premium:tally}, with \(r=w\), starts at or above \(n+h_F\) and ends at \(s_*+D(0)=s_*\). Each downward step is at most one, so the integer total must equal the target at some stage. At such a stage let \(u=w-|W|\). We have \(0\le u<w\) since \(T_0\ne\varnothing\), and \eqref{short:strong} implies \eqref{premium:cap} with \(z=u\). The construction on \(F\) in Proposition~\ref{premium:integer} completes the allocation with exact stocks, including when \(u=0\).
\end{proof}

\subsection{Stopping before all active agents receive a mark}

\begin{lemma}\label{short:early}
Suppose \(p_0>0,\ w<|N_*|,\ n+k\le w\) and \(n\le p_0d_L\). Under the regularity of Lemma~\ref{selection:regular} the active menu saves at least \(n\) copies of \(A\), and a complete EFX allocation exists.
\end{lemma}
\begin{proof}
Here the stock runs out before we can serve all agents whose ratios exceed the initial premium. We compare the two assignments from the quota construction by counting how many ordinary positions can still require positive height.

A member of \(T_0\) has \(v<\rho_i\le t\) by the original lower choice. Hence \(T=t+\alpha-v>0\) and \(U>h\). Use Lemma~\ref{premium:flags} with \(z=w\) and the corresponding bundles of Lemma~\ref{excess:bonus}. These bundles use the old number of \(C\)'s on \(G\) and exactly \(w\) more \(B\)'s than before. In the new assignment the ordinary agents in \(G\) are those without \(C\). Their identities can change, but their number remains \(m_0+e\). An ordinary position with more than \(q\) copies of \(B\) needs no \(A\), and one with exactly \(q\) needs at most \(d_L\) copies of \(A\). Positions with \(C\) also need no \(A\).

In the first assignment there are \(e+w\) distinct marks and at most \(k\) of them are on \(C\) positions. Thus the number of marked ordinary positions is at least \(e+w-k\). By \eqref{excess:saving} the saving is at least \((w-k)d_L\ge n\).

In the reversed assignment each new ordinary agent in \(N_*\) already receives one \(B\) above the lower quantity \(q\) before we assign the additional marks \(W\). By \eqref{excess:bill}, an ordinary agent with exactly \(q\) copies of \(B\) lies outside \(V\cup W\), hence outside \(N_*\). Outside \(N_*\) the old title choices are unchanged, and all of \(U_0\) lies in \(N_*\) by \(T>0\). Thus every such ordinary agent belongs to \(L_0\setminus T_0\). There are at most \(m_0-p_0\) such agents. The cost on \(G\) is at most \((m_0-p_0)d_L\), saving at least \(p_0d_L\ge n\).

In either assignment the required height on \(F\) is still \(sM\). The cost fits \(A-jf=\widehat A-n\). Apply the extension in Lemma~\ref{partial:active} and restore the layers.
\end{proof}

\begin{lemma}\label{short:success}
Suppose \(U\ge h,\ p_0>0,\ n+k\le w\le g\). If \eqref{short:test} holds then a complete EFX allocation exists.
\end{lemma}
\begin{proof}
Lemma~\ref{short:limited} covers \(|N_*|\le w\). If \(w<|N_*|\) and \(n\le p_0d_L\), apply Lemma~\ref{short:early}. In the remaining situation
\[
 p_0d_L<n,\qquad
 0<n+h_F-p_0d_L\le D(w-p_0).
\]
Here \(p_0<w\) since \(d_L\ge1\). The displayed difference is the exact saving still needed after promoting all the eligible lower positions. By Lemma~\ref{selection:depth} choose \(1\le u\le w-p_0\) with \(D(u)=n+h_F-p_0d_L\). Reserve \(u\) copies of \(B\) for \(F\). On \(G\), mark \(T_0\), then mark members of \(N_*\cap Z_X\), followed by members of \(N_*\cap U_0\), stopping at \(w-u\) marks. The bounds \(p_0\le w-u\le |N_*|\) ensure this is possible. All marked lower positions have height zero and the saving on \(G\) is \(p_0d_L\). This is precisely an initial stage of the sequence in Appendix~\ref{app:premium}. Its deletion checks apply, and \eqref{short:strong} supplies the bound for \(F\). Thus the two savings add to \(n+h_F\), as required.
\end{proof}

\subsection{What failure of the integer test implies}

\begin{proof}[Proof of Theorem~\ref{short:main}]
Assume there is no complete EFX allocation. The initial construction of Appendix~\ref{app:second} selects the least positive \(z\) with \(H(z)\ge b\). It gives
\[
 b<z,\qquad D(z)\ge b,\qquad z+L+k<w .
\]
In particular \(n+k<w\). Also \(h+\alpha\ge q+1\), with equality excluded by the nonintegrality of the original and discounted heights in the perturbation of Appendix~\ref{app:start}. Hence \(d_L\ge2\). By Lemma~\ref{partial:active}, the menu for \(w\) extras would save at least \(w-k_G\) if \(U<h\), and saves at least \(w-k_G-e\) when \(d_L\ge2\). A saving of \(n\) would suffice. Since \(k_G\le k\), we obtain
\begin{equation}\label{short:scarce}
 U\ge h,\qquad w<n+k_G+e .
\end{equation}
If every lower position satisfied \(\rho_i\le d_L\), the direct construction of Lemma~\ref{second:direct} would apply, since \(w\le n+k+e\). Thus \(p_0>0\). Lemma~\ref{short:success} forces
\begin{equation}\label{short:failure}
 p_0d_L+D\bigl(\max(0,w-p_0)\bigr)< b+1+L+h_F .
\end{equation}

The failed test compares two total savings. We now isolate how many copies of $A$ the promotions alone can release. The following calculation recalls the bounds behind Lemma~\ref{second:unfunded}. Since \(h_F\le k\), \eqref{short:failure} implies \(p_0d_L<w\). Also \(D(w-1)=b+1\) by the second crossing bounds. Using the unit increments of \(D\),
\[
 b+1-(p_0-1)\le D(w-p_0),\qquad
 p_0(d_L-1)+2\le L+h_F .
\]
In particular \(p_0\le L+k\), so \(z<w-p_0\) and \(D(w-p_0)\ge D(z)\ge b\). Substitution into \eqref{short:failure} yields
\[
 p_0d_L\le L+h_F .
\]
If \(p_0d_L\ge h_F\), the repair of Lemma~\ref{second:unfunded} applies with \(0\le p_0d_L-h_F\le L\).

Consequently \(0<p_0d_L<h_F\). Together with \eqref{short:scarce}, \eqref{short:failure} and the selected \(z\), these are the conditions of Theorem~\ref{promotion:after}. The discount condition \(\alpha=0\) or \(A<A_0\) holds by construction, and \eqref{selection:support} gives \(w\rho_i\le w-\alpha+S'_i\) on \(G\) since \(w\le q\). The reassignment in that theorem gives a complete EFX allocation, a contradiction.
\end{proof}

\nextappendix
\section{Circulation between complete layers}\label{app:circulation}

\subsection{When to change the group receiving B}

We work before restoring the $j$ reserved layers and use coverage as in Definition~\ref{main:cover}. At level $p$ every agent in $G$ has received $p$ copies of $B$ in addition to her base bundle. The starting level $p_{\rm init}\in\{0,1\}$ is independent of the promotion count $p_0=|T_0|$ in Appendix~\ref{app:second}. At each step we either add one $B$ to every bundle in $G$ or give a single $B$ to a member of $F$. We may permute the bundles in $F$ before each step. To add a layer in $G$ we need
\begin{equation}\label{circulation:test}
   V_i(Y_i)\ge \kappa_i+p\rho_i\qquad (i\in F).
\end{equation}
Indeed, deleting the new $B$ from $C+(p+1)B$ leaves $C+pB$. If some agent in $F$ prefers this remainder to her own bundle, we can instead place one copy in $F$.

\begin{lemma}\label{circulation:flow}
Suppose the current allocation covers every target at every observer's own value. There are $N_B$ more copies of B, with $p_{\rm init}+N_B\le q$. Use the following hypotheses at each level that can be reached.
\begin{enumerate}[leftmargin=*]
\item F agents have individual utility floors at least $q$. G agents at level $p$ attain both $q\rho_i$ and $\kappa_i+p\rho_i$.
\item G positions containing C are $C+pB$. Every other G position already contains B. When another whole G layer fits, the new ordinary G positions are covered in all F rows at the stated floors.
\item Each F position containing C is $C+xA+zB$ with $x+z\le p$. Ordinary F positions have prescribed possible shapes after each number of additions. Permuting the positions is allowed, leaving a position alone preserves admissibility, and appending B to an ordinary position preserves admissibility and coverage on $G$.
\end{enumerate}
We can spend all the remaining copies, or reach a covered allocation satisfying \eqref{circulation:test} with $0<R_B<g$ copies left. F utilities never decrease. For any function $\omega$ of a bundle with $\omega(W+B)\ge\omega(W)$ the sum $\sum_{i\in F}\omega(Y_i)$ never decreases either.
\end{lemma}

\begin{proof}
Direct an edge from an agent to another whenever the first strictly prefers the second agent's bundle to her own. Remove cycles of strict envy inside $F$ by rotating the bundles along each cycle. There are only finitely many assignments and the sum of own values strictly increases at each rotation. The multiset of targets is unchanged, and every utility floor survives. Now test \eqref{circulation:test}.

If the test holds and at least $g$ copies remain, add one B to every G position. For an ordinary target in $G$, each G observer gains exactly the value added to the target. The assumption that B is already present ensures that deleting B introduces no new test. For $C+(p+1)B$ the two deletions are $C+pB$ and $(p+1)B$. The stopping test and the utility bounds on $G$ cover the first remainder. The second is covered since $p+1\le q$ while a copy remains. The other F comparisons are covered by hypothesis. Increase $p$ by one. If the test holds with fewer than $g$ copies left, stop.

If the test fails, take a source of the acyclic envy graph on $F$. No agent in $F$ envies the source. If the bundle is ordinary, append B there. In $F$ deleting B leaves the most valuable remainder, and the shape hypothesis protects $G$. If the source contains C then $x+z<p$, since otherwise every agent in $F$ would have utility at least $\kappa_i+p\rho_i$ by $\rho_i\le1$. Here too we may append one B. Deleting A or B is covered on $F$ by the old source comparison, and on $G$ by $\kappa_i+p\rho_i$ since $x+z+1\le p$ and $\rho_i\ge1$ there. Removing C leaves at most $q$ items of types A and B. The same bounds imply the additional comparison with the whole target less $R_i$.

Every nonterminal iteration spends one or $g$ copies. If $a_B$ have been spent, $(p-p_{\rm init})g\le a_B$. The assertion on $\omega$ follows from invariance under permutations and monotonicity upon appending. This proves the lemma.
\end{proof}

\subsection{The long branch with many C positions}

\begin{proposition}\label{circulation:long}
Consider the long branch of Appendix~\ref{app:excess}. The following conditions suffice, including after promotions. Set $d'=D(w)$. The first G layer is present, $N_B\le w$, $w+g\le q$, and the starting allocation is covered. In $F$ the floor is $h+S_i$ and in $G$ it is $h+S'_i+\rho_i$. The ordinary F positions have the forms
\[
 (M-d')A+zB,\quad z+N_B\le w,
 \qquad\text{or}\qquad 
 MA+zB,\quad z+N_B+d'\le w.
\]
The F positions with C have at most one companion. On $G$, $w\rho_i-S'_i\le H(w)$. Assume the G bases and deletion tests below.
\begin{enumerate}[leftmargin=*]
\item At level $p$ the ordinary G positions are $x_vA+(u_v+p)B$ with $u_v\ge1$. The others are $C+pB$. There are at least $g$ positions of height zero in the entire allocation.
\item If some ordinary G position has $x_v=0$, then every such position has $u_v=q+1$, and at the first level each ordinary owner $i\in G$ has utility at least $(q+2)\rho_i$.
\item For $p\ge1$ all ordinary G targets at level $p+1$ are covered by the F floors when $pg\le N_B$. For those with $x_v=0$ the same holds whenever $(p-1)g<N_B$.
\end{enumerate}
Under these hypotheses all $N_B$ copies can be placed.
\end{proposition}

\begin{proof}
To place the copies left after the last full layer, we keep track of the positions of height zero.

Apply Lemma~\ref{circulation:flow} with $p_{\rm init}=1$. The event inequalities give $h+S'_i\ge\max(q\rho_i,\kappa_i)$ on $G$. In the bounds on F positions replace $N_B$ by the current unspent stock. These bounds persist because adding a copy to any position reduces the unspent stock by one. Thus a position of height $M-d'$ never takes more than $w$ copies of B, and one of height $M$ never takes more than $w-d'$. For a G observer the largest ordinary deletion in either case is bounded by
\[
 M-d'-1+w\rho_i\le M-d'-1+H(w)+S'_i<h+S'_i,
\]
where the last inequality uses $H(w)<d'+1-\delta$. The heights are positive since $d'\le w<q\le M$. The stated guard for G increments applies because a further layer requires $pg\le N_B$.

At a stop with $R_B>0$, the number of positions of height zero is unchanged, since the procedure only permutes bundles and adds copies of B. Select $R_B$ of them, taking the G positions with C first. A selected $C$ position has the form $C+zB$ with $z=p$ in $G$ but possibly $z<p$ in $F$. After adding $B$, the two remainders are bounded by $C+pB$ and $(p+1)B$. The first is covered by~\eqref{circulation:test} and the $G$ floors. For the second, $(p-1)g<N_B$ since a copy remains, so $p+1\le 1+N_B\le q$. If an ordinary position is selected, it must be an upper position of height zero in G. Its new deletion leaves $(q+1+p)B$. The bound on $F$ applies since $(p-1)g<N_B$. Ordinary agents in $G$ attain at least $(q+1+p)\rho_i$ by the first-level bound and the $p-1$ additional copies. The priority rule ensures that every G holder of C was also selected. Each such holder reaches the same bound because $\kappa_i\ge q\rho_i$. This uses all remaining copies. The reserved layers may now be returned.
\end{proof}

\subsection{Preparing the second crossing}

In the second crossing of Appendix~\ref{app:second} the procedure starts one layer earlier. We give the construction both with and without promotions. Write $M_-=M-1=\lfloor h\rfloor$ locally. In particular,
\[
\begin{gathered}
 q\le M_-,\quad w=r_0-jg\le q,\quad
 A+b+1+L=\widehat A+jf,\quad 0<L<s,\\
 b+1-\delta<H(w-1)<b+1,\qquad
 w\rho_i-S'_i\le1+H(w-1)\quad (i\in G).
\end{gathered}
\]
Take $y$ and bidder $D_*\in F$ such that
\[
 b<y,\qquad H(y-1)\le b,\qquad y\rho_{D_*}\ge b+S_{D_*},
 \qquad y+L+k<w .
\]
The least positive $y$ at which the envelope reaches $b$, together with a maximizing agent, gives the first three inequalities. The last inequality ensures that enough copies remain after the initial assignment.

Promote a possibly empty set $T\subseteq L_0$ to bare $(q+1)B$. Each promotion consumes one extra copy of B and releases the entire height of a lower position. We use the released copies of A to reduce the number of low positions in the other group. Assume $v=h-Q\ge1$ and $\rho_i>v$ for $i\in T$. Write
\[
 u=|T|,\quad a_T=u d_L,\quad L'=L-a_T>0,\quad
 w'=w-u,\quad N_B=w'-y-L'.
\]
If $T\ne\varnothing$, require both $a_T<h_F$ and $h\le U$. For $T=\varnothing$ we allow $h_F=0$. When $h\le U$ assume $\rho_i\le d_L$ for each surviving lower position. If any such position survives, also require $\ell\le b+L$. These are the numerical entry conditions checked before invoking this construction. Note $N_B>k$, because $a_T\ge u$.

\begin{proposition}\label{circulation:launch}
Under these assumptions the circulation lemma applies from level $p_{\rm init}=0$ with $N_B$ further copies of B. It starts with precisely $A-jf$ copies of A, $B-jg-N_B$ copies of B, and all $k$ copies of C. The following proof establishes the additional bounds used in Appendix~\ref{app:terminal}.
\end{proposition}

\begin{proof}
In $G$ start with the usual heights $d_L$ on the lower positions and $\lceil h-U\rceil_+$ on the upper ones, with C alone on the C positions. Replace the $T$ positions as indicated. In $F$ give $D_*$ the ordinary bundle $(M_--b)A+yB$, moving its C, if necessary, to $J$ as in Appendix~\ref{app:minimum}. Among the other $s-1$ ordinary positions choose $L'$ to receive $M_-A+B$ each. Give the other ordinary positions $MA$, and give each of the $h_F$ C positions just C. Thus relative to $\widehat A$ the total A saving is $a_T+(b+1)+L'=b+1+L$. The extra B expenditure is $u+y+L'=w-N_B$, proving the stock identities.

\paragraph{Utility floors in F.} Put $B_i=M_-+S_i$ for $i\in F$. The utility floor we retain is
\begin{equation}\label{circulation:floor}
 B_i+\rho_i\,\mathbf{1}_{\{i\ne D_*,\ \kappa_i<h\}}.
\end{equation}
The designated bidder reaches $B_i$ by the choice of the bid quantity. Each F title owner has $\kappa_i=h+S_i$, and every other ordinary F agent has $S_i=0$ and receives at least $M_-+\rho_i$. Internally the F targets are covered at $B_i$. For the designated bundle use $(y-1)\rho_i\le b+S_i$, for the other ordinary bundles use $\rho_i\le1$, and for C alone use $\kappa_i\le h+S_i<M+S_i$.

\paragraph{G observers.} All initial G owners attain $h+S'_i$. For a promotion use $(q+1)\rho_i>q\rho_i+v=h+S'_i$. On the other ordinary G positions the base cost is at most the role price plus $S'_i$ in any G row, and a positive height raises the role price to less than $h+1$. Thus their A deletions are covered, as are their B deletions because $\rho_i\ge1$. With height zero, deleting B leaves at most $qB$. C alone is covered by $\kappa_i\le h+S'_i$. At level $p$ the G floors have increased by $p\rho_i$ and these comparisons persist, including $C+pB$ by $h+S'_i\ge\max(\kappa_i,q\rho_i)$.

After the procedure has spent $a_B\le N_B$ copies, an ordinary F bundle has one of the following shapes. The last column gives an upper bound even if the bundle received all the additions.
\begin{equation}\label{circulation:shape}
\begin{array}{c|c|c}
 \text{A height} & \text{B count }z &\text{consequence}\\\hline
 M_--b & y\le z\le y+a_B & z\le w-1\\
 M_- & 1\le z\le 1+a_B & z+b+1\le w\\
 M & 0\le z\le a_B & z+b+2\le w
\end{array}
\end{equation}
The last column uses $L'\ge1$ and $y\ge b+1$. In a G row, $w\rho_i-S'_i< b+2$. For every line of \eqref{circulation:shape} the full value is therefore at most $M_-+1+S'_i$, since each missing B saves at least one unit. Thus the target is covered by the G floor. The bound follows the bundle through any change of ownership.

\paragraph{F observers of G.} We need the next layer's deletion bounds even if we cannot yet afford that layer, since we may recover copies from the other group. If there are no ordinary G positions, only the separate test for targets containing C is needed. For the following calculation assume there is an ordinary G position. Then $g\ge2$, since $I$ holds C. Whenever $pg<N_B$, including $p=0$, we claim
\[
                 w\ge y+L+p+2 .
\]
Indeed $w-y-L\ge k+1$ and $w-y-L\ge2p+1-a_T+u$. If $u=0$, the first inequality suffices at $p=0$ and the second for $p\ge1$. Otherwise $k\ge a_T+2$ since $a_T<h_F$ and $k_G\ge1$. The first inequality suffices for $p\le a_T+1$, and the second suffices for larger $p$.

Subtracting $y\rho_{D_*}-S_{D_*}\ge b$ from $(w-1)\rho_{D_*}-S_{D_*}<b+1$ gives $(w-1-y)\rho_{D_*}<1$. Since $w-y\ge3$, we get $\rho_{D_*}<1/2$. Thus $y\ge2b+1$ by integrality, also for $b=0$ since $y>0$. Combining this with $w\ge y+L+p+2$ gives $w-b-p-2\ge b+L+1$. For any $i\in F$, using $q\ge w$ we get
\begin{equation}\label{circulation:guard}
 \begin{aligned}
 q(1-\rho_i)+S_i-p\rho_i
 &\ge w-1-\big((w-1)\rho_i-S_i\big)-p\\
 &>w-b-p-2\ \ge\ b+L+1 .
 \end{aligned}
\end{equation}
For a surviving lower position, \eqref{circulation:guard} gives
\[
 d_L+(q+p)\rho_i=M-q+\ell+(q+p)\rho_i\le B_i.
\]
An upper position of positive height has $x=\lceil h-U\rceil\le M_--q$, so $x+(q+1+p)\rho_i\le B_i$ by the same estimate. At height zero use $x=0\le M_--q$ in the same inequality. Thus every ordinary target through level $p+1$ is covered at $B_i$, since deleting B leaves the most valuable remainder in these rows. A G target with C has the separately tested form $C+pB$. This proves all remaining entry and increment checks. The circulation lemma applies since $N_B\le w\le q$.
\end{proof}

\subsection{Information retained at the stopping point}

If the circulation stops before the stock is exhausted, let $p$ be the number of G layers used and $R_B$ the remaining B count. Then $0<R_B<g$, $pg<N_B$, and \eqref{circulation:test} holds. Three facts survive all changes of ownership and will be used to finish the last layer.

\paragraph{Positions containing C and positions containing B.} Every F position containing C has no A, since that was true at the start and only B was added. Its B count is at most $p$, and \eqref{circulation:test} forces equality by considering its own owner. At least $L'+1+h_F$ F positions contain B or C. One weight records both the absence of A from C positions and the required lower bound on the count of positions with B or C. Define
\[
 \omega(xA+zB+cC)
   =(f+1)\mathbf{1}_{\{x=0\,\lor\, c=0\}}
     +\mathbf{1}_{\{z+c>0\}}.
\]
The initial sum is $f(f+1)+L'+1+h_F$ and cannot decrease. The second term contributes at most $f$ in total, so losing even one first term is impossible. In particular, when $L'+h_F$ is at least the number of positive G heights, the number of positions with B or C in $F$ exceeds that count by at least one. The spare position allows for the following exception.

\paragraph{The possible exceptional bidder.} For any ordinary F bundle $W$ satisfying \eqref{circulation:shape}, if $W$ has no B or $V_{D_*}(W)<M_-+\rho_{D_*}$, every F observer covers it at $B_i$. Indeed the middle line always reaches the threshold in row $D_*$. The last line does too and is covered in the pure case. In the first line even one copy beyond $y$ reaches the threshold. With exactly $y$ copies we have the original marked bundle, whose deletions we checked at the start. Thus a comparison in the bidder's row identifies the only possible exception when we recover copies. On $F$, $\kappa_i<h$ implies $S_i=0$ and $\kappa_i\ge h$ implies $B_i\le\kappa_i$ by the event surplus formula.

\paragraph{Partial and complete G increments.} Denote by $E$ the set of G positions with zero A, including all $k_G$ positions holding C. The others are exactly the positive ordinary heights after promotion. For the last increment we may choose a subset of $E$ subject to one priority rule. We must serve all G holders of C before serving any bare upper. Within $G$, adding B to C positions is safe since each observer $i\in G$ has utility at least $\max\{\kappa_i+p\rho_i,(p+1)\rho_i\}$. An ordinary position of height zero is either an upper position or a promoted lower one. Its base is $(q+1)B$, and $h\le U$. A new deletion leaves $(q+1+p)B$. Each holder of $C$ in $G$ reaches this value because of the additional $B$ and $\kappa_i\ge q\rho_i$. Unpromoted lower owners reach it by $\rho_i\le d_L$, and the other ordinary positions already have at least $q+1+p$ copies. The bound on $F$ in \eqref{circulation:guard} applies to every ordinary position through level $p+1$, even if no further full G layer fits. If all of $G$ advance simultaneously, the internal comparisons follow by the same common increment as in Lemma~\ref{circulation:flow}. These tests also apply when B is returned from $F$ to complete a layer, provided the F observers retain $B_i$ and satisfy the separate comparisons with $C$ remainders as verified in Appendix~\ref{app:terminal}.

\nextappendix
\section{Completing the last layer}\label{app:terminal}

Suppose fewer than $g$ copies of $B$ remain. If we cannot place them individually, we complete the layer on $G$ by taking back one $B$ from each of several agents in $F$. We must choose these agents so that they still satisfy EFX after giving up a copy.

\subsection{The two counts at the stopping time}

Use the construction of Proposition~\ref{circulation:launch}, with
\(T\) the promoted set, possibly empty. Write
\[
 L'=L-|T|d_L,\qquad w'=w-|T|,\qquad N_B=w'-y-L',
 \qquad B_i=M-1+S_i\quad(i\in F).
\]
Here \(y\) is the initial bid quantity and \(D_*\) its winning agent.
The set \(E\subseteq G\) of zero-height positions before the common
increments contains the \(k_G\) positions with \(C\) and any bare
ordinary upper positions, including those produced by promotion.
In particular \(|G\setminus E|=m-|T|\).

The first bound in~\eqref{terminal:room} limits how many copies we need to recover from $F$. Under the second bound we can place every remaining copy without taking any back.

\begin{proposition}\label{terminal:run}
Under the entry hypotheses of the second construction in
Appendix~\ref{app:circulation}, a complete EFX allocation exists if
\begin{equation}\label{terminal:room}
 |G\setminus E|\le L'+h_F
 \qquad\text{or}\qquad
 N_B\le |E|+h_F .
\end{equation}
\end{proposition}

\begin{proof}
Run the circulation to its stopping time. Let \(p\) be the number of
complete extra \(B\) layers on \(G\), and \(R_B\) the unused stock out of
\(N_B\). If the remainder is zero, the reduced problem is solved. Otherwise
\[
 0<R_B<g,\qquad pg+R_B\le N_B,\qquad
 V_i(Y_i)\ge\kappa_i+p\rho_i\quad(i\in F),
\]
where \(Y\) is the current allocation and \(V_i\) denotes normalized
utility. We record the relevant guarantees of the circulation.

\begin{itemize}
\item All \(F\) owners attain \(B_i\). An agent in \(F\) with
\(\kappa_i<h\) other than \(D_*\) attains \(B_i+\rho_i\).
Every \(F\) position containing \(C\) has no \(A\) and at most \(p\)
copies of \(B\). Applying the stopping test to the holder of
that very bundle forces equality with \(p\).
There are \(h_F\) such positions, since the number of copies of \(C\)
on \(G\) has stayed \(k_G\).
\item At least \(L'+1+h_F\) positions on \(F\) have a \(B\) or a \(C\).
Initially these were distinct positions occupied by the low bundles,
the bidder's bundle and the \(C\) singletons. Permutations preserve the
count and additions cannot reduce it.
\item Starting at the current \(G\) positions one can increment any
subset of \(E\) by one \(B\), giving priority to the positions with \(C\).
Equivalently, we select only such positions or include all of them
before selecting any ordinary position. The comparisons within \(G\) then hold. Every ordinary \(G\) position
at the next layer is safe for all \(F\) observers at \(B_i\), by the
ordinary-position estimate \eqref{circulation:guard}.
This estimate already holds \emph{before} we recover any copies
from \(F\).
\end{itemize}

The position \(C+(p+1)B\) can now be used on either side. A deletion of
\(B\) leaves \(C+pB\). By the stopping test, no agent in \(F\) prefers this remainder to her own bundle. The initial floors and increments give the same comparison on \(G\). A deletion of \(C\) leaves \((p+1)B\).
Here \(p+1\le N_B\le q\le M-1\), since \(R_B>0\), \(g\ge1\) and the second
crossing has nonintegral \(h\). The latter remainder is worth at most \(B_i\) to \(i\in F\) and at most \((q+p)\rho_i\) to \(i\in G\).

\paragraph{When the zero-height positions suffice.}
If \(R_B\le |E|+h_F\), select \(R_B\) distinct positions from \(E\)
and the \(F\) positions with \(C\), taking the \(G\) positions with
\(C\) first. Give one \(B\) to each. The preceding comparisons cover
all changed targets. All other comparisons persist because no owner
loses utility.

\paragraph{When more positions are needed.}
Suppose \(R_B>|E|+h_F\). By \eqref{terminal:room},
\[
 a_*:=|G\setminus E|\le L'+h_F.
\]
Reserve \(|E|\) copies, one for each position of \(E\), and give one
copy to each \(F\) position with \(C\). The number still available for
ordinary \(F\) positions is
\[
 c=R_B-|E|-h_F,\qquad 0<c<a_* .
\]
Keep $G$ unchanged. We use up to $c$ copies to ensure that every agent in $F$ values her bundle at least as much as $C+(p+1)B$. An agent who then gives up one $B$ will still have value at least $\kappa_i+p\rho_i$.

Whenever an agent in \(F\) strictly prefers \(C+(p+1)B\) to her own bundle,
eliminate strict envy cycles inside \(F\) by rotating bundles, then
repeat the test.
If this preference persists, the agent envies every holder of \(C\) in \(F\). A source, which has no incoming envy, must therefore hold an
ordinary bundle.
Append one \(B\) there. No agent in \(F\) envied this bundle before the addition, and each values \(B\) less than \(A\).
The position bounds from the circulation continue to apply on \(G\) because
the number of ordinary increments used here plus all previous
increments is at most \(N_B\). Rotations preserve the physical
positions, all floors and all earlier deletion inequalities. There
are finitely many permutations at fixed inventory and each rotation
strictly improves some agents without harming any. Every append
uses a copy. If the \(c\) copies run out, increment \(E\) as reserved
and finish by the comparisons above.

\paragraph{Returning copies from \(F\).}

Otherwise the test succeeds after \(b'\) ordinary increments,
leaving \(t_*=c-b'>0\) free copies. Every agent \(i\in F\) now has utility at least \(\kappa_i+(p+1)\rho_i\). Counting both the reserved copies and the free ones,
a full increment on \(G\) still requires
\[
 d_*=g-|E|-t_*=a_*-t_*
\]
additional copies. We now prove that exactly this number can be taken
back. Write \(Z^{(0)}\) for the allocation at this point, before we eliminate cycles among potential donors.

Call an \(F\) owner \emph{eligible} if her bundle contains a \(B\) and
\[
                    V_i(Z_i^{(0)})\ge B_i+\rho_i.
\]
There are at least \(L'+1+h_F\) holders of \(B\). Indeed, every
position counted earlier now contains this type, since positions
with \(C\) have also received a copy. If \(\kappa_i\ge h\), then
\(S_i=\kappa_i-h\) on \(F\) and the stronger utility bound yields
\(V_i(Z_i^{(0)})-\rho_i\ge\kappa_i+p\rho_i\ge B_i\).
If \(\kappa_i<h\), then \(S_i=0\), and the stronger original floor
applies except possibly at \(D_*\). Thus at least \(L'+h_F\ge a_*\)
owners are eligible.

Eligibility protects the utility floor. To protect comparisons with
agents who keep their copies, we must also choose the donors in the
right order. Starting from \(Z^{(0)}\), eliminate strict envy cycles among eligible agents only. Each rotated bundle contains a \(B\) and each participant improves, so eligibility persists. All other bundles stay with their owners. Write \(Z\) for the resulting allocation.

Keep \(Z\) fixed. In the induced envy graph of eligible agents, repeatedly choose a sink and remove its vertex until we have chosen \(d_*\) donors. No copy changes hands until the donor set \(D\) is final. Hence
\begin{equation}\label{terminal:order}
 i\in D,\quad j\text{ eligible},\quad j\notin D
 \quad\Longrightarrow\quad V_i(Z_i)\ge V_i(Z_j).
\end{equation}
Indeed the vertex \(j\) was still present when \(i\) was chosen.

Remove one \(B\) from each agent in \(D\).
Each agent \(i\in F\) retains utility at least \(\max\{\kappa_i+p\rho_i,B_i\}\).
For observers who keep their bundles, the value of each target can
only decrease or stay the same.
For an observer in \(D\) the following checks cover all \(F\) targets.
\begin{enumerate}
\item If the target also lost a \(B\), then for every deletion still
possible both sides of the old comparison have decreased by \(\rho_i\).
\item A retained \(C+(p+1)B\) is safe by the two deletion bounds above.
For a retained eligible ordinary position use \eqref{terminal:order}.
Deleting any item from it reduces its value by at least \(\rho_i\).
\item A pure ordinary position has height at most \(M\), so its
deletions cost at most \(M-1\). An ineligible ordinary holder of \(B\)
can only be \(D_*\) with \(\kappa_{D_*}<h\) and utility below
\(M-1+\rho_{D_*}\). Neither a low position with a \(B\) nor a high
position can have such small value. The designated position has shape
\((M-1-b)A+y'B\), with \(y'\ge y\). The original bid inequality
\(y\rho_{D_*}-S_{D_*}\ge b\) excludes \(y'>y\), since even one
additional copy would bring the bidder up to the eligibility
threshold. For \(y'=y\) the
largest deletion in any \(F\) row costs at most \(M-1+S_i\) by
\(H(y-1)\le b\). This argument identifies the bundle by its current value to the
bidder, so it also applies after a permutation.
\end{enumerate}
When \(p=0\), a donor may turn \(C+B\) into a singleton \(C\).
The extra coverage test for restoring layers still holds. In \(F\),
\(\kappa_i-R_i\le h+S_i-1\le B_i\), and in \(G\) the maintained floor is at least \(\kappa_i\).

\paragraph{Closing the inventory.}
Increment all \(g\) positions on \(G\), using precisely
\(|E|+t_*+d_*=g\) copies. Within \(G\), for an ordinary target the
old deletion inequalities survive the common increment. Deleting the
new \(B\) is covered by an old deletion of \(B\), since each ordinary
target already contained one. The targets with \(C\) and the
comparisons from \(F\) were checked above. The \(G\) owners gain a
\(B\), and no \(F\) target grew during recovery. Hence their remaining
comparisons hold as well. We changed neither the \(A\) nor the \(C\)
stock. Restoring the \(j\) reserved layers as in
Appendix~\ref{app:circulation} gives the asserted complete allocation.
\end{proof}

\subsection{Verifying the count alternative}

\begin{corollary}\label{terminal:plain}
In the ordinary second crossing take \(T=\varnothing\). Suppose the
entry bounds of Appendix~\ref{app:circulation} hold, in particular
\(v\ge1\), \(y>b\), \(y+L+k<w\), \(\ell\le b+L\), and either \(U<h\)
or \(\rho_i\le d_L\) for all \(i\in L_0\).
For \(w>g\) the inequality
\[
                     m+D(w-g)<b+1+L+h_F
\]
suffices for completion.
\end{corollary}
\begin{proof}
If \(m\le L+h_F\), use the first alternative of \eqref{terminal:room}.
Otherwise put \(x=w-g\). The initial bid at \(y\) implies \(D(y)\ge b\).
By integrality \(D(x)\le b+L+h_F-m<b\), so \(x<y\).
Since \(H\) is increasing with slopes at most one, \(D\) increases by
at most one per integer step. Hence
\[
 m-L-h_F\le b-D(x)\le D(y)-D(x)\le y-x.
\]
This gives \(N_B=w-y-L\le g-m+h_F=|E|+h_F\).
\end{proof}

After promotion the same calculation uses \(w',L'\) and \(m-|T|\)
whenever the corresponding depth bound holds.
Appendix~\ref{app:promotion} supplies the count alternative for the
promoted entries used in the construction.

\end{document}